\documentclass[aps,pra,onecolumn,10pt,groupedaddress,nofootinbib,floatfix,notitlepage]{revtex4-2}
\usepackage{amsmath,amssymb,bm,booktabs,xcolor,mathtools,mathrsfs,amsthm,graphicx}
\usepackage[letterpaper,margin=0.75in]{geometry}
\usepackage[colorlinks=true,linkcolor=blue!50!black,citecolor=green!40!black,urlcolor=blue!50!black]{hyperref}
\usepackage{orcidlink}
\hypersetup{
  pdftitle={Phase-Space Analysis of the GRW and CSL Models},
  pdfauthor={Dibyajyoti Mech},
  pdfsubject={Further studies following the author's 2025 M.S. thesis},
  pdfkeywords={GRW, CSL, collapse models, Wigner function, Wigner negativity}
}
\graphicspath{{./}}
\theoremstyle{plain}
\newtheorem{proposition}{Proposition}

\begin{document}

\title{Phase-Space Analysis of the GRW and CSL Models}

\author{Dibyajyoti Mech\,\orcidlink{0009-0001-6298-9331}}
\affiliation{School of Physical Sciences,\\
  \mbox{Indian Institute of Technology Mandi, Kamand, Mandi 175075, Himachal Pradesh, India}}

\date{December 7, 2026}

\begin{abstract}
We study the Ghirardi--Rimini--Weber (GRW) and continuous spontaneous localization (CSL) models in phase space, extending the author's master's thesis. For a free particle in one dimension, the two models give the same noise-averaged evolution when their localization lengths and effective rates are matched. We use that evolution to compare the full Gaussian localization kernel with its quadratic approximation for a superposition of two Gaussian packets. The two kernels have the same momentum diffusion coefficient. In the narrow-packet limit with negligible free spreading, the full-kernel Wigner-negativity half-life approaches the coherence half-life at the packet separation. For packets one tenth as wide as the localization length, the numerical full-to-quadratic half-life ratio is about 2.5 at a separation of three localization lengths and about 16 at eight. The two kernels also give different momentum fringe profiles. In one case with finite free spreading, a separate density-matrix calculation reproduces the residual negativity at late sampled times. Its asymptotic behavior remains open. We also compare individual GRW and CSL trajectories in reduced two-branch models. They have the same mean branch coherence, while the distributions of the time to reach a fixed branch-weight threshold differ. The single-particle analysis assumes white, nondissipative collapse noise and excludes environmental decoherence. Whether an experiment can resolve the predicted differences in momentum profiles remains open.
\end{abstract}

\maketitle

\noindent\textbf{Keywords}\quad Collapse models, GRW, CSL, Wigner function, Wigner negativity, decoherence

\section{Introduction}
\label{sec:intro}

This work presents further studies following the author's M.S. thesis, \emph{Wigner Function Analysis of GRW and CSL Models: Mathematical Foundations and Simulations}~\cite{thesis}. We focus on how the full localization kernel and its quadratic approximation affect spatial superpositions, and on how conditional GRW and CSL trajectories differ when their averaged equations coincide.

What happens if we treat a detector as a quantum system? Suppose a spin measurement is arranged so that spin up moves a pointer to the left and spin down moves it to the right. For an input superposition, linear Schr\"odinger evolution correlates each spin component with its own pointer position. The joint state is then a superposition of the two records. In a run of the experiment, the pointer has one reading, and the Born rule gives the probabilities of the readings over repeated runs. How do definite records with those probabilities arise if the detector and the spin obey the same dynamics? This is the measurement problem in its simplest form~\cite{vonneumann_1932,bassi_ghirardi_2003}.

The question was already present in the early formulations of quantum mechanics. Bohr emphasized the role of the experimental arrangement and of a classically described record~\cite{copenhagen}. In 1932, von Neumann distinguished unitary evolution from the state reduction postulated for an ideal measurement~\cite{vonneumann_1932}. Schr\"odinger's cat in 1935 carried the pointer example to a macroscopic scale~\cite{cat}. These examples raise related questions about which records are stable, why a run has a definite outcome, and how outcome frequencies acquire their Born weights. Environmental decoherence accounts for the suppression of interference between stable records in the reduced state under suitable couplings. The combined state of the system, apparatus, and environment can still contain all the correlated alternatives~\cite{zurek_1981,joos_zeh_1985,schlosshauer_2019}.

Four responses illustrate where the answers can enter. In the Copenhagen tradition, the experimental arrangement specifies what is measured, and the outcome is described in classical terms~\cite{copenhagen,copenhagen2}. In Bohm's 1952 pilot-wave theory, the wave function guides a definite configuration, which includes the pointer position~\cite{bohm_1952}. Everett's 1957 relative-state formulation, the basis of later many-worlds accounts, retains universal unitary evolution. A record is definite relative to the observer state with which it is correlated~\cite{everett_1957}. A fourth response, \emph{dynamical reduction}, modifies the evolution law itself by introducing stochastic localization that acts independently of an observation~\cite{grw_1986,bassi_ghirardi_2003,bassi_2013}.

We study the fourth approach. The Ghirardi--Rimini--Weber (GRW) model gives the state random localization jumps~\cite{grw_1986}. Continuous spontaneous localization (CSL) uses a continuous stochastic evolution. In the mass-proportional form considered here, the noise field couples to the mass density and has a finite spatial correlation length~\cite{csl_1989,csl_1990,bassi_2013}. Both models predict loss of spatial coherence even in the absence of environmental coupling~\cite{bassi_ghirardi_2003,bassi_2013}. We use a superposition of two separated wave packets to ask two questions. How accurately does a quadratic localization kernel describe the loss of interference? What can differ between individual GRW and CSL trajectories when their noise-averaged evolution is the same?

\paragraph*{Interference in phase space.} The Wigner function of a superposition of two well-separated Gaussian packets has a fringe pattern centered between the packets. The fringes alternate in sign and have a momentum period \( 2\pi\hbar/d \) for a packet separation \( d \). The interference term distinguishes the superposition from an incoherent mixture of the packets. We quantify the negative part of the Wigner function using its integrated negativity \cite{wigner_1932,kenfack_2004}.

\paragraph*{Experimental context.} Matter-wave interference has been demonstrated with organic molecules beyond \(25\,\mathrm{kDa}\) \cite{fein_2019} and with sodium nanoparticles beyond \(170\,\mathrm{kDa}\) \cite{pedalino_2026}. Interferometry has also been proposed for freely flying clusters and for nanoparticles released from a trap \cite{nimmrichter_2011,romero_isart_2011}. In confined mechanical resonators, experiments have prepared and characterized nonclassical states \cite{bild_2023,schrinski_2023}. Interference experiments constrain spatial decoherence. Complementary tests of CSL use mechanical force noise \cite{vinante_2017,vinante_2020,altamura_2025}, estimates of bulk heating \cite{adler_vinante_2018}, and searches for spontaneous X-ray emission \cite{donadi_2021,xenon_2026}. The scope of these bounds depends on the assumed noise spectrum \cite{carlesso_2022,toros_2017}.

\paragraph*{Free motion and localization.} For a free particle, the Wigner function is carried along classical trajectories. This shear preserves the integrated negativity. In the model studied here, the collapse term is the source of negativity loss. The phase-space formalism is standard in quantum optics and in the theory of decoherence \cite{QM_phasespace,schlosshauer_2019}, and Wigner-function master equations for averaged GRW and CSL dynamics have been derived \cite{tevrugt_2021}. In the averaged equation, the localization term acts through random momentum kicks \cite{vacchini_2007}. The damping rate of a fixed-separation coherence increases with separation and then saturates.

\paragraph*{Full and quadratic localization kernels.} If two localization kernels heat a particle at the same rate, how closely do they agree on the loss of its interference fringes? For a free particle in one dimension, GRW and CSL with matched localization lengths and effective rates have the same averaged master equation. The collapse term damps the coherence at separation \( y \) with rate \( \Gamma f(y) \), where \( \Gamma \) is the effective collapse rate, \( a \) is the localization length and \( f(y)=1-e^{-y^2/(4a^2)} \) \cite{grw_1986,bassi_ghirardi_2003,tevrugt_2021}. The full rate approaches \( \Gamma \) for \( |y|\gg a \). The quadratic expansion is controlled at small \( |y|/a \) and retains the same momentum diffusion coefficient \cite{diosi_1989,bassi_2005}. Its rate grows as \( \Gamma y^2/(4a^2) \). We compare the resulting Wigner negativity and momentum profiles at separations where this difference matters. In collisional decoherence, the distribution of momentum transfers likewise determines the separation dependence of the damping \cite{gallis_fleming_1990,hornberger_sipe_2003,vacchini_2005}.

\paragraph*{Conditional trajectories.} A second question concerns individual realizations. If GRW jumps and CSL diffusion give the same density operator, how differently do their trajectories localize? The shared density operator gives the same probabilities for measurements on the unconditioned state. Its pure-state decomposition can vary, as Hughston, Jozsa and Wootters showed for discrete ensembles \cite{hjw_1993}. We compare the conditional position variance and the branch weights of a two-packet state. We also ask how long it takes for either branch's weight to fall below a chosen threshold.

\begin{figure}[t]
\centering
\includegraphics[width=\linewidth]{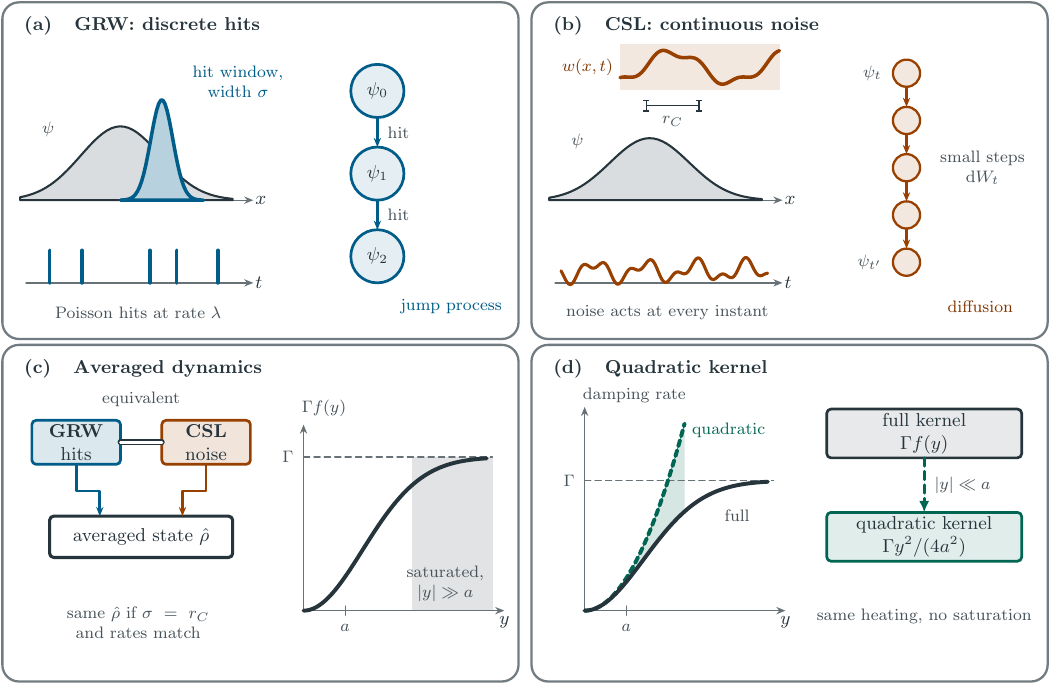}
\caption{Schematic map of the models. (a) GRW (blue): Poisson hits of width \( \sigma \) at rate \( \lambda \) make a single run a jump process. (b) CSL (orange): a noise field \( w(x,t) \) with correlation length \( r_C \), coupled to the mass density, drives a single run by continuous small steps. (c) For one free particle in one dimension, GRW and CSL give the same averaged state \( \hat\rho \) when \( \sigma=r_C \) and the rates are matched, whereas single-run states differ. Both damp the coherence at separation \( y \) at the rate \( \Gamma f(y) \), which saturates for \( |y|\gg a \) (\( a=\sigma \) for GRW, \( a=r_C \) for CSL). (d) Expanding \( f \) to second order, valid for \( |y|\ll a \), gives the quadratic kernel (the Fokker--Planck or QMUPL form, Sec.~\ref{sec:csl_gaussian}) with the same heating but no saturation (green: quadratic kernel; dark: full kernel). All curves and sketches are schematic.}
\label{fig:model_map}
\end{figure}

Figure~\ref{fig:model_map} shows how the models in this supplement relate to each other.

\paragraph*{Scope.} We use the solution along free characteristics \cite{grw_1986,bassi_ghirardi_2003} to compare three quantities. The fixed-chord coherence probes \( f \) at one separation. The integrated negativity measures the total negative part of the Wigner function. The momentum profile is the momentum marginal of that function. A near-field interferometer uses a grating-dependent readout \cite{laing_bateman_2024}. The single-particle dynamics assumes one-dimensional free motion, white noise and nondissipative collapse, with environmental decoherence excluded. The rigid-body estimates use idealized mass distributions. The states and readouts serve as model benchmarks.

Section~\ref{chap:wigner} introduces the Wigner and chord functions. Sections~\ref{chap:grw} and~\ref{chap:csl} build up the GRW and CSL dynamics, from a single realization of the noise to the averaged evolution. Section~\ref{chap:trajectories} compares conditional trajectories of a cat state. Section~\ref{chap:negativity} compares Wigner negativity and momentum profiles under the full and quadratic kernels and gives estimates for rigid bodies. Section~\ref{chap:conclusion} discusses the results and their limitations. Appendix~\ref{app:derivations} contains the derivations, and Appendix~\ref{app:numerics} gives the numerical methods and validation checks.

\section{Phase-Space Methods: Wigner and Chord Functions}
\label{chap:wigner}

Wigner introduced his phase-space function in 1932 \cite{wigner_1932}. It represents a quantum state in position and momentum. The function is real and normalized, and its marginals give the position and momentum probability distributions. It can take negative values, which reflect interference in the cat states studied here. The Wigner representation lets us see where those fringes occur and follow their decay under collapse.

We first define the Wigner function and its properties (Secs.~\ref{sec:wigner_definition}--\ref{sec:wigner_props}). Its Fourier partner, the chord (characteristic) function, makes it possible to solve the averaged collapse dynamics (Sec.~\ref{sec:chord}). We then use Gaussian and cat states to illustrate Wigner negativity (Secs.~\ref{sec:gaussian_wavepacket} and~\ref{sec:cat}), and extend the representation to many particles and the center-of-mass marginal (Sec.~\ref{sec:N_particle_wigner}). Standard references are Refs.~\cite{QM_phasespace,schlosshauer_2019}.

We work in one spatial dimension throughout. In the figures we set \( \hbar = 1 \). Each caption states the remaining units.

\subsection{Definition}
\label{sec:wigner_definition}
We start from the density operator \( \hat\rho \), with position representation \( \rho(x,x') = \langle x|\hat\rho|x'\rangle \). The Wigner function is
\begin{equation}
W(x, p) = \frac{1}{2\pi \hbar} \int_{-\infty}^{\infty} dy \, \rho\!\left(x + \frac{y}{2},\, x - \frac{y}{2}\right) e^{-i p y/\hbar}.
\label{eq:wigner_def}
\end{equation}
For a pure state, \( \rho(x,x') = \psi(x)\psi^*(x') \). Equation~\eqref{eq:wigner_def} is the Weyl transform of \( \hat\rho \) divided by \( 2\pi\hbar \). The variable \( x \) is the midpoint of the two arguments of \( \rho \), and \( y \) is their separation, which we call the \emph{coherence length}. For a time-dependent state, \( W(x,p,t) \) uses the same formula with \( \rho(x,x',t) \).

Coherences between points a distance \( d \) apart enter \( W \) through the Fourier component at \( y = d \). In the Wigner function, that component gives oscillations in \( p \) with period \( 2\pi\hbar/d \). This link between separation and fringe period is what lets us read off spatial coherence from the phase-space patterns below.

\subsection{Marginals and Properties}
\label{sec:wigner_props}
The marginals of \( W \) are the quantum probability densities,
\begin{equation}
\int dp\, W(x,p) = \rho(x,x), \qquad \int dx\, W(x,p) = \langle p|\hat\rho|p\rangle,
\end{equation}
Expectation values of Weyl-ordered operators are phase-space averages. For example, \( \langle \hat x^2\rangle = \iint x^2 W \) and \( \langle \hat p^2\rangle = \iint p^2 W \) \cite{QM_phasespace}. We also use four further properties (proofs in Appendix~\ref{app:wigner_props}).
\begin{enumerate}
\item \textbf{Reality.} \( W = W^* \), because \( \rho(x,x')^* = \rho(x',x) \).
\item \textbf{Normalization.} \( \iint dx\,dp\,W = \operatorname{Tr}\hat\rho = 1 \).
\item \textbf{Overlap formula.} \( \operatorname{Tr}(\hat\rho_a\hat\rho_b) = 2\pi\hbar \iint W_a W_b \). For orthogonal pure states the integral vanishes.
\item \textbf{Boundedness.} \( |W(x,p)| \le 1/(\pi\hbar) \) for every state. For pure states this follows from the Cauchy--Schwarz inequality, and for mixtures from convexity (Appendix~\ref{app:wigner_props}). We use this bound as a check on every numerical Wigner function in this work.
\end{enumerate}

\paragraph{Negativity.} We quantify the negative part of the Wigner function using the negativity of Kenfack and \.Zyczkowski \cite{kenfack_2004},
\begin{equation}
\delta[W] = \iint dx\,dp\, |W(x,p)| - 1 = 2 \iint_{W<0} dx\,dp\, |W(x,p)|,
\label{eq:negativity}
\end{equation}
In words, it is twice the volume of the negative part of \( W \). It vanishes for every state with a non-negative Wigner function, for example all Gaussian states and all their mixtures. For pure states in one continuous degree of freedom, Hudson proved that non-negativity requires a Gaussian wave function \cite{hudson_1974}. Two Gaussian Wigner functions have strictly positive overlap. Thus at least one state in an orthogonal pair of pure states has nonzero Wigner negativity. Albarelli et al.\ studied a resource measure built from the same integral, the Wigner logarithmic negativity \cite{albarelli_2018}.

\subsection{The Chord Function}
\label{sec:chord}
The collapse term damps each spatial coherence at a rate set by the separation between its two positions. By Fourier-transforming the midpoint coordinate and retaining the separation, the chord function turns free motion into a shear and lets us integrate the damping along each characteristic.

The chord function is the Fourier transform of \( W \) in both variables, also called the characteristic function \cite{brodier_2004}. With the convention used here,
\begin{equation}
\chi(k,y) = \iint dx\,dp\, W(x,p)\, e^{-ikx + ipy/\hbar} = \int dx\, e^{-ikx}\,\rho\!\left(x+\frac{y}{2},\, x-\frac{y}{2}\right).
\label{eq:chord_def}
\end{equation}
In the second form, obtained from Eq.~\eqref{eq:wigner_def}, \( y \) is again the coherence length, and \( k \) is conjugate to the midpoint \( x \). This representation gives a simple form to each part of the averaged evolution.
\begin{itemize}
\item \textbf{Free evolution is a shear.} Take \( \hat H = \hat p^2/2m \). In the variables \( (x,y) \), the von Neumann equation reads \( \partial_t \rho = (i\hbar/m)\,\partial_x\partial_y\rho \) (Appendix~\ref{app:free_xy}). In chord space this becomes the first-order equation \( \partial_t\chi = -(\hbar k/m)\,\partial_y\chi \). Its solution is
\begin{equation}
\chi(k,y,t) = \chi(k,\, y - \hbar k t/m,\, 0).
\label{eq:chord_free}
\end{equation}
Equivalently, \( W(x,p,t) = W(x - pt/m, p, 0) \) (Appendix~\ref{app:free_xy}). In words, free evolution carries the Wigner function along classical trajectories, with no quantum correction.
\item \textbf{Collapse is multiplicative.} Both GRW and CSL act on the coherences by multiplication, \( \rho(x,x') \mapsto F(x-x')\,\rho(x,x') \) (Secs.~\ref{chap:grw} and~\ref{chap:csl}). In chord space this is multiplication by \( F(y) \). In phase space it is a convolution in momentum.
\end{itemize}
Together, these two facts make the averaged collapse dynamics of a free particle exactly solvable (Sec.~\ref{chap:negativity}).

\subsection{Gaussian States}
\label{sec:gaussian_wavepacket}
\begin{figure}[t]
  \centering
  \includegraphics[width=\linewidth]{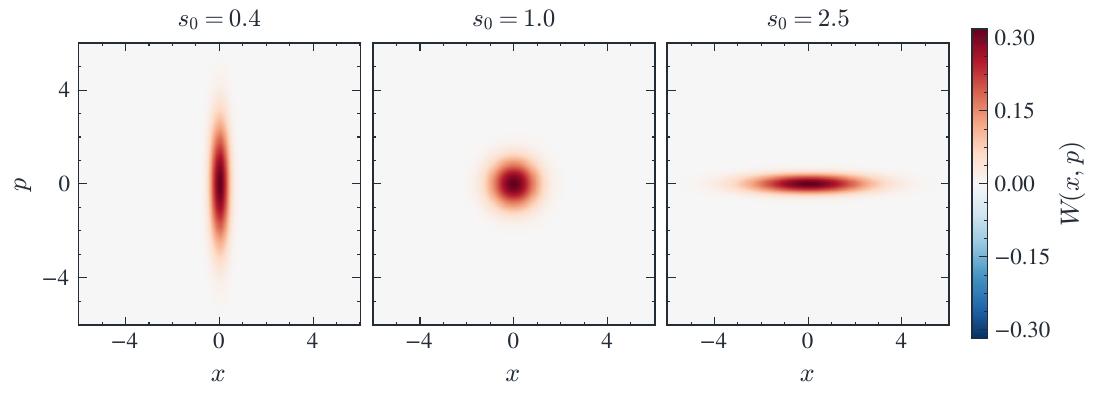}
  \caption{Wigner functions of Gaussian states, Eq.~\eqref{eq:wigner_gaussian}, with \( \bar x = \bar p = 0 \) and widths \( s_0 = 0.4, 1, 2.5 \) (\( \hbar = 1 \)). A narrow position distribution means a broad momentum distribution. The color scale is the same in all panels and spans \( \pm 1/(\pi\hbar) \).}
  \label{fig:variance}
\end{figure}

The Gaussian state is the simplest example, and the building block for the cat states below. The state \( \psi(x) = (\pi s_0^2)^{-1/4} \exp[-(x-\bar x)^2/(2s_0^2) + i\bar p x/\hbar] \) has the Wigner function (Appendix~\ref{app:gauss_cat})
\begin{equation}
W(x, p) = \frac{1}{\pi \hbar} \exp\left[ -\frac{(x - \bar{x})^2}{s_0^2} - \frac{s_0^2 (p - \bar{p})^2}{\hbar^2} \right],
\label{eq:wigner_gaussian}
\end{equation}
with \( \Delta x^2 = s_0^2/2 \) and \( \Delta p^2 = \hbar^2/(2s_0^2) \), so that \( \Delta x\,\Delta p = \hbar/2 \). This function is non-negative. It reaches the bound \( 1/(\pi\hbar) \) at its center. Figure~\ref{fig:variance} shows the trade-off between the position and momentum widths.

\begin{figure}[t]
    \centering
    \includegraphics[width=\linewidth]{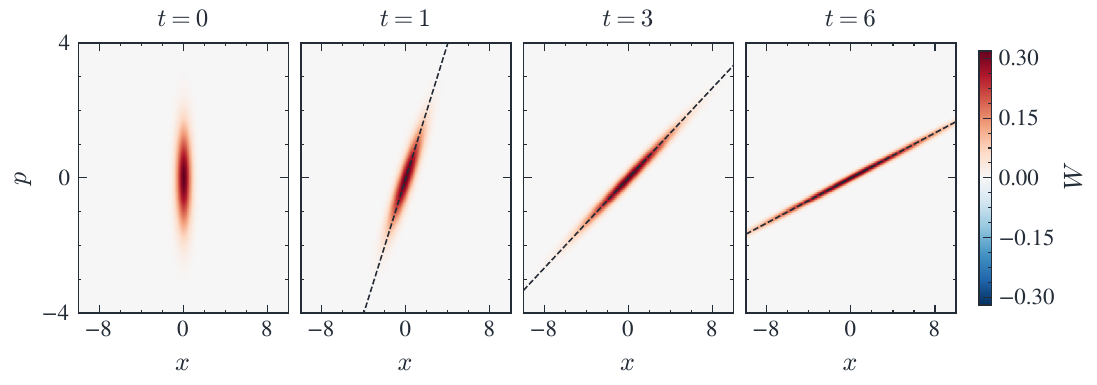}
    \caption{Free evolution of a Gaussian state with \( s_0 = 1/\sqrt2 \) (\( \hbar = m = 1 \)), Eq.~\eqref{eq:wigner_free_gaussian}, at \( t = 0, 1, 3, 6 \). The dashed lines show \( x = pt/m \). The evolution is an exact shear, \( W(x,p,t)=W(x-pt/m,p,0) \). The peak value \( 1/\pi \) stays constant.}
    \label{fig:time_evolution}
\end{figure}

Under free evolution, Eq.~\eqref{eq:chord_free} gives
\begin{equation}
W(x, p, t) = \frac{1}{\pi \hbar} \exp\left[-\frac{(x - pt/m)^2}{s_0^2} - \frac{s_0^2 p^2}{\hbar^2}\right]
\label{eq:wigner_free_gaussian}
\end{equation}
for \( \bar x = \bar p = 0 \). The distribution shears along \( x = pt/m \) (Fig.~\ref{fig:time_evolution}). The position variance grows as (Appendix~\ref{app:free_xy})
\begin{equation}
\sigma_x^2(t) = \frac{s_0^2}{2} + \frac{\hbar^2 t^2}{2m^2 s_0^2}.
\label{eq:variance_spread_ch2}
\end{equation}
The area of the distribution is conserved, and the state stays pure. The apparent spreading is a correlation between \( x \) and \( p \).


\subsection{Cat States and Wigner Negativity}
\label{sec:cat}
\begin{figure}[t]
  \centering
  \includegraphics[width=\linewidth]{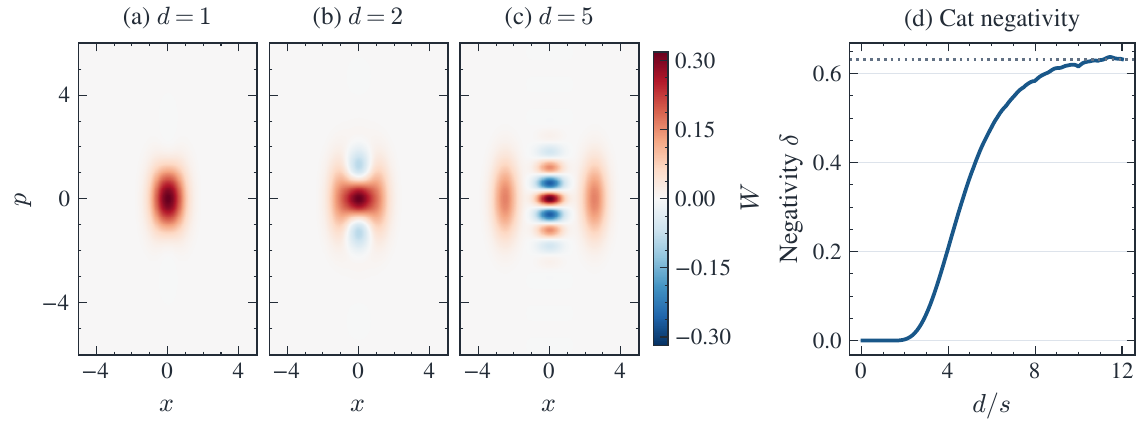}
  \caption{(a)--(c) Wigner functions of cat states, Eq.~\eqref{eq:cat_wigner}, with packet width \( s = 0.5 \) and separations \( d = 1, 2, 5 \) (\( \hbar = 1 \); common color scale). The interference fringes at \( x = 0 \) have period \( 2\pi\hbar/d \). (d) Negativity \( \delta \), Eq.~\eqref{eq:negativity}, as a function of \( d/s \). It is computed on a grid with \( 1024 \times 2048 \) points. The dotted line is the asymptotic value \( 2/\pi \).}
  \label{fig:cat}
\end{figure}

The simplest state with interference in position is a superposition of two Gaussian packets, called a ``cat state'':
\begin{equation}
\psi(x) = \mathcal{N}\left[\phi(x - d/2) + \phi(x + d/2)\right], \qquad \phi(x) = (2\pi s^2)^{-1/4} e^{-x^2/(4s^2)},
\label{eq:cat}
\end{equation}
with \( \mathcal{N}^{-2} = 2(1 + e^{-d^2/(8s^2)}) \). Here \( s \) is the position standard deviation of each packet, and \( d \) is their separation. The Wigner function is (Appendix~\ref{app:gauss_cat})
\begin{equation}
\begin{gathered}
W(x,p) = \frac{\mathcal{N}^2}{\pi\hbar} \left[ G_{+}(x,p) + G_{-}(x,p) + 2\, e^{-x^2/(2s^2) - 2s^2p^2/\hbar^2} \cos\frac{pd}{\hbar} \right], \\
G_\pm(x,p) = e^{-(x\mp d/2)^2/(2s^2) - 2s^2p^2/\hbar^2}.
\end{gathered}
\label{eq:cat_wigner}
\end{equation}
The two packets give the positive Gaussians at \( x = \pm d/2 \). Their coherence gives the fringe pattern at the midpoint \( x = 0 \). The fringes oscillate in \( p \) with period \( 2\pi\hbar/d \) and take negative values (Fig.~\ref{fig:cat}). In the chord representation, the same coherence appears in peaks centered at \( y = \pm d \), Eq.~\eqref{eq:app_cat_chord}.

Now consider well-separated packets, \( d \gg s \). The fringe term then carries all the negativity, and Eq.~\eqref{eq:negativity} gives \( \delta \to 2/\pi \approx 0.637 \), independent of \( d \) and \( s \). The value \( 2/\pi \) is the mean of \( |\cos| \) over a period. The corrections are exponentially small in \( d^2/s^2 \) (Appendix~\ref{app:gauss_cat}). For \( d \lesssim 2s \) the packets overlap and the fringes are not resolved. The negativity is then close to zero (Fig.~\ref{fig:cat}d). In Secs.~\ref{chap:trajectories} and~\ref{chap:negativity} we use \( \delta(t) \) to follow how collapse dynamics removes this interference.

\subsection{Many-Particle Wigner Function and the Center of Mass}
\label{sec:N_particle_wigner}
For \( N \) particles we generalize Eq.~\eqref{eq:wigner_def} to \( N \) dimensions:
\begin{equation}
W_N(\mathbf{x}, \mathbf{p}) = \frac{1}{(2\pi \hbar)^N} \int d^N y \, \rho\!\left(\mathbf{x} + \frac{\mathbf{y}}{2}, \mathbf{x} - \frac{\mathbf{y}}{2}\right) e^{-i \mathbf{p} \cdot \mathbf{y}/\hbar} .
\label{eq:N_wigner_def}
\end{equation}
For distinguishable particles in a product state, the integrand factorizes, and
\begin{equation}
W_N(\mathbf{x}, \mathbf{p}) = \prod_{i=1}^N W_i(x_i, p_i).
\label{eq:N_wigner_product}
\end{equation}

\subsubsection{Center-of-Mass Marginal}
\label{sec:cm_marginal}
\label{sec:factorization}
Here we ask what the Wigner function of the center of mass looks like. We use the mean coordinates \( X = \frac1N\sum_i x_i \) and \( P = \frac1N\sum_i p_i \). The center-of-mass marginal is
\begin{equation}
W_{\text{CM}}(X, P) = \int d^N x \, d^N p \; \delta\!\left(X - \tfrac{1}{N} \textstyle\sum_i x_i\right) \delta\!\left(P - \tfrac{1}{N} \textstyle\sum_i p_i\right) W_N(\mathbf{x}, \mathbf{p}).
\label{eq:wigner_cm_marginal}
\end{equation}
Suppose every particle is in the Gaussian state~\eqref{eq:wigner_gaussian} with the same center. Then the \( x_i \) and \( p_i \) are independent Gaussian variables, and (Appendix~\ref{app:cm})
\begin{equation}
\begin{gathered}
W_{\text{CM}}(X, P) = \frac{N}{\pi \hbar} \exp\left[ -\frac{N(X - \bar{x})^2}{s_0^2} - \frac{N s_0^2 (P - \bar{p})^2}{\hbar^2} \right], \\
\text{Var}(X) = \frac{s_0^2}{2N},\quad \text{Var}(P) = \frac{\hbar^2}{2 s_0^2 N}.
\end{gathered}
\label{eq:wigner_cm_limit}
\end{equation}
The prefactor \( N/(\pi\hbar) \) reflects \( [\hat X, \hat P] = i\hbar/N \). As \( N\to\infty \), \( W_{\text{CM}} \to \delta(X-\bar x)\,\delta(P-\bar p) \).

\emph{This narrowing is a statistical effect.} The variable \( P \) is the mean momentum per particle. The total momentum \( NP \) has variance \( N\hbar^2/(2s_0^2) \), which grows with \( N \). The \( 1/N \) law comes from averaging \( N \) independent variables (the law of large numbers). It applies while the particles remain uncorrelated and their individual variances remain comparable, including under standard quantum dynamics. Figure~\ref{fig:grw_cm} illustrates the narrowing numerically.

The \emph{amplification} mechanism concerns the decay of coherence when the constituents move together, as in the rigid-body superpositions of Secs.~\ref{sec:grw_multi} and~\ref{sec:csl_multi}.

\subsection{Numerical Evaluation}
\label{sec:wigner_numerics}
When a closed form for the Wigner function is available, we evaluate it directly on the grid. Otherwise, we reconstruct it using fast Fourier transforms (FFTs) on uniform, symmetric grids \( x_j = (j - N/2)\Delta x \). Starting from a density matrix, we form \( \rho(x_n + j\Delta x, x_n - j\Delta x) \), which samples the coherence length at \( y = 2j\Delta x \), and then transform in \( y \). Starting from a chord function, we transform in both variables.

The normalization \( \iint W = 1 \) and the bound \( |W| \le 1/(\pi\hbar) \) provide numerical checks. Reliable integration of the negativity also requires the momentum grid to resolve the fringe period \( 2\pi\hbar/d \). Appendix~\ref{app:numerics} gives the grid parameters and explains how we checked that resolution.

\section{Ghirardi-Rimini-Weber Model}
\label{chap:grw}

The pointer example in Sec.~\ref{sec:intro} poses a question about dynamics. If the Schr\"odinger equation applies to the measuring apparatus, a superposed input leads to a superposition of pointer records. In 1976, Pearle proposed adding a nonlinear term to the Schr\"odinger equation to drive such a superposition toward a single branch~\cite{pearle_1976}. Ghirardi, Rimini and Weber presented an early version of their model in 1985 and set out the full proposal in 1986~\cite{grw_1985,grw_1986}. Their aim was to use the same law to account for interference in microscopic systems and localized records in macroscopic ones.

GRW proposed that each constituent undergoes spontaneous Gaussian localization at random times, with Schr\"odinger evolution between hits~\cite{grw_1986}. The hits occur independently of any measurement. With the proposed rate, a hit is rare for an isolated particle on laboratory timescales. In a rigid pointer, a hit on any constituent can suppress a distant center-of-mass branch. Since every constituent can be hit, the rate of such events grows with the number of constituents. For well-separated pointer branches, the probabilities of localization near the branches approach their Born weights. This is how GRW proposed to obtain definite pointer readings from the dynamics~\cite{grw_1986,bassi_ghirardi_2003}.

The proposal gave the measurement problem an experimental consequence. The same rate and localization length that govern pointer localization also predict coherence loss and momentum diffusion in an isolated system. Interferometry and measurements of excess heating can therefore constrain these parameters~\cite{grw_1986,bassi_2013}. The Wigner function lets us follow the loss of interference and the broadening in momentum within the same calculation.

We first state the model and its amplification mechanism (Secs.~\ref{sec:grw_collapse_event}--\ref{sec:grw_rate}). We then derive the exact GRW maps for Gaussian states, including their phase curvature, and use them to compute single trajectories without time discretization (Secs.~\ref{sec:post_collapse} and~\ref{sec:grw_numerical}). Finally, we derive the noise-averaged master equation in phase space and discuss many-particle systems (Secs.~\ref{sec:grw_wigner} and~\ref{sec:grw_multi}). The dynamics considered here is nonrelativistic, spinless and one-dimensional.

\subsection{The Model}
\label{sec:grw_collapse_event}
\label{sec:grw_poisson}
The GRW dynamics of a single particle has two parts.
\begin{enumerate}
\item \textbf{Unitary evolution.} Between hits, \( i\hbar\,\partial_t\psi = \hat H\psi \) with \( \hat H = \hat p^2/2m + V(\hat x) \). In this work \( V = 0 \).
\item \textbf{Spontaneous localization.} The hits occur at the random times of a Poisson process with rate \( \lambda \). At each hit, we multiply the wave function by a Gaussian and renormalize,
\begin{equation}
\psi(x, t^+) = \frac{g_r(x)\, \psi(x, t^-)}{\sqrt{\mathcal{N}(r)}}, \qquad
g_r(x) = \left( \frac{1}{\pi \sigma^2} \right)^{1/4} \exp\left[ -\frac{(x - r)^2}{2\sigma^2} \right],
\label{eq:grw_gr}
\end{equation}
where the center \( r \) is random with probability density
\begin{equation}
P(r) = \mathcal{N}(r) = \int dx\, |g_r(x)|^2\, |\psi(x, t^-)|^2 .
\label{eq:grw_Pr}
\end{equation}
\end{enumerate}
With this normalization, \( |g_r(x)|^2 \) is a Gaussian of variance \( \sigma^2/2 \) and \( \int dr\,|g_r(x)|^2 = 1 \), so \( \int dr\,P(r) = 1 \). The density \( P(r) \) is \( |\psi|^2 \) smoothed over the scale \( \sigma \). When the state has narrow branches separated by distances much larger than \( \sigma \), the probability of a hit centered near a given branch approaches that branch's Born weight. GRW proposed \( \lambda \approx 10^{-16}\,\mathrm{s}^{-1} \) per nucleon and \( \sigma \approx 10^{-7}\,\mathrm{m} \) \cite{grw_1986,bassi_2013}. In the single-particle comparison we match the GRW and CSL rates at a specified mass (Sec.~\ref{chap:csl}).

\paragraph{Poisson statistics.} The number of hits in a time \( t \) is Poisson distributed with mean \( \lambda t \). The waiting times are independent and exponential with mean \( 1/\lambda \). For \( N \) independent constituents, the combined hits again form a Poisson process, with rate \( N\lambda \).

\subsection{Collapse Rate and the Amplification Mechanism}
\label{sec:grw_rate}
\label{sec:grw_single_multi}
A single nucleon is hit on average every \( 1/\lambda \approx 10^{16}\,\mathrm{s} \), about \( 3\times10^{8} \) years. The probability of a hit is consequently negligible in a single-nucleon interference experiment of duration much shorter than \( 1/\lambda \). A rigid body of \( N_n \sim 10^{23} \) nucleons has a total hit rate \( N_n\lambda \sim 10^{7}\,\mathrm{s}^{-1} \). For a superposition of two localized center-of-mass packets separated by \( d\gg\sigma \), a hit on any nucleon can resolve the separation because the nucleons move together. The averaged coherence then decays on a timescale of about \( 10^{-7}\,\mathrm{s} \). We derive this \emph{amplification mechanism} in Sec.~\ref{sec:grw_multi}.

\subsection{Collapse of Gaussian States: Exact Parameter Maps}
\label{sec:post_collapse}
Free motion and a GRW hit both preserve the Gaussian form of the wave function. We can therefore follow a Gaussian trajectory exactly by updating a few parameters at each hit and during each interval of free motion. Appendix~\ref{app:gauss_maps} gives the derivations. Write
\begin{equation}
\psi(x) \propto \exp\left(-A x^2 + B x\right), \qquad \operatorname{Re} A > 0,
\label{eq:gauss_AB}
\end{equation}
with complex parameters \( A \) and \( B \). The position density is Gaussian with mean and variance
\begin{equation}
\langle x \rangle = \frac{\operatorname{Re} B}{2\operatorname{Re} A}, \qquad \sigma_x^2 = \frac{1}{4\operatorname{Re} A},
\label{eq:gauss_moments}
\end{equation}
while \( \operatorname{Im} A \) describes a phase curvature (a ``chirp''), that is, a correlation between position and momentum. In phase space, \( \operatorname{Im}A \neq 0 \) tilts the Wigner ellipse (Fig.~\ref{fig:time_evolution}).

\paragraph{Free evolution.} Solving the free Schr\"odinger equation for the initial state~\eqref{eq:gauss_AB} gives
\begin{equation}
A(t) = \frac{A}{1 + 2i\hbar A t/m}, \qquad B(t) = \frac{B}{1 + 2i\hbar A t/m}.
\label{eq:gauss_free}
\end{equation}
For a real initial \( A = 1/(2s_0^2) \), Eq.~\eqref{eq:gauss_moments} gives back the spreading law~\eqref{eq:variance_spread_ch2}, \( \sigma_x^2(t) = s_0^2/2 + \hbar^2t^2/(2m^2s_0^2) \). Free evolution also creates a chirp: \( \operatorname{Im}A(t) \neq 0 \) for \( t > 0 \).

\paragraph{Collapse.} Multiplying by \( g_r \) adds \( (x-r)^2/(2\sigma^2) \) to the exponent:
\begin{equation}
A \;\mapsto\; A + \frac{1}{2\sigma^2}, \qquad B \;\mapsto\; B + \frac{r}{\sigma^2}.
\label{eq:gauss_collapse}
\end{equation}
We draw the center \( r \) from Eq.~\eqref{eq:grw_Pr}. This is a convolution of two Gaussians, so
\begin{equation}
r \sim \text{Normal}\!\left(\langle x \rangle,\; \sigma_x^2 + \frac{\sigma^2}{2}\right).
\label{eq:gauss_r}
\end{equation}
Three consequences follow directly.
\begin{enumerate}
\item The post-collapse variance is
\begin{equation}
\sigma_x^2(t^+) = \frac{1}{4\operatorname{Re}A + 2/\sigma^2} = \frac{\sigma_x^2(t^-)\,\sigma^2/2}{\sigma_x^2(t^-) + \sigma^2/2},
\label{eq:gauss_post_var}
\end{equation}
which is the ``parallel sum'' of the old variance and \( \sigma^2/2 \). It is always smaller than both. It equals \( \sigma^2/2 \) only in the limit \( \sigma_x^2(t^-) \gg \sigma^2 \).
\item The collapse leaves \( \operatorname{Im}A \) unchanged. So the momentum spread after a hit is not reset to the minimum value. Since \( \sigma_p^2 = \hbar^2|A|^2/\operatorname{Re}A \) (Eq.~\eqref{eq:app_gauss_sigp}), it exceeds the minimum by \( \hbar^2(\operatorname{Im}A)^2/(\operatorname{Re}A + 1/2\sigma^2) \). The chirp built up during free flight survives the hit, and the next period of spreading starts faster.
\item Many introductions treat a uniform state on \( [0,L] \) and a broad Gaussian \cite{norsen2017foundations,tumulka2019foundations}. These are the limits \( \sigma_x^2(t^-) \to \infty \) of Eq.~\eqref{eq:gauss_post_var}. The variance drops from \( L^2/12 \) (or \( \Delta^2 \)) to \( \sigma^2/2 \), and \( P(r) \) reproduces \( |\psi|^2 \).
\end{enumerate}

\paragraph{The reset approximation and its validity.} In the reset approximation, every hit prepares a real Gaussian of variance \( \sigma^2/2 \). This treats the pre-hit packet as broad and neglects the phase curvature that survives the hit. The new packet spreads freely for an exponentially distributed time \( \Delta t \). Using \( \mathbb{E}[\Delta t^2] = 2/\lambda^2 \), the mean variance just before a hit is (Appendix~\ref{app:gauss_maps})
\begin{equation}
\mathbb{E}\left[\sigma_x^2(t^-)\right]_{\text{reset}} = \frac{\sigma^2}{2} + \frac{\hbar^2}{m^2\sigma^2\lambda^2}.
\label{eq:expected_variance}
\end{equation}
(The time-averaged variance is the same, because \( \mathbb{E}[\Delta t^3]/(3\mathbb{E}[\Delta t]) = 2/\lambda^2 \).) The validity of this approximation depends on two time scales. The mean time between hits is \( 1/\lambda \). The time \( m\sigma^2/\hbar \) is how long it takes the position variance of the reset Gaussian (width parameter \( \sigma \)) to double. Their ratio defines the dimensionless parameter
\begin{equation}
\Lambda = \frac{\lambda m \sigma^2}{\hbar},
\label{eq:Lambda}
\end{equation}
the number of hits per spreading time. The reset picture requires \( \Lambda \ll 1 \). In the opposite limit \( \Lambda \gg 1 \), many hits occur before the packet spreads. The conditional width then shrinks below \( \sigma \), and GRW approaches the continuous dynamics of Sec.~\ref{chap:csl} (Sec.~\ref{sec:grw_to_csl}). For a free nucleon with the GRW parameters, \( \Lambda \approx 10^{-16}\,\mathrm{s^{-1}} \times 1.7\times10^{-27}\,\mathrm{kg} \times 10^{-14}\,\mathrm{m^2}/(1.05\times10^{-34}\,\mathrm{J\,s}) \approx 2\times10^{-23} \). This is the extreme reset regime.

\begin{figure}[t]
\centering
\includegraphics{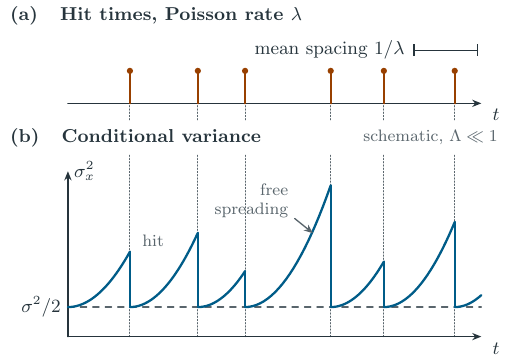}
\caption{Schematic of GRW hits (a) and the conditional position variance \( \sigma_x^2 \) of a free particle (b), for \( \Lambda=\lambda m\sigma^2/\hbar\ll1 \). Hits arrive at random Poisson times with mean spacing \( 1/\lambda \). Between hits the variance grows by free spreading. In the simplest (reset) picture each hit sets it back to \( \sigma^2/2 \) (dashed). The reset formula for the mean pre-hit variance is about 20\% too small at \( \Lambda=0.1 \), because the phase curvature survives each hit.}
\label{fig:hit_train}
\end{figure}

Figure~\ref{fig:hit_train} sketches this picture before we test it numerically.

\subsection{Single Trajectories}
\label{sec:grw_numerical}
Equations~\eqref{eq:gauss_free}--\eqref{eq:gauss_r} give an exact Monte Carlo algorithm for Gaussian states. We draw an exponential waiting time and propagate \( (A, B) \) with Eq.~\eqref{eq:gauss_free}. At the hit time, we draw \( r \) from Eq.~\eqref{eq:gauss_r} and update the state using Eq.~\eqref{eq:gauss_collapse}. The algorithm uses neither a spatial grid nor a time step, so individual Gaussian paths have no discretization error. Finite ensembles still have sampling error.

For non-Gaussian states, we use the spatial-grid algorithm of Appendix~\ref{app:numerics}. It obtains the hit-center density for \( r \) in Eq.~\eqref{eq:grw_Pr} by FFT convolution. We checked the grid algorithm against the Gaussian parameter maps.

\begin{figure}[t]
\centering
\includegraphics[width=\linewidth]{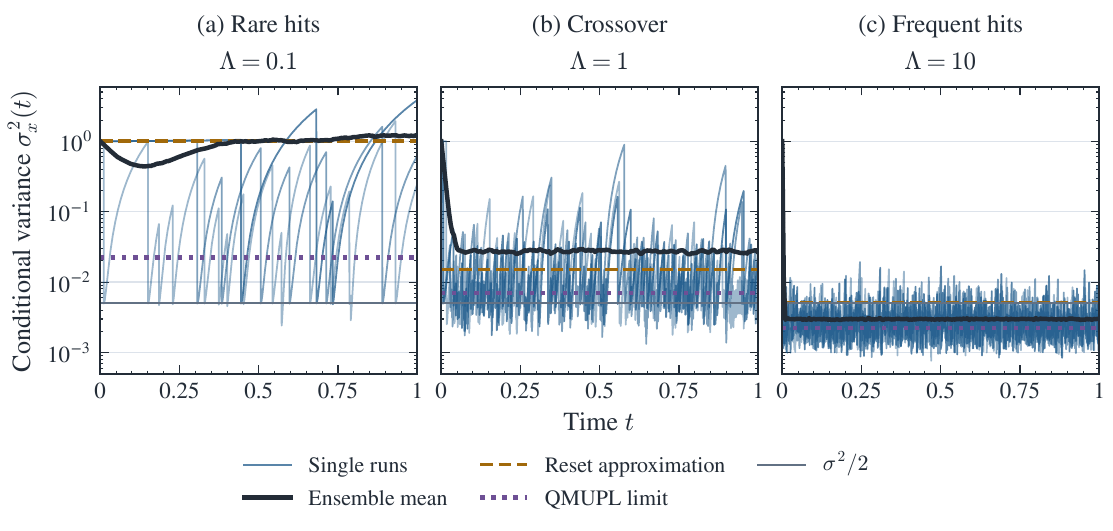}
\caption{Conditional position variance for a free particle under GRW, computed with the exact Gaussian parameter maps (\( \hbar=m=1 \), \( \sigma=0.1 \), initial variance 1). Each panel shows three individual trajectories and the mean of 2000 trajectories on a common logarithmic scale. The dashed line is the reset approximation of Eq.~\eqref{eq:expected_variance}. The dotted line is the QMUPL value of Eq.~\eqref{eq:csl_asymptotic_width}, with \( \eta=\lambda/(2\sigma^2) \). The thin gray line marks \( \sigma^2/2 \). Panels (a)--(c) correspond to \( \Lambda=0.1 \), 1, and 10.}
\label{fig:grw_wigner_single}
\end{figure}

Figure~\ref{fig:grw_wigner_single} shows the conditional variance for \( \sigma = 0.1 \) and \( \lambda = 10, 100, 1000 \) (\( \hbar = m = 1 \)), that is \( \Lambda = 0.1, 1, 10 \). All runs start from the same state with \( \sigma_x^2 = 1 \). Table~\ref{tab:grw_stats} compares the stationary statistics, obtained from \( 2\times10^4 \) hits, with the two analytic limits.

\begin{table}[t]
\centering
\caption{Stationary statistics of GRW trajectories (\( \hbar = m = 1 \), \( \sigma = 0.1 \)). The columns give the time-averaged variance for \( 0.5 < t < 1 \) (2000 trajectories), the mean variance just before and just after a hit (\( 2\times10^4 \) hits), and the analytic limits of Eqs.~\eqref{eq:expected_variance} and~\eqref{eq:csl_asymptotic_width}.}
\label{tab:grw_stats}
\begin{tabular}{rrcccc c}
\hline
\( \lambda \) & \( \Lambda \) & \( \overline{\sigma_x^2} \) & \( \mathbb{E}[\sigma_x^2(t^-)] \) & \( \mathbb{E}[\sigma_x^2(t^+)] \) & reset, Eq.~\eqref{eq:expected_variance} & QMUPL \\
\hline
10 & 0.1 & 1.10 & 1.21 & 0.0046 & 1.005 & 0.022 \\
100 & 1 & 0.027 & 0.027 & 0.0034 & 0.015 & 0.0071 \\
1000 & 10 & 0.0030 & 0.0030 & 0.0017 & 0.0051 & 0.0022 \\
\hline
\end{tabular}
\end{table}

Three observations follow.
(i) For \( \Lambda = 0.1 \), the sawtooth picture is qualitatively right. But Eq.~\eqref{eq:expected_variance} underestimates the mean pre-collapse variance by about 20\%. The reason is the surviving chirp. After a hit the momentum spread is larger than \( \hbar/(\sqrt2\sigma) \), so the packet spreads faster than a fresh Gaussian.
(ii) For \( \Lambda = 1 \), the reset formula fails by a factor of two. The post-collapse variance \( 0.0034 \) is well below \( \sigma^2/2 = 0.005 \), because hits now arrive before the packet has spread.
(iii) For \( \Lambda = 10 \), the trajectories fluctuate around a value close to the continuous-limit width of CSL. The remaining difference vanishes as \( \Lambda \to \infty \) (Fig.~\ref{fig:regimes}).

\begin{figure}[t]
\centering
\includegraphics[width=\linewidth]{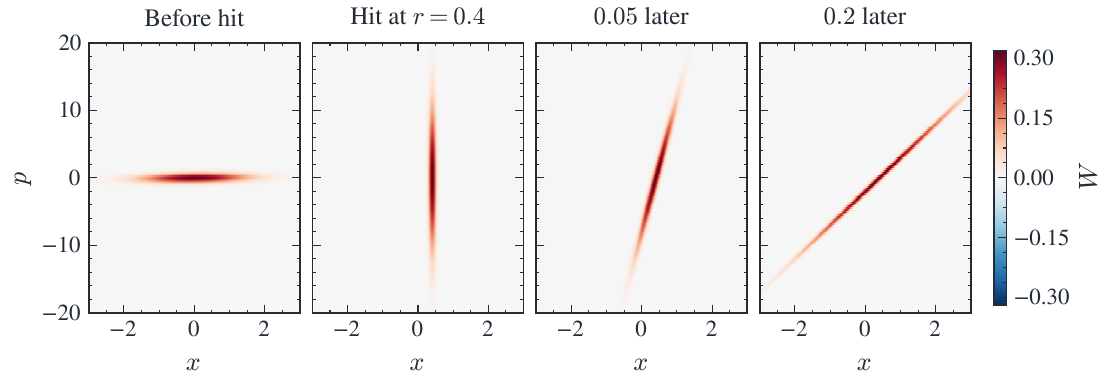}
\caption{A GRW hit in phase space (\( \hbar = m = 1 \), \( \sigma = 0.1 \)). From left: a state of initial variance 1 after free evolution for \( t = 0.3 \); the same state just after a hit at \( r = 0.4 \), Eq.~\eqref{eq:gauss_collapse}; and the state after further free evolution for \( 0.05 \) and \( 0.2 \). The peak value of every panel equals \( 1/(\pi\hbar) \) to within \( 10^{-4} \), as it must for a pure Gaussian state.}
\label{fig:grw_wigner_phase}
\end{figure}

Figure~\ref{fig:grw_wigner_phase} shows a hit in phase space. Before the hit, free evolution has stretched and tilted the Wigner ellipse. The hit compresses it in \( x \) to a width of about \( \sigma \). In this example it also stretches the ellipse in \( p \), consistent with the uncertainty relation. The chirp, which determines the position dependence of the local momentum, survives the hit. Subsequent free shear tilts the ellipse further. All these states are Gaussian, so their Wigner functions remain non-negative as their shapes change. We study the removal of interference with cat states in Secs.~\ref{chap:trajectories} and~\ref{chap:negativity}.

\subsection{Noise-Averaged Dynamics in Phase Space}
\label{sec:grw_wigner}
\label{sec:grw_master}
We now consider measurement statistics when the hit history is unobserved. Averaging \( |\psi\rangle\langle\psi| \) over hit times and centers gives the density operator \( \hat\rho(t) \), which determines the probabilities of measurements on the unconditioned state. In a time \( dt \), a hit occurs with probability \( \lambda\,dt \) to first order. The hit at \( r \) maps \( \hat\rho \to g_r(\hat x)\hat\rho\, g_r(\hat x)/\mathcal{N}(r) \) with probability density \( \mathcal N(r) \). The normalization cancels when we average over the hit center (Appendix~\ref{app:grw_master}), giving \cite{grw_1986,bassi_ghirardi_2003}
\begin{equation}
\frac{d\hat\rho}{dt} = -\frac{i}{\hbar}[\hat H, \hat\rho] + \lambda \left( \int dr\, g_r(\hat x)\, \hat\rho\, g_r(\hat x) - \hat\rho \right).
\label{eq:grw_master}
\end{equation}
This is a Lindblad equation with a continuous family of jump operators \( \sqrt{\lambda}\,g_r(\hat x) \). Since \( \int dr\, g_r(\hat x)^2 = \hat 1 \), the jump rate is exactly \( \lambda \), independent of the state. With Eq.~\eqref{eq:grw_gr}, \( \int dr\, g_r(x) g_r(x') = \exp[-(x - x')^2/(4\sigma^2)] \) (Eq.~\eqref{eq:app_grw_overlap}), so in the position representation
\begin{equation}
\frac{\partial \rho(x,x')}{\partial t}\Big|_{\text{coll}} = -\lambda\, f\!\left(x - x'\right) \rho(x,x'), \qquad f(u) = 1 - e^{-u^2/(4\sigma^2)} .
\label{eq:grw_decoherence}
\end{equation}
The \emph{decoherence function} \( \lambda f(d) \) is the rate at which the coherence between points a distance \( d \) apart decays. It saturates at \( \lambda \) for \( d \gg \sigma \), and it is \( \approx \lambda d^2/(4\sigma^2) \) for \( d \ll \sigma \). Equation~\eqref{eq:grw_master} has the same form as the Gallis--Fleming equation for collisional decoherence by a gas \cite{gallis_fleming_1990,vacchini_2007}. In particular, it shares the saturation at large separations \cite{joos_zeh_1985,hornberger_sipe_2003}.

\paragraph{Wigner form.} We now rewrite this equation for the Wigner function. In the variables \( x, x' = X \pm y/2 \), Eq.~\eqref{eq:grw_decoherence} multiplies the integrand of Eq.~\eqref{eq:wigner_def} by \( -\lambda f(y) \). Multiplication by \( e^{-y^2/(4\sigma^2)} \) in \( y \) is a convolution in \( p \) (Appendix~\ref{app:wigner_collapse}). For a free particle this gives
\begin{equation}
\frac{\partial W}{\partial t} = -\frac{p}{m} \frac{\partial W}{\partial x} + \lambda \left[ (G_\sigma * W)(x,p) - W(x,p) \right],
\qquad
G_\sigma(p) = \frac{\sigma}{\hbar\sqrt{\pi}}\, e^{-\sigma^2 p^2/\hbar^2},
\label{eq:grw_wigner_me}
\end{equation}
where \( * \) denotes convolution in \( p \). Equation~\eqref{eq:grw_wigner_me} is a linear Boltzmann equation and agrees with the Wigner-function master equations of Ref.~\cite{tevrugt_2021}. In this representation of the \emph{averaged} dynamics, momentum kicks occur at rate \( \lambda \), with each kick drawn from \( G_\sigma \), a Gaussian of variance \( \hbar^2/(2\sigma^2) \). The same kernel governs heating and interference damping.
\begin{itemize}
\item \textbf{Heating.} We multiply by \( p^2 \) and integrate (Appendix~\ref{app:wigner_collapse}). This gives \( d\langle p^2\rangle/dt = \lambda\hbar^2/(2\sigma^2) \), that is \( dE/dt = \lambda\hbar^2/(4m\sigma^2) \) per spatial dimension. This anomalous heating is the main experimental signature of the model (Sec.~\ref{sec:grw_experimental}).
\item \textbf{Damping of interference.} A fringe pattern of period \( 2\pi\hbar/d \), convolved with \( G_\sigma \), is multiplied by \( e^{-d^2/(4\sigma^2)} \) (Appendix~\ref{app:wigner_collapse}). One kick therefore almost erases the fringes of a cat state with \( d \gg \sigma \). For \( d \ll \sigma \), many kicks are needed.
\end{itemize}
The averaged state does not localize: it spreads and heats. Localization belongs to the individual trajectories of Sec.~\ref{sec:grw_numerical}. For a free particle, we can solve Eq.~\eqref{eq:grw_wigner_me} exactly along the characteristics of the free motion. This solution goes back to GRW \cite{grw_1986,bassi_ghirardi_2003}, and it is the starting point of Sec.~\ref{chap:negativity}.

\begin{figure}[t]
\centering
\includegraphics[width=\linewidth]{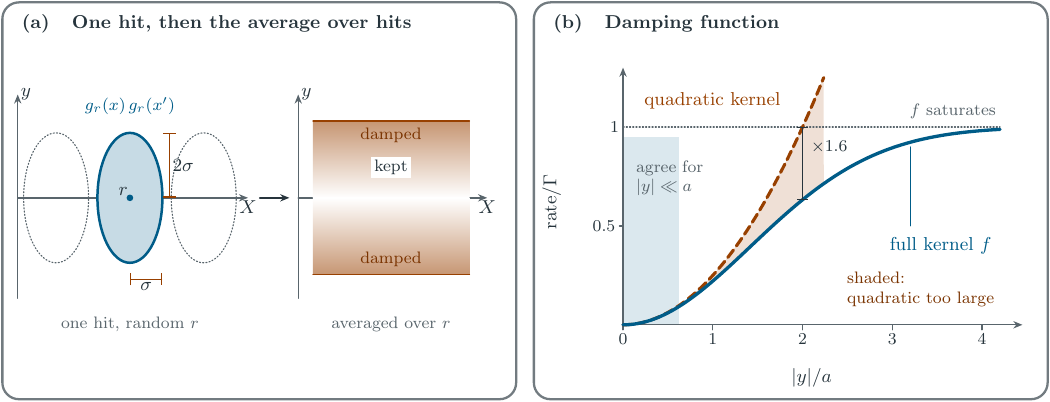}
\caption{(a) Schematic of one hit at \( r \) in the variables \( X=(x+x')/2 \) and \( y=x-x' \). The hit multiplies \( \rho \) by \( g_r(x)g_r(x') \), a Gaussian of width \( \sigma \) in \( X \) and \( 2\sigma \) in \( y \). Averaging over \( r \) leaves a damping that depends only on \( y \): it is small near \( y=0 \) and larger at large \( |y| \) (right). (b) The damping rate \( \Gamma f(y) \) with \( f=1-e^{-y^2/4a^2} \) (solid) and the quadratic kernel \( y^2/4a^2 \) (dashed). Here \( a=\sigma \) for GRW and \( a=r_C \) for CSL. The orange area is where the quadratic kernel exceeds \( f \); at \( |y|=2a \) it is larger by a factor \( 1/(1-e^{-1})\approx1.6 \). The blue band marks \( |y|\ll a \), where the two agree (its width is schematic).}
\label{fig:hit_kernel}
\end{figure}

Figure~\ref{fig:hit_kernel} shows where the decoherence function comes from and how the quadratic kernel departs from it.

\subsection{Many Particles: Statistics versus Amplification}
\label{sec:grw_multi}
For \( N \) particles, GRW applies an independent Poisson process of hits to each particle. The effect on the center of mass depends on the state.

\begin{figure}[t]
\centering
\includegraphics[width=\linewidth]{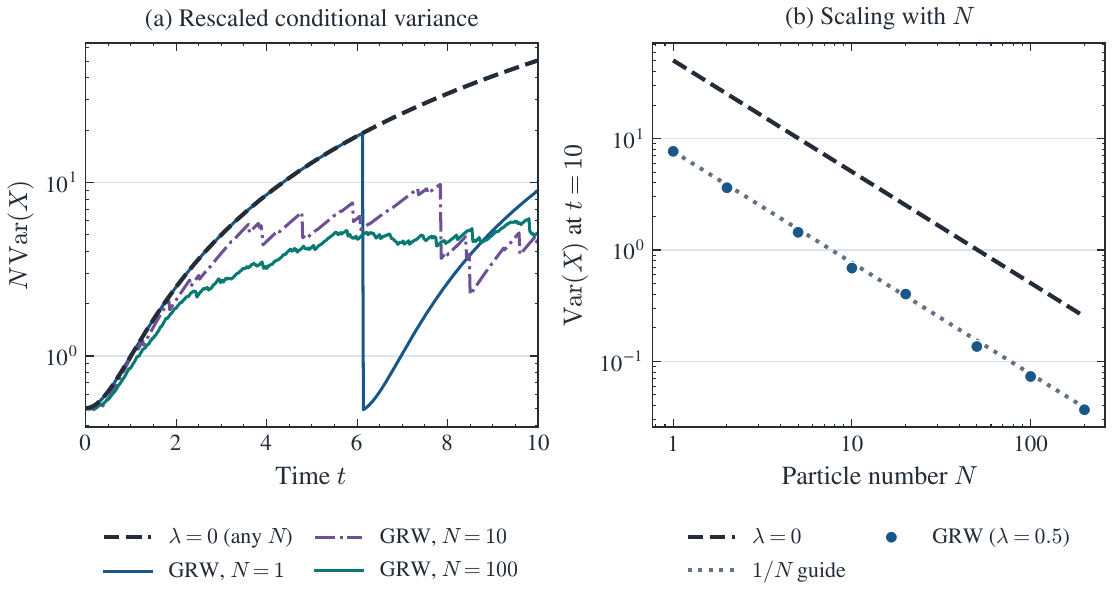}
\caption{Center of mass of \( N \) independent particles (\( \hbar=m=1 \), \( \sigma=1 \), \( \lambda=0.5 \)). Each particle starts in a Gaussian with variance \( \sigma^2/2 \). (a) Rescaled conditional variance \( N\,\mathrm{Var}(X) \) for single GRW realizations at \( N=1,10,100 \). The dashed curve is the collapse-free result \( \sigma^2/2+t^2/(2\sigma^2) \), common to every \( N \). (b) \( \mathrm{Var}(X) \) at \( t=10 \) versus \( N \), with GRW points averaged over 20 realizations. The dotted \( 1/N \) guide is anchored to the \( N=1 \) GRW point. Both panels use logarithmic vertical axes.}
\label{fig:grw_cm}
\end{figure}

\paragraph{Independent particles.} For a product state, the Wigner function factorizes, Eq.~\eqref{eq:N_wigner_product}, and each hit affects only one particle. The conditional variance of \( X = \frac1N\sum_i x_i \) is \( \frac{1}{N^2}\sum_i \sigma_{x,i}^2 \). It therefore falls as \( 1/N \), whatever the dynamics of each particle. Figure~\ref{fig:grw_cm} shows this with a \( \lambda = 0 \) baseline. In panel (a), \( N\,\mathrm{Var}(X) \) without collapse is the same curve for every \( N \). With GRW it is the average of \( N \) sawtooth curves. This average becomes smooth for large \( N \) but has the same scaling. In panel (b), \( \mathrm{Var}(X) \propto 1/N \) both with and without collapse. The \( 1/N \) narrowing is the statistical effect of Sec.~\ref{sec:cm_marginal}. It is not a collapse effect.

\paragraph{Rigid bodies (amplification).} Amplification needs a correlated state in which the particles move together. An example is a rigid body whose center of mass \( X \) is in a superposition of two positions separated by \( d \). A hit on nucleon \( i \) multiplies the wave function by \( g_r(x_i) \). For a rigid body \( x_i = X + \text{const}_i \), so this localizes \( X \) with the same width \( \sigma \). We sum over the \( N_n \) nucleons. The center-of-mass density matrix then obeys Eq.~\eqref{eq:grw_decoherence} with \( \lambda \to N_n\lambda \):
\begin{equation}
\Gamma_{\text{GRW}}(d) = N_n\,\lambda \left( 1 - e^{-d^2/(4\sigma^2)} \right),
\label{eq:grw_rigid_rate}
\end{equation}
independently of the shape and size of the body. For \( N_n \sim 10^{23} \) and \( d \gg \sigma \), \( \Gamma_{\text{GRW}} \sim 10^{7}\,\mathrm{s}^{-1} \). We compare this with CSL, whose rate grows as \( N_n^2 \) for compact bodies, in Sec.~\ref{sec:csl_multi}. Sec.~\ref{sec:rigid} quantifies it for realistic bodies.

\subsection{Experimental Constraints}
\label{sec:grw_experimental}
Matter-wave interferometry is sensitive to the separation dependence of decoherence \cite{nimmrichter_2011,fein_2019,pedalino_2026}. A GRW prediction for an interferometer combines Eq.~\eqref{eq:grw_decoherence} with a model of its preparation and readout. Non-interferometric tests look for excess force noise, heating or spontaneous radiation \cite{bassi_2013,carlesso_2022}. A bound inferred for mass-proportional CSL uses its own many-particle amplification law (Sec.~\ref{sec:csl_multi}). The conditional variance of Fig.~\ref{fig:grw_wigner_single} describes a trajectory, whereas interference probabilities in the unconditioned experiment follow from \( \hat\rho \).

\section{Continuous Spontaneous Localization Model}
\label{chap:csl}

Could the localization of a pointer arise through a continuous evolution that also respects the exchange symmetry of identical particles? In 1989, Pearle combined stochastic state-vector reduction with the spatial localization mechanism of GRW to obtain continuous collapse~\cite{csl_1989}. In 1990, Ghirardi, Pearle and Rimini formulated continuous spontaneous localization (CSL) for systems of identical particles~\cite{csl_1990}. They coupled the noise to a spatially smeared particle-number density. Since this density is invariant under exchange of identical particles, the evolution preserves the symmetry of their quantum state.

In this proposed resolution of the measurement problem, the noise changes the weights of the pointer branches continuously. When the branches have distinguishable density profiles and Hamiltonian mixing between them is negligible during localization, a trajectory approaches one branch with probability given by its initial Born weight~\cite{csl_1990,bassi_ghirardi_2003}. The noise acts throughout the evolution, including in the absence of a measurement.

We use the mass-proportional version of CSL, in which the coupling of each constituent to a common noise field is proportional to its mass. In 1994, Pearle and Squires showed that this choice suppresses the leading contribution to collapse-induced internal excitation in the long-wavelength regime~\cite{pearle_squires_1994}. The common field also correlates the noise acting on nearby constituents, so CSL predicts how localization depends on the mass distribution of a body (Sec.~\ref{sec:csl_multi}). At matched localization lengths and single-particle decoherence rates, CSL and GRW give the same noise-averaged dynamics for a single particle under the same Hamiltonian. How do the individual trajectories differ?

We state the model (Sec.~\ref{sec:structure}) and reduce it to a single particle in one dimension (Sec.~\ref{sec:derivation}). In the long-wavelength limit, we solve the conditional dynamics for Gaussian states and check the solution with QuTiP (Sec.~\ref{sec:csl_gaussian}). We then derive the averaged dynamics in phase space (Sec.~\ref{sec:csl_wigner}) and compare conditional trajectories (Sec.~\ref{sec:grw_to_csl}). We close with many-particle bodies and experimental constraints (Secs.~\ref{sec:csl_multi}--\ref{sec:csl_comparison}).

\begin{figure}[t]
\centering
\includegraphics[width=\linewidth]{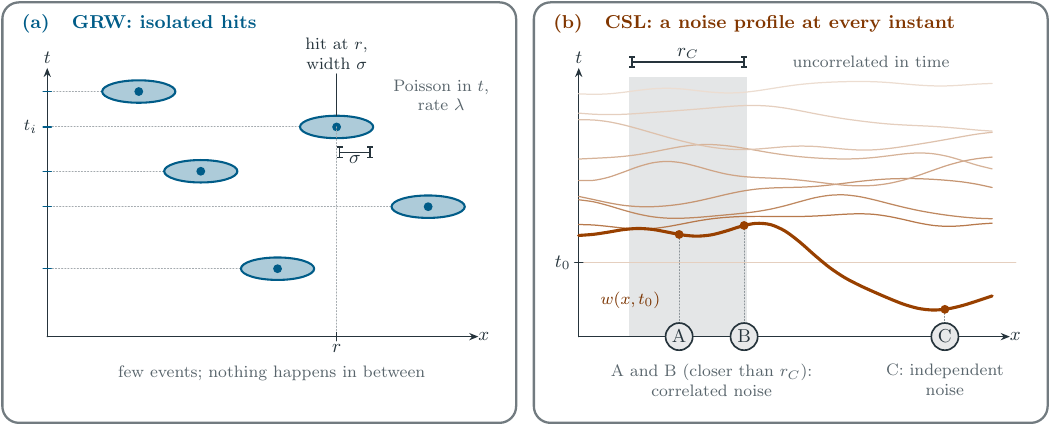}
\caption{Schematic comparison of GRW (blue) and CSL (orange). (a) GRW localizes a particle through isolated Poisson hits at rate \( \lambda \), each a Gaussian of width \( \sigma \) at a random center \( r \) and time \( t_i \). (b) CSL couples the particles to a field \( w(x,t) \) that is white in time and has spatial correlation length \( r_C \). Particles A and B, closer than \( r_C \), feel correlated noise. Particle C illustrates the large-separation limit in which those correlations are negligible. Not to scale.}
\label{fig:hits_vs_noise}
\end{figure}

Figure~\ref{fig:hits_vs_noise} contrasts the two pictures.

\subsection{Mathematical Formulation}
\label{sec:structure}

\subsubsection{Mass Density and Noise Field}
We begin with the mass density, which specifies how strongly the noise couples to each constituent and where it acts. For \( N \) particles with masses \( m_j \) and position operators \( \hat{\mathbf{q}}_j \), the mass density operator is
\begin{equation}
    \hat{M}(\mathbf{x}) = \sum_{j=1}^N m_j\, \delta^{(3)}(\mathbf{x} - \hat{\mathbf{q}}_j).
    \label{eq:mass_multi}
\end{equation}
It couples to a noise field \( W_t(\mathbf{x}) \). The noise is white in time and Gaussian-correlated in space \cite{csl_1990,bassi_2013,carlesso_2022}:
\begin{equation}
    \mathbb{E}[dW_t(\mathbf{x})] = 0, \qquad
    \mathbb{E}[dW_t(\mathbf{x})\, dW_t(\mathbf{y})] = \mathcal{D}(\mathbf{x}-\mathbf{y})\, dt, \qquad
    \mathcal{D}(\mathbf{x}) = \frac{\lambda}{m_0^2} \exp\left(-\frac{|\mathbf{x}|^2}{4r_C^2}\right).
    \label{eq:csl_noise_corr}
\end{equation}
Here \( \lambda \) is the collapse rate, \( r_C \approx 10^{-7}\,\mathrm{m} \) is the correlation length, and \( m_0 \) is a reference mass (the atomic mass unit). With this convention, a single nucleon in a superposition of two positions much farther apart than \( r_C \) loses coherence at the rate \( \lambda \). This is the same as in GRW (Eq.~\eqref{eq:csl_decoherence} below). One can also use a smeared mass density with delta-correlated noise \cite{bassi_2013}.

\subsubsection{Stochastic Schr\"odinger Equation and Master Equation}
The CSL dynamics is defined by the It\^o equation
\begin{align}
    d|\psi_t\rangle &= \Bigg[-\frac{i}{\hbar}\hat{H}dt + \int d^3x\, \hat A_t(\mathbf{x})\, dW_t(\mathbf{x})
    - \frac{1}{2} \iint d^3x\, d^3y\, \mathcal{D}(\mathbf{x}-\mathbf{y})\,\hat A_t(\mathbf{x})\hat A_t(\mathbf{y})\, dt\Bigg]|\psi_t\rangle,
    \label{eq:csl_dynamics}
\end{align}
with \( \hat A_t(\mathbf{x}) = \hat{M}(\mathbf{x}) - \langle\hat{M}(\mathbf{x})\rangle_t \). The expectation-value subtraction makes the evolution nonlinear and the response to the noise state dependent. Together with the It\^o drift it preserves the norm~\cite{bassi_ghirardi_2003}. The Wiener increments have the state-independent covariance in Eq.~\eqref{eq:csl_noise_corr}.

Each realization of the Wiener field gives a conditional pure state. For the ensemble, we average the projectors onto those states. The terms that depend on the current state cancel in this average, leaving a linear equation for the density operator.

\begin{proposition}[Averaged dynamics]
\label{thm:csl_state}
The density operator \( \hat\rho(t) = \mathbb{E}\big[|\psi_t\rangle\langle\psi_t|\big] \) obeys the Lindblad equation
\begin{equation}
    \frac{d\hat\rho}{dt} = -\frac{i}{\hbar}[\hat H,\hat\rho] - \frac{1}{2} \iint d^3x\, d^3y\, \mathcal{D}(\mathbf{x}-\mathbf{y}) \big[\hat{M}(\mathbf{x}),\big[\hat{M}(\mathbf{y}),\hat\rho\big]\big].
    \label{eq:csl_lindblad}
\end{equation}
\end{proposition}
\begin{proof}
Let \( \hat P = |\psi\rangle\langle\psi| \). The It\^o product rule gives \( d\hat P = d|\psi\rangle\langle\psi| + |\psi\rangle d\langle\psi| + d|\psi\rangle d\langle\psi| \). The terms linear in \( dW_t \) have zero mean. The It\^o term gives \( \iint \mathcal{D}\, \hat A(\mathbf{x})\hat P\hat A(\mathbf{y})\,dt \). The drift gives \( -\frac12\iint \mathcal{D}\, \{\hat A(\mathbf{x})\hat A(\mathbf{y}), \hat P\}\,dt \). Together they give \( -\frac12\iint\mathcal{D}\,[\hat A(\mathbf{x}),[\hat A(\mathbf{y}),\hat P]]\,dt \). The operators \( \hat A \) and \( \hat M \) differ only by a c-number, so the double commutator equals \( [\hat M(\mathbf{x}),[\hat M(\mathbf{y}),\hat P]] \). This is linear in \( \hat P \). Averaging gives Eq.~\eqref{eq:csl_lindblad}.
\end{proof}

\subsection{Single Particle in One Dimension}
\label{sec:derivation}
We first isolate the effect of the collapse term on one particle. For a particle of mass \( m \), the mass density is \( \hat M(\mathbf{x}) = m\,\delta^{(3)}(\mathbf{x} - \hat{\mathbf{q}}) \). In the position representation, the double commutator in Eq.~\eqref{eq:csl_lindblad} gives \( 2m^2[\mathcal{D}(0) - \mathcal{D}(\mathbf{q}-\mathbf{q}')]\rho(\mathbf{q},\mathbf{q}') \) (Appendix~\ref{app:csl_single}). The difference of the two noise correlations sets the loss of coherence:
\begin{equation}
    \frac{\partial \rho(\mathbf{q},\mathbf{q}')}{\partial t}\Big|_{\text{coll}} = -\Gamma\left(1 - e^{-|\mathbf{q}-\mathbf{q}'|^2/(4r_C^2)}\right)\rho(\mathbf{q},\mathbf{q}'),
    \qquad \Gamma = \frac{\lambda m^2}{m_0^2}.
    \label{eq:csl_decoherence}
\end{equation}
To reduce the problem to one dimension, suppose a transverse potential confines the particle to the \( x \)-axis, with the transverse ground-state width much smaller than \( r_C \). In this narrow-confinement approximation we evaluate the kernel on the line, which gives
\begin{equation}
    \frac{\partial \rho(x,x')}{\partial t} = -\frac{i}{\hbar}\big(H_x - H_{x'}\big)\rho(x,x') - \Gamma\left(1 - e^{-(x-x')^2/(4r_C^2)}\right)\rho(x,x').
    \label{eq:csl_1d_master}
\end{equation}
This is the GRW equation~\eqref{eq:grw_decoherence} with \( \sigma \to r_C \) and \( \lambda \to \Gamma \). The matching one-dimensional stochastic equation, which we use below, is
\begin{equation}
    d\psi(q) = \left[ -\frac{i}{\hbar}H\,dt + \big(\xi_t(q) - \langle \xi_t\rangle\big) - \frac{1}{2}\Big(\mathcal{D}_1(0) - 2(\mathcal{D}_1 * n)(q) + \langle \mathcal{D}_1 * n\rangle\Big)dt\right]\psi(q),
    \label{eq:csl_1d_sse}
\end{equation}
where \( n = |\psi|^2 \), \( \langle\cdot\rangle \) denotes the average with \( n \), \( \mathcal{D}_1(u) = \Gamma e^{-u^2/(4r_C^2)} \), and \( \xi_t(q) \) is a Gaussian field with \( \mathbb{E}[\xi_t(q)\xi_t(q')] = \mathcal{D}_1(q - q')\,dt \). We integrate this equation numerically in Sec.~\ref{chap:trajectories}. Appendix~\ref{app:csl_single} shows two things. Eq.~\eqref{eq:csl_1d_sse} preserves the norm. Its average is Eq.~\eqref{eq:csl_1d_master}, because all state-dependent terms cancel.

\subsection{Long-Wavelength Limit and Gaussian Localization}
\label{sec:csl_gaussian}
When the state occupies a region much smaller than \( r_C \), its appreciable coherences sample the nearly quadratic part of the kernel. In that regime we expand the decoherence function, \( 1 - e^{-u^2/(4r_C^2)} \approx u^2/(4r_C^2) \), and Eq.~\eqref{eq:csl_1d_master} becomes
\begin{equation}
    \frac{d\hat\rho}{dt} = -\frac{i}{\hbar}[\hat H,\hat\rho] - \frac{\eta}{2}\,[\hat x,[\hat x,\hat\rho]],
    \qquad \eta = \frac{\Gamma}{2 r_C^2} = \frac{\lambda m^2}{2 m_0^2 r_C^2}.
    \label{eq:csl_lw_master}
\end{equation}
This is the quantum mechanics with universal position localization (QMUPL) model of Di\'osi \cite{diosi_1989}. Bassi analyzed its free-particle dynamics in detail \cite{bassi_2005}. Its stochastic unraveling uses a single scalar Wiener process \( W_t \),
\begin{equation}
    d\psi = \left[-\frac{i}{\hbar}H\, dt + \sqrt{\eta}\,(\hat x - \langle \hat x\rangle_t)\, dW_t - \frac{\eta}{2}(\hat x - \langle \hat x\rangle_t)^2 dt\right]\psi,
    \label{eq:csl_1d_final}
\end{equation}
The reason is that, on the scale of the wave packet, the noise field is uniform up to a linear gradient. The variance of this gradient is \( -\mathcal D_1''(0)\,dt = \eta\,dt \) (Appendix~\ref{app:csl_single}). This is the limit of a packet small compared with \( r_C \), not \( r_C \to 0 \). Equation~\eqref{eq:csl_1d_final} has the form of the stochastic Schr\"odinger equation for continuous (homodyne-type) measurement of position, with measurement operator \( \sqrt\eta\,\hat x \). This is how we solve it with QuTiP below.

\paragraph{Gaussian states.} Within this long-wavelength model, Eq.~\eqref{eq:csl_1d_final} preserves the Gaussian form and allows an exact solution. We write \( \psi \propto \exp[-a(t)\,x^2 + b(t)\,x] \) and apply It\^o's rule to \( \ln\psi \) (Appendix~\ref{app:riccati}). The width parameter then obeys the \emph{deterministic} Riccati equation
\begin{equation}
    \frac{da}{dt} = \eta - \frac{2i\hbar}{m}\,a^2,
    \label{eq:csl_width_ode}
\end{equation}
while the noise enters only through \( b(t) \), that is, through the motion of the packet's center. The exact solution is \( a(t) = \alpha\tanh(\beta t + \operatorname{artanh}[a(0)/\alpha]) \), with \( \beta = \sqrt{2i\hbar\eta/m} \) and \( \alpha = \eta/\beta \) (Eq.~\eqref{eq:app_riccati_sol}). The stable fixed point is \( a_\infty = \alpha = \sqrt{\eta m/(2\hbar)}\; e^{-i\pi/4} \). So every trajectory approaches the same position variance
\begin{equation}
    \sigma_x^2(\infty) = \frac{1}{4\operatorname{Re} a_\infty} = \frac{1}{2}\sqrt{\frac{\hbar}{m\eta}},
    \label{eq:csl_asymptotic_width}
\end{equation}
on the timescale \( \tau_{\text{loc}} = \frac12\sqrt{m/(\hbar\eta)} \) \cite{diosi_1989,bassi_2005}. In the broad-initial-packet limit of the QMUPL solution, \( \operatorname{Re}a \approx \eta t \) at early times. The variance then decreases as \( 1/(4\eta t) \) before it saturates. For this asymptote to describe the full CSL model self-consistently, we need \( \sigma_x(\infty) \ll r_C \).

Take a single nucleon with \( \lambda = 10^{-16}\,\mathrm{s}^{-1} \) and \( r_C = 10^{-7}\,\mathrm{m} \). Equation~\eqref{eq:csl_asymptotic_width} would give a width of several centimeters, far beyond \( r_C \), so the long-wavelength formula cannot predict the stationary width there. In the full model the fixed-separation decoherence rate is bounded by the effective single-nucleon collapse rate. At this benchmark rate, the resulting coherence loss is negligible over ordinary laboratory times.

\begin{figure}[t]
\centering
\includegraphics[width=\linewidth]{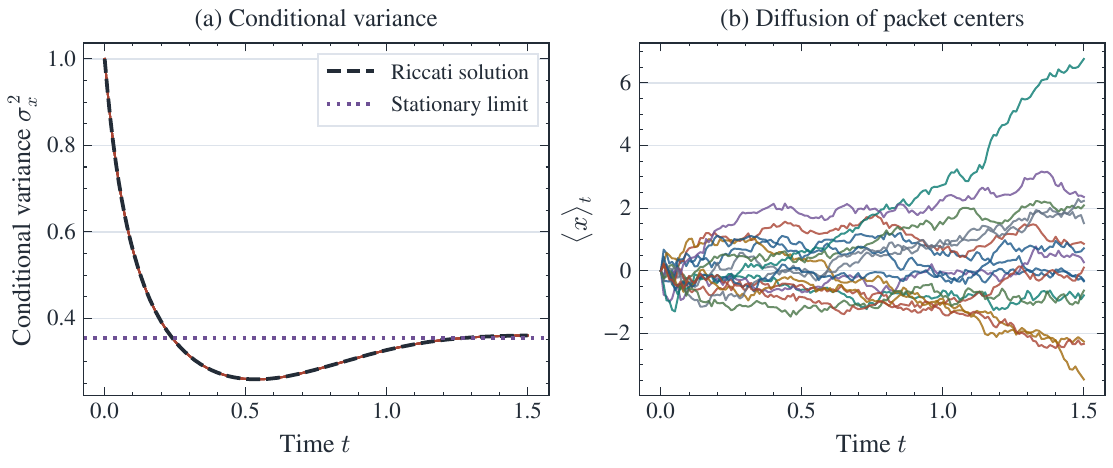}
\caption{Long-wavelength CSL (QMUPL) dynamics computed with QuTiP \texttt{ssesolve} (\( \hbar = m = 1 \), \( \eta = 2 \), 16 trajectories). (a) Conditional variance of each trajectory (colored, indistinguishable) and the deterministic Riccati solution of Eq.~\eqref{eq:csl_width_ode} (dashed). The dotted line is the asymptote~\eqref{eq:csl_asymptotic_width}. (b) The centers \( \langle x\rangle_t \) of the same trajectories diffuse.}
\label{fig:csl_qmupl}
\end{figure}

\paragraph{Validation with QuTiP.} We used the stochastic Schr\"odinger equation solver \texttt{ssesolve} of QuTiP 5 to test the Riccati prediction against a spatial-grid solution of Eq.~\eqref{eq:csl_1d_final} \cite{qutip1,qutip2,qutip5}. We used a grid of 160 points with a spectral kinetic operator and the order-1.0 strong Platen scheme with \( dt = 2\times10^{-4} \). Figure~\ref{fig:csl_qmupl} shows 16 trajectories for \( \eta = 2 \) (\( \hbar = m = 1 \)), all starting from a Gaussian of variance 1. The packet centers follow independent random paths. In every sampled run the conditional variance agrees with the noise-independent solution of Eq.~\eqref{eq:csl_width_ode} to within \( 3\times10^{-4} \).

\subsection{Wigner-Function Dynamics and Equivalence with GRW}
\label{sec:csl_wigner}
We now ask what an observer sees who averages over the noise. In phase space the answer is simple. The Wigner transform of Eq.~\eqref{eq:csl_1d_master} follows exactly as for GRW (Sec.~\ref{sec:grw_master}):
\begin{equation}
    \frac{\partial W}{\partial t} = -\frac{p}{m}\frac{\partial W}{\partial x} + \Gamma\left[(G_{r_C} * W)(x,p) - W(x,p)\right],
    \qquad G_{r_C}(p) = \frac{r_C}{\hbar\sqrt{\pi}}\, e^{-r_C^2 p^2/\hbar^2},
    \label{eq:csl_wigner_me}
\end{equation}
in agreement with Ref.~\cite{tevrugt_2021}. \emph{For a single particle in one dimension, the noise-averaged dynamics of GRW and CSL therefore coincide when \( \sigma = r_C \) and \( \Gamma = \lambda m^2/m_0^2 \) equals the GRW rate.} Since the two models give the same \( \hat\rho \), they give the same probabilities for measurements on the unconditioned state. Their individual trajectories (Sec.~\ref{sec:grw_to_csl} and Sec.~\ref{chap:trajectories}) and their many-particle behavior (Sec.~\ref{sec:csl_multi}) require separate comparisons.

In the long-wavelength limit we can expand the convolution to second order, \( G_{r_C} * W - W \approx \frac{\hbar^2}{4r_C^2}\,\partial_p^2 W \) (Appendix~\ref{app:wigner_collapse}). This gives the Fokker--Planck equation
\begin{equation}
    \frac{\partial W}{\partial t} = -\frac{p}{m}\frac{\partial W}{\partial x} + \frac{\eta\hbar^2}{2}\,\frac{\partial^2 W}{\partial p^2},
    \label{eq:csl_fp}
\end{equation}
which is exact for Eq.~\eqref{eq:csl_lw_master}. The averaged state undergoes momentum diffusion, \( d\langle p^2\rangle/dt = \eta\hbar^2 \). It heats and spreads, but it does not localize. Now take a superposition of two packets separated by \( d \). Eq.~\eqref{eq:csl_1d_master} predicts a coherence decay rate \( \Gamma(1 - e^{-d^2/(4r_C^2)}) \). This saturates at \( \Gamma \) for \( d \gg r_C \). Eq.~\eqref{eq:csl_fp} predicts \( \eta d^2/2 = \Gamma d^2/(4r_C^2) \), which grows without bound. Sec.~\ref{chap:negativity} studies what this difference means for Wigner negativity.

\subsection{Conditional Localization across Regimes: from GRW to CSL}
\label{sec:grw_to_csl}
The averaged dynamics coincide, but the conditional states do not. Here we compare the two models for the same parameters, from rare to frequent localization. We use \( \sigma = r_C \) and \( \lambda = \Gamma \) for both models, and we measure lengths in units of \( \sigma \). We vary the single dimensionless parameter \( \Lambda = \lambda m\sigma^2/\hbar \) of Eq.~\eqref{eq:Lambda}. For each \( \Lambda \), we compute the time-averaged stationary conditional variance by three methods.
(i) GRW with the exact Gaussian algorithm of Sec.~\ref{sec:grw_numerical}.
(ii) CSL with the \emph{full} Gaussian noise correlation, Eq.~\eqref{eq:csl_1d_sse}, integrated on a grid (Appendix~\ref{app:numerics}).
(iii) The QMUPL value~\eqref{eq:csl_asymptotic_width}. In these units it reads \( \sigma_x^2/(\sigma^2/2) = \sqrt{2/\Lambda} \) (Appendix~\ref{app:riccati}).
The GRW reset approximation reads \( 1 + 2/\Lambda^2 \) in the same units (Appendix~\ref{app:gauss_maps}).

\begin{figure}[t]
\centering
\includegraphics[width=0.72\linewidth]{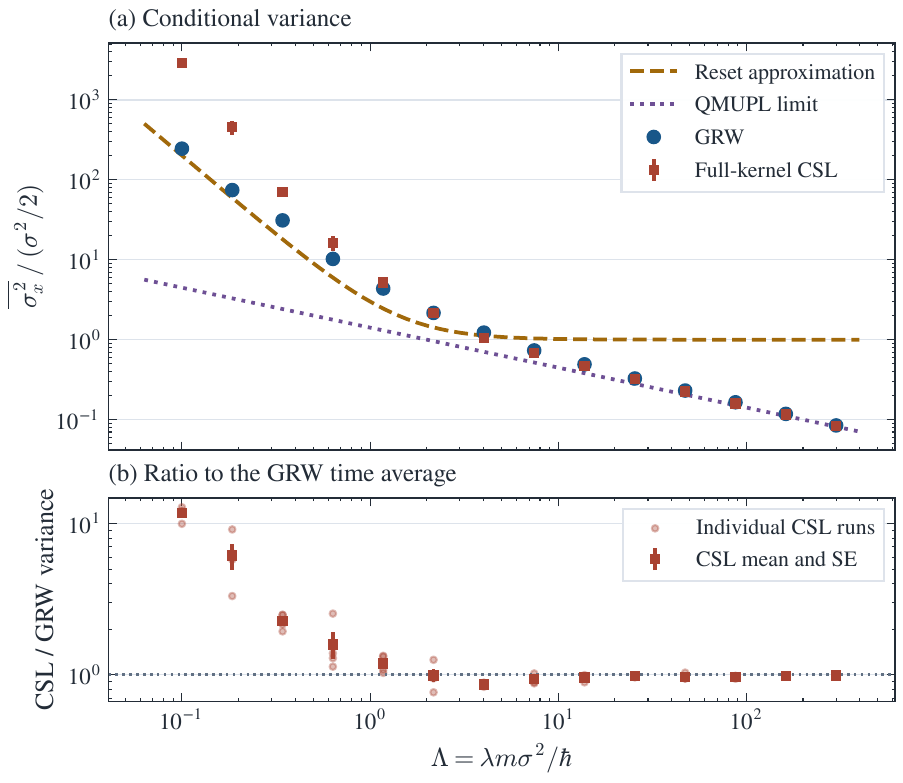}
\caption{(a) Time-averaged conditional position variance in units of \( \sigma^2/2 \). Circles give one long GRW Gaussian trajectory per value of \( \Lambda \). Squares show the mean of four full-kernel CSL grid trajectories, with one sample standard error across trajectory means. Dashed and dotted curves show the GRW reset estimate and the QMUPL limit. (b) The CSL estimates divided by the corresponding GRW time average, with individual CSL runs shown as small points. The uncertainty shown comes from the sampled CSL runs.}
\label{fig:regimes}
\end{figure}

The numerical estimates separate at low \( \Lambda \). At \( \Lambda=0.10 \), 0.185 and 0.343, the mean CSL conditional variance is about 12, 6.1 and 2.3 times the GRW estimate, respectively. For the four values below \( \Lambda=1 \), the relative standard error of the CSL mean is about 5\% to 20\%. A scaling exponent at low \( \Lambda \) would require further checks of the time step, the grid and the averaging period.

At the two sampled values near \( \Lambda=2 \) and 4, the CSL-to-GRW ratios are 0.99 and 0.86, respectively. For the sampled values above 10, the ratios differ from unity by less than 5\%. At \( \Lambda=300 \), the GRW, CSL and QMUPL variances are 0.0845, 0.0838 and 0.0816 in the plotted units. These values are consistent with an approach to the QMUPL width in the narrow-packet, frequent-localization limit. Equality of the averaged density matrices follows independently from the matched master equations.

\subsection{Many Particles: Compact and Extended Bodies}
\label{sec:csl_multi}
In CSL, all particles couple to the \emph{same} noise field through the mass density, Eq.~\eqref{eq:mass_multi}. What follows depends on how the particles are arranged relative to \( r_C \).

\paragraph{Particles far apart.} Suppose the particles are separated by much more than \( r_C \). Then the noise acting on different particles is uncorrelated, and each particle \( j \) decoheres independently at the rate \( \lambda m_j^2/m_0^2 \). The \( 1/N \) narrowing of the center-of-mass distribution is then the statistical effect of Sec.~\ref{sec:factorization}, as in GRW.

\paragraph{Rigid bodies.} Now take a rigid body with mass density \( \mu(\mathbf{x}) \), displaced as a whole. The double commutator in Eq.~\eqref{eq:csl_lindblad} then acts on the center of mass. We write the Gaussian correlation in Fourier space, \( e^{-|\mathbf{x}|^2/4r_C^2} = (r_C^3/\pi^{3/2})\int d^3k\, e^{-k^2r_C^2} e^{i\mathbf{k}\cdot\mathbf{x}} \). The decoherence function of a superposition with displacement \( \mathbf{d} \) is then (Appendix~\ref{app:rigid})
\begin{equation}
    \Gamma_{\text{CSL}}(\mathbf{d}) = \frac{\lambda}{m_0^2}\, \frac{r_C^3}{\pi^{3/2}} \int d^3k\; e^{-k^2 r_C^2}\, |\tilde\mu(\mathbf{k})|^2 \left(1 - \cos\mathbf{k}\cdot\mathbf{d}\right),
    \label{eq:csl_rigid_general}
\end{equation}
where \( \tilde\mu(\mathbf{k}) = \int d^3x\, \mu(\mathbf{x})e^{-i\mathbf{k}\cdot\mathbf{x}} \) is the Fourier transform of the density \cite{bassi_2013,romero_isart_2011,nimmrichter_2013,ferialdi_bassi_2020}. For a point mass, \( \tilde\mu = m \), and Eq.~\eqref{eq:csl_decoherence} is recovered. For a body much smaller than \( r_C \), we have \( \tilde\mu \approx M \) over the relevant \( k \), and
\begin{equation}
    \Gamma_M(d) = \lambda\,\frac{M^2}{m_0^2}\left(1 - e^{-d^2/(4r_C^2)}\right),
    \label{eq:csl_rigid_rate}
\end{equation}
so the rate grows as the \emph{square} of the number of nucleons \( N_n = M/m_0 \). In GRW the growth is linear, \( N_n\lambda \), Eq.~\eqref{eq:grw_rigid_rate}. For bodies larger than \( r_C \), the factor \( |\tilde\mu(\mathbf{k})|^2 \) cuts off the integral. Only nucleons within about \( r_C \) of each other add coherently. The growth with \( N_n \) becomes linear again, with a much larger prefactor than in GRW. We evaluate Eq.~\eqref{eq:csl_rigid_general} for homogeneous spheres in Sec.~\ref{sec:rigid}.

\begin{figure}[t]
\centering
\includegraphics[width=\linewidth]{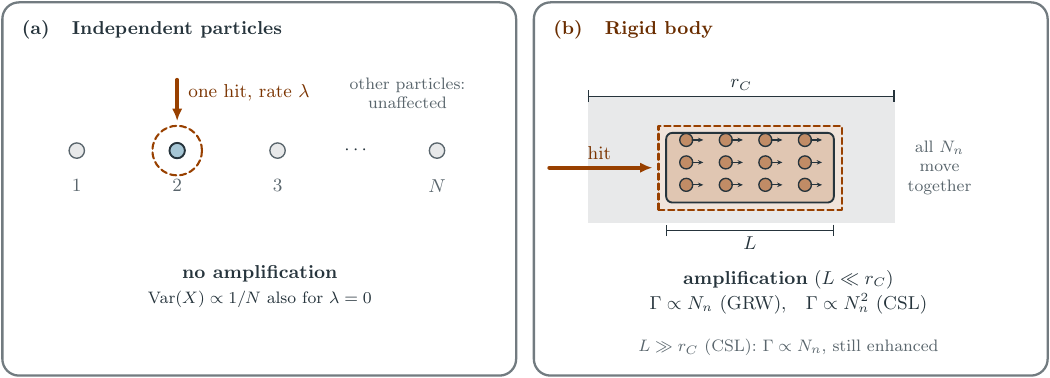}
\caption{Schematic of GRW hits on \( N \) independent particles (a) and on a rigid body of \( N_n \) constituents moving together (b). For independent particles each hit acts on one particle. The \( 1/N \) narrowing of the center-of-mass variance is statistical and is present at \( \lambda=0 \), so there is no amplification. For a rigid body, a hit on any constituent localizes the whole body. The rate grows as \( N_n \) (GRW) or \( N_n^2 \) (CSL) for size \( L\ll r_C \). For \( L\gg r_C \) the CSL growth crosses over to linear but still enhanced.}
\label{fig:rigid_vs_indep}
\end{figure}

Figure~\ref{fig:rigid_vs_indep} summarizes the difference between independent particles and a rigid body.

\subsection{Experimental Constraints}
\label{sec:csl_experimental}
Matter-wave interferometry with molecules and nanoparticles probes separation-dependent decoherence \cite{fein_2019,pedalino_2026}. Non-interferometric constraints come from force noise in ultracold cantilevers and layered sensors \cite{vinante_2017,vinante_2020}, rotational noise of LISA Pathfinder \cite{altamura_2025}, estimates of bulk heating \cite{adler_vinante_2018}, and spontaneous X-ray searches \cite{donadi_2021,xenon_2026}. Mechanical quantum states of macroscopic resonators have also been used to set bounds \cite{schrinski_2023}. For mass-proportional white-noise CSL, the XENONnT analysis gives \( \lambda/r_C^2 < 3.0\times10^{-3}\,\mathrm{s}^{-1}\mathrm{m}^{-2} \) at 90\% confidence \cite{xenon_2026}. At \( r_C=100\,\mathrm{nm} \), this gives \( \lambda < 3.0\times10^{-17}\,\mathrm{s}^{-1} \), below both the GRW-like CSL benchmark \(10^{-16}\,\mathrm{s}^{-1}\) and the higher range proposed by Adler \cite{adler_2007}. The X-ray bound depends on the assumed noise power at emission frequencies. A frequency cutoff can weaken the radiative bounds \cite{carlesso_2022,toros_2017}.

\subsection{Comparison of CSL and GRW}
\label{sec:csl_comparison}
Table~\ref{tab:grw_csl} summarizes the comparison developed in this and the previous section.

\begin{table}[t]
\centering
\caption{GRW and CSL for a free particle in one dimension and for rigid bodies.}
\label{tab:grw_csl}
\small
\begin{tabular}{p{0.24\linewidth}p{0.33\linewidth}p{0.33\linewidth}}
\hline
 & GRW & CSL \\
\hline
Collapse mechanism & Poisson hits, rate \( \lambda \), width \( \sigma \) & continuous noise, correlation length \( r_C \) \\
Averaged 1D dynamics & Eq.~\eqref{eq:grw_wigner_me} & Eq.~\eqref{eq:csl_wigner_me}: identical for \( \sigma = r_C \), \( \Gamma = \lambda \) \\
Decoherence, \( d \gg \sigma, r_C \) & saturates at \( \lambda \) & saturates at \( \Gamma = \lambda m^2/m_0^2 \) \\
Heating per dimension & \( \lambda\hbar^2/(4m\sigma^2) \) & \( \Gamma\hbar^2/(4mr_C^2) \) \\
Conditional width & sawtooth (\( \Lambda \ll 1 \)) & smooth relaxation \\
Rigid body, size \( \ll r_C \) & \( N_n\lambda \) & \( N_n^2\lambda \) \\
Rigid body, size \( \gg r_C \) & \( N_n\lambda \) & \( \propto N_n \), enhanced (Sec.~\ref{sec:rigid}) \\
\hline
\end{tabular}
\end{table}

\section{Same Averages, Different Trajectories}
\label{chap:trajectories}

For a single particle in one dimension, GRW and CSL have the same averaged dynamics when \( \sigma = r_C \) and the rates are matched (Sec.~\ref{sec:csl_wigner}). In a single realization, GRW changes the wave function by jumps, and CSL changes it by continuous diffusion. How do those different paths select a branch of a superposition of two separated packets?

We simulate the full dynamics of both models (Sec.~\ref{sec:traj_sims}) and test the ensemble averages against the solution of the common master equation (Sec.~\ref{sec:traj_average}). We then track how much weight each packet carries and when each trajectory first reaches a prescribed degree of localization (Secs.~\ref{sec:traj_branches} and~\ref{sec:traj_times}). Units are \( \hbar = 1 \), \( a = \sigma = r_C = 1 \) and \( \Gamma = \lambda = 1 \) (time in units of the inverse collapse rate).

\subsection{Simulations}
\label{sec:traj_sims}
The initial state is the cat state~\eqref{eq:cat} with separation \( d = 3a \), packet width \( s = 0.2a \) and mass \( m = 20 \) (streaming parameter \( \kappa = \hbar/(ma^2\Gamma) = 0.05 \)). Both models use 512 grid points on \( [-8,8) \). The GRW algorithm of Appendix~\ref{app:numerics} draws exponential waiting times and hit centers from Eq.~\eqref{eq:grw_Pr}. Between hits it propagates the wave function exactly on the Fourier grid. The CSL algorithm integrates Eq.~\eqref{eq:csl_1d_sse} with the full Gaussian noise correlation and a time step of \( 0.002 \).

\begin{figure}[t]
\centering
\includegraphics[width=\linewidth]{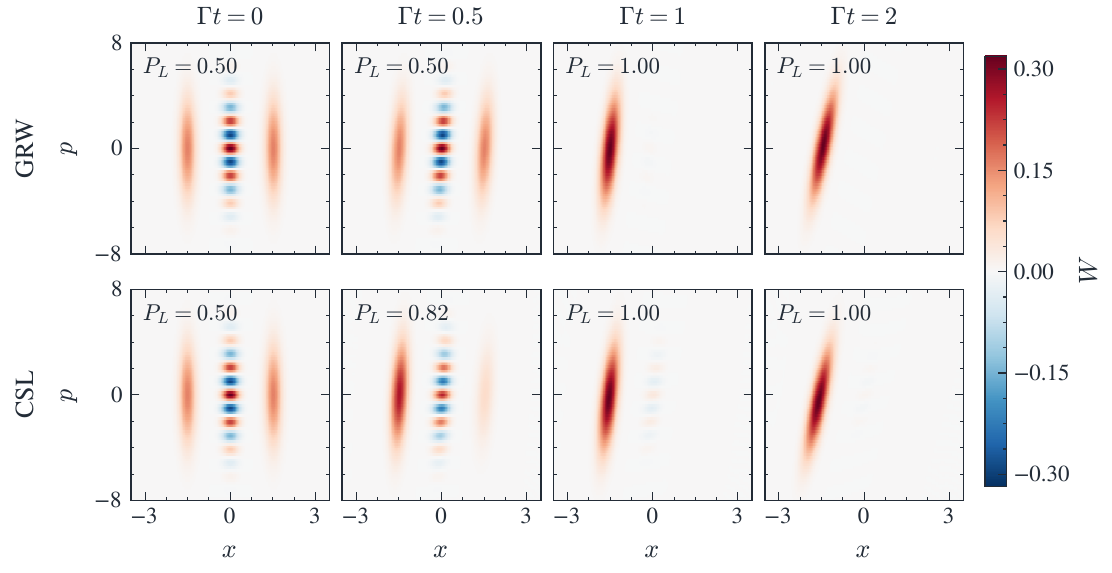}
\caption{Wigner functions of single trajectories for a cat state (\( d = 3a \), \( s = 0.2a \), \( \kappa = 0.05 \)) under GRW (top) and full-kernel CSL (bottom), at \( \Gamma t = 0, 0.5, 1, 2 \). The GRW trajectory has hits at \( \Gamma t = 0.85 \) and \( 1.02 \). \( P_L \) is the weight of the left half-line. Common color scale.}
\label{fig:traj_snapshots}
\end{figure}

Figure~\ref{fig:traj_snapshots} shows one trajectory of each model. The GRW state evolves freely until the first hit at \( t = 0.85 \). The hit is centered near the left packet. It multiplies the right packet by a factor \( \approx e^{-d^2/(2\sigma^2)} \) in amplitude, and the fringes disappear at once. In the CSL trajectory the weights of the two packets drift continuously (\( P_L = 0.82 \) at \( t = 0.5 \)). The fringes and the losing packet fade gradually. In both examples the final snapshots show the weight concentrated in one packet.

\subsection{The Averages Coincide}
\label{sec:traj_average}
Here we check that the trajectories are consistent with the master equation. Averaging \( |\psi\rangle\langle\psi| \) over trajectories gives the solution of the common master equation (Proposition~\ref{thm:csl_state} and Eq.~\eqref{eq:grw_master}). We tested this for a cat with \( d=3 \), \( s=0.3 \) and \( m=2 \) at \( t=1 \). We compared the averages of 800 trajectories with the split-step density-matrix calculation. The maximum differences in \(W\) were about \( 3.0\times10^{-3} \) for GRW and \( 2.3\times10^{-3} \) for CSL at \( \Delta t=0.004 \). The reference peak value is about 0.14. The negativities agree within 2\%. Appendix~\ref{app:numerics} describes the comparison at a second CSL time step.

\subsection{Branch Weights: What Agrees and What Differs}
\label{sec:traj_branches}
We first describe each run by the weights \( P_L \) and \( P_R = 1 - P_L \) carried by the two packets. For the symmetric initial cat, \( \mathbb{E}[P_L] = 1/2 \) at all times in both models, consistent with the initial Born weight. To track the interference in a single run, we use the \emph{branch coherence} \( \sqrt{P_LP_R} = |c_Lc_R| \), the modulus of the product of the two branch amplitudes.

In the reduced two-branch description, the packets are much narrower than \( a \) and we neglect free motion during collapse. Appendix~\ref{app:martingale} then shows that in CSL \( P_L \) is a martingale. Given its current value, its expected future value is the same. It obeys \( dP_L = \kappa_d P_L(1 - P_L)\,dB_t \), with \( \kappa_d^2 = 8\Gamma f(d) \). The appendix also shows that
\begin{equation}
\mathbb{E}\left[\sqrt{P_LP_R}\right](t) = \frac12\, e^{-\Gamma f(d)\,t}, \qquad f(d) = 1 - e^{-d^2/(4a^2)},
\label{eq:branch_coherence}
\end{equation}
in \emph{both} models. In GRW each hit multiplies \( \mathbb{E}[\sqrt{P_LP_R}] \) by exactly \( e^{-d^2/(4\sigma^2)} \). Equation~\eqref{eq:branch_coherence} is the trajectory-level form of the coherence decay of Eq.~\eqref{eq:grw_decoherence}. Ref.~\cite{abbh_2001} discussed the related algebraic decay of the variance of a martingale collapse process.

Thus both models give the same mean branch coherence. To compare fluctuations between runs, we examine its second moment, with a normalization to the initial value. In CSL, \( \mathbb{E}[d(P_LP_R)] = -\kappa_d^2\,\mathbb{E}[(P_LP_R)^2]\,dt \), so the equation depends on a higher moment. In GRW with \( d \gg \sigma \), each hit sets \( P_LP_R \) nearly to zero, so \( \mathbb{E}[4P_LP_R] \approx e^{-\Gamma t} \). Appendix~\ref{app:martingale} gives rigorous lower bounds, \( \mathbb{E}[4P_LP_R] \ge e^{-\lambda t} \) for GRW and \( \ge e^{-2\Gamma f(d)t} \) for CSL.

\begin{figure}[t]
\centering
\includegraphics[width=\linewidth]{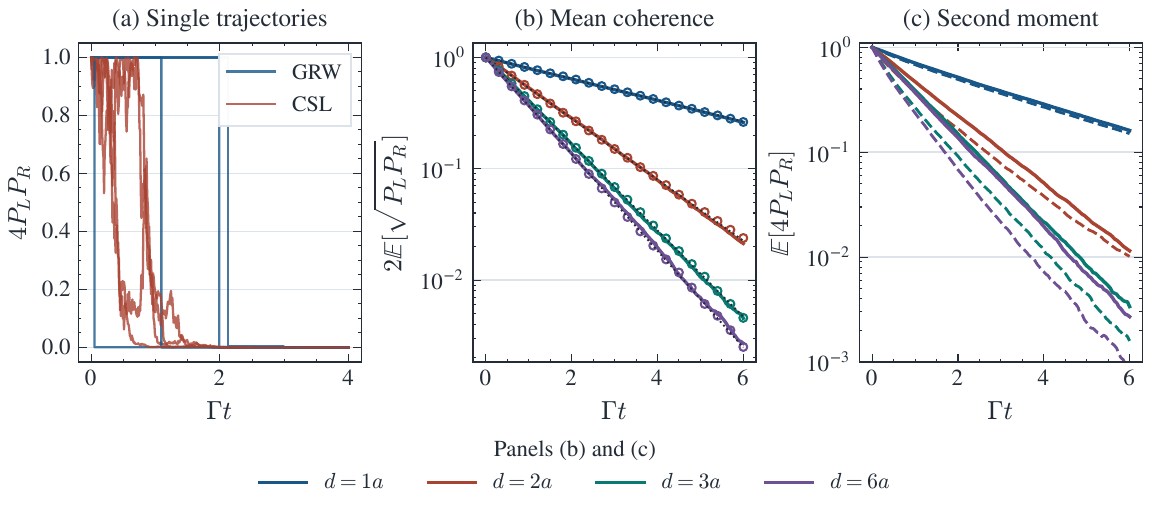}
\caption{Branch statistics of cat states (reduced two-branch models, \( s \ll a \), no streaming; \( 2\times10^4 \) trajectories). (a) Four trajectories of \( 4P_LP_R \) for \( d = 3a \): GRW (blue) jumps, CSL (red) diffuses. (b) Normalized mean branch coherence \( 2\mathbb{E}[\sqrt{P_LP_R}] \): GRW (lines) and CSL (circles) coincide with \( e^{-\Gamma f(d)t} \) (dotted), Eq.~\eqref{eq:branch_coherence}. (c) The second moment \( \mathbb{E}[4P_LP_R] \) differs: GRW solid, CSL dashed.}
\label{fig:branches}
\end{figure}

We simulated the reduced two-branch models, which describe the limit \( s \ll a \), \( \kappa \to 0 \), using \( 2\times10^4 \) trajectories each for \( d = 1, 2, 3, 6 \). Figure~\ref{fig:branches}(b) shows agreement with Eq.~\eqref{eq:branch_coherence} for both models within Monte Carlo error. Panel (c) shows that \( \mathbb{E}[4P_LP_R] \) differs between the models. For \( d = 3a \) at \( \Gamma t = 3 \), the full grid simulations give \( 0.073 \) for GRW and \( 0.033 \) for CSL. The reduced-model curves separate at the sampled larger separations \( d=2a,3a,6a \). At \( d = a \), a GRW hit suppresses a branch only partially and the two numerical curves are close.

\subsection{Collapse Times}
\label{sec:traj_times}
How long does a trajectory take to pick one packet? We define the collapse time \( \tau_c \) as the first time that \( \min(P_L,P_R)<10^{-3} \). This threshold is a choice, so the collapse time is a statistic of the simulated trajectories. For GRW in the large-separation limit at fixed threshold, a first hit almost always crosses it. The reference survival curve is then \( e^{-\Gamma t} \). For CSL the reduced branch weights diffuse. The first-passage approximation in Appendix~\ref{app:martingale} gives \( \mathbb{E}[\Gamma\tau_c]\simeq \ell/[4 f(d)] \) and \( \mathrm{CV}\simeq\sqrt{2/\ell} \). Here \( \ell=\ln999 \), and CV is the coefficient of variation (standard deviation divided by mean).

The simulations end at \( \Gamma t=6 \). Each point on a survival curve is the fraction of trajectories that have yet to cross the threshold. Table~\ref{tab:times} reports the restricted mean of \( \min(\Gamma\tau_c,6) \). Trajectories still uncrossed at the end are right-censored and contribute the full observation-window duration to this mean.

At \( d=6a \), fewer than 0.3\% of trajectories are censored in each model. The restricted means are about 1.00 (GRW) and 1.74 (CSL). The CVs among observed crossings are about 0.97 and 0.52, respectively. At \( d=a \), roughly 60\% are censored, so the restricted means describe the observation window only. Estimating an unrestricted mean would require longer simulations or assumptions about the unobserved tail.

\begin{table}[t]
\centering
\caption{Collapse-time statistics with threshold \( 10^{-3} \), based on \( 2\times10^4 \) reduced-model trajectories per kernel and separation. The restricted mean is \( \mathbb{E}[\min(\Gamma\tau_c,6)] \), with one Monte Carlo standard error.}
\label{tab:times}
\begin{tabular}{ccccc}
\hline
 & \multicolumn{2}{c}{GRW} & \multicolumn{2}{c}{CSL} \\
\( d/a \) & fraction crossed & restricted mean & fraction crossed & restricted mean \\
\hline
1 & 0.407 & \(5.131\pm0.010\) & 0.397 & \(5.347\pm0.007\) \\
2 & 0.948 & \(2.368\pm0.012\) & 0.962 & \(2.702\pm0.009\) \\
3 & 0.992 & \(1.333\pm0.009\) & 0.994 & \(1.937\pm0.007\) \\
6 & 0.997 & \(1.003\pm0.007\) & 0.997 & \(1.740\pm0.006\) \\
\hline
\end{tabular}
\end{table}

\begin{figure}[t]
\centering
\includegraphics[width=\linewidth]{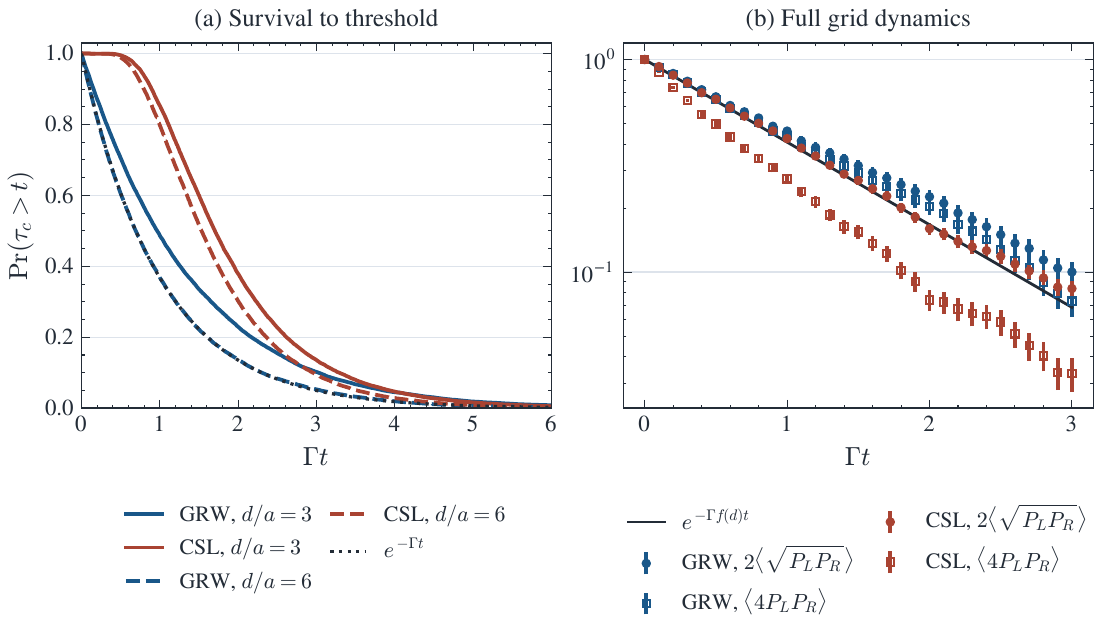}
\caption{(a) Fraction of reduced-model trajectories that have yet to cross the collapse threshold, with the exponential first-hit reference. (b) Full grid means of \( 2\sqrt{P_LP_R} \) and \( 4P_LP_R \) at \( d=3a \), \( s=0.2a \), and \( \kappa=0.05 \), with one pointwise Monte Carlo standard error from 480 trajectories per model. The line is the reduced-model coherence reference \( e^{-\Gamma f(d)t} \).}
\label{fig:times}
\end{figure}

\paragraph{Full dynamics.} The reduced models ignore the finite packet width and free motion. Do the full simulations agree with them? Figure~\ref{fig:times}(b) compares the reduced-model coherence prediction with full grid simulations at \( d=3a \), \( s=0.2a \), \( \kappa=0.05 \), using 480 trajectories per model. At \( \Gamma t=3 \), the full grid means of \( 4P_LP_R \) are approximately 0.073 for GRW and 0.033 for CSL. The coherence reference holds only in the narrow-packet, no-streaming limit. The plotted uncertainties reflect trajectory sampling at the chosen grid and time step.

\subsection{What Is Observable?}
\label{sec:traj_observable}
The mean branch weights are populations of the averaged state. In the reduced model used here, the mean branch coherence likewise reduces to the coherence of \( \hat\rho \). By comparison, \( \mathbb{E}[P_LP_R] \) and the distribution of \( \tau_c \) depend nonlinearly on the conditional state or its history.

For measurements on the unconditioned single-particle state, each outcome probability is linear in \( \hat\rho \) (it has the form \( \operatorname{Tr}\hat\rho\hat E \) for some effect \( \hat E \)), and \( \hat\rho \) is the same in both models. Thus those measurements cannot distinguish the two trajectory distributions. This is an instance of the general result that many pure-state decompositions can give the same mixed state. The matched master equation gives empirical equivalence for those measurements \cite{bassi_2013,bassi_ghirardi_2003}. Within each model, the paths still describe how fast and how abruptly the state localizes into a definite branch, the process that collapse models were designed to describe.

\begin{figure}[t]
\centering
\includegraphics{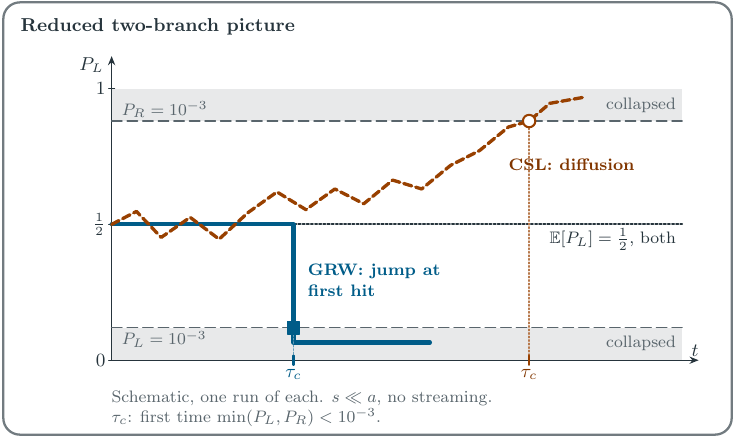}
\caption{Schematic of the reduced two-branch model (\( s\ll a \), no streaming, large separation). One run of each model is shown. A GRW path (blue) stays at \( P_L=1/2 \) until one hit crosses the threshold, whereas a CSL path (orange, dashed) diffuses and reaches it later. Shaded bands mark the collapsed region, and \( \tau_c \) is the first crossing time. The dotted line is \( \mathbb{E}[P_L]=1/2 \), the same for both models.}
\label{fig:two_paths}
\end{figure}

Figure~\ref{fig:two_paths} shows one run of each model in the reduced two-branch picture: the paths differ, although the mean is the same.

\section{Exact Phase-Space Dynamics and Wigner Negativity}
\label{chap:negativity}

We compare two descriptions of the noise-averaged dynamics of a free particle. The \emph{full} equation uses the Gaussian decoherence function \( \Gamma[1 - e^{-y^2/(4a^2)}] \) (Eqs.~\eqref{eq:grw_wigner_me} and~\eqref{eq:csl_wigner_me}; \( a = \sigma \) for GRW and \( a = r_C \) for CSL). The \emph{quadratic} approximation (also called Fokker--Planck, long-wavelength or QMUPL), Eq.~\eqref{eq:csl_fp}, uses \( \Gamma y^2/(4a^2) = \eta y^2/2 \). The quadratic form preserves Gaussian states and makes many estimates analytically tractable.

The quadratic kernel is the leading term for coherence lengths \( |y|\ll a \). With \( u=y^2/(4a^2) \), its pointwise error obeys \( 0\leq u-(1-e^{-u})\leq u^2/2 \). The error in the damping exponent accumulates as free motion changes the separation sampled along a characteristic, so we must integrate this bound over the whole path. The range of interest for superposition experiments includes separations \( d \) comparable to or larger than \( r_C \approx 100\,\mathrm{nm} \).

In this section we ask how much the quadratic approximation changes the answer. We use the exact solution of the averaged dynamics (Sec.~\ref{sec:exact_solution}) to compute the Wigner negativity of cat states under the full kernel. We compare it with the quadratic approximation (Secs.~\ref{sec:neg_estimates}--\ref{sec:neg_results}) and compare the predicted momentum profiles (Sec.~\ref{sec:fringes}). Finally, we evaluate the fixed-separation decoherence error for homogeneous spheres (Sec.~\ref{sec:rigid}).

\subsection{Exact Solution in Chord Space}
\label{sec:exact_solution}
\emph{In essence.} In the position density matrix, a chord connects two positions separated by \( y \), and the corresponding matrix element measures their coherence. In chord space, we Fourier-transform the midpoint of those two positions. Free motion then shears the chord function, so a characteristic samples different separations as time evolves. Collapse damps the chord function at a rate set by the instantaneous separation. Integrating that rate along the characteristic up to time \( t \) gives the damping without time stepping.

In chord space (Sec.~\ref{sec:chord}), the free shear and the multiplicative collapse term give the averaged equation with decoherence function \( \Gamma f(y) \):
\begin{equation}
\partial_t\chi + \frac{\hbar k}{m}\,\partial_y\chi = -\Gamma f(y)\,\chi,
\end{equation}
This first-order equation can be integrated along the characteristics of free motion (Appendix~\ref{app:chord_solution}). Write \( v=\hbar k/m \). Along the curve \( y(u)=y-v(t-u) \), which ends at \( y \) at time \( t \), the equation reads \( \tfrac{d}{du}\chi(k,y(u),u)=-\Gamma f(y(u))\,\chi \). We integrate from \( u=0 \) to \( u=t \) and reverse the time variable in the exponent. This gives

\begin{equation}
\boxed{\;\chi(k,y,t) = \chi_0\!\left(k,\; y - \frac{\hbar k t}{m}\right)\exp\left[-\Gamma\int_0^t du\; f\!\left(y - \frac{\hbar k u}{m}\right)\right].\;}
\label{eq:chord_exact}
\end{equation}
In different notation, this solution appears in the original GRW paper and in the review of Bassi and Ghirardi (Ref.~\cite{bassi_ghirardi_2003}, Sec.~6.2). The quadratic case appears in Ref.~\cite{bassi_2005}. We derive it here because it lets us evaluate the state directly at any requested time. We evaluate Eq.~\eqref{eq:chord_exact} on a grid in \( (k, y) \), use Gauss--Legendre quadrature where the damping integral needs numerical evaluation, and obtain \( W(x,p,t) \) by a two-dimensional FFT. The solution is exact for the model. Its numerical evaluation is subject to quadrature and grid errors.

The characteristic solution also applies to other admissible decoherence functions \( f \), including the rigid-body CSL function~\eqref{eq:csl_rigid_general} and collisional decoherence \cite{gallis_fleming_1990,hornberger_sipe_2003}.

Three properties follow immediately.
\begin{itemize}
\item \textbf{Normalization} is preserved, since \( f(0) = 0 \) gives \( \chi(0,0,t) = 1 \). For the even decoherence functions considered here, the first and second moments of \( W \) are the same for every \( f \) with the same curvature \( f''(0) \) (Appendix~\ref{app:chord_solution}). The full and quadratic kernels can differ in higher cumulants.
\item \textbf{Momentum distribution.} At \( k = 0 \) the streaming term drops out, so
\begin{equation}
\chi(0,y,t) = \chi_0(0,y)\, e^{-\Gamma t f(y)}
\label{eq:chord_k0}
\end{equation}
\emph{exactly, for any mass}. The momentum distribution \( P(p,t) = \int dx\,W \) can be inferred from a calibrated far-field measurement. It is therefore an exact functional of the initial state and of \( f \) alone.
\item \textbf{No streaming.} Take \( \hbar k t/m \to 0 \), which holds for a massive particle on the timescale of the collapse. Then \( \chi = \chi_0\,e^{-\Gamma t f(y)} \). For the full Gaussian localization kernel, the state is a Poisson mixture of the initial state convolved with \( n \) momentum kicks (Appendix~\ref{app:kick_expansion}). Vacchini derived the related compound Poisson description for collisional decoherence \cite{vacchini_2005}. The Wigner function in our model is
\begin{equation}
W(t) = \sum_{n=0}^\infty \frac{(\Gamma t)^n e^{-\Gamma t}}{n!}\; \mathcal{G}_n * W_0, \qquad \mathcal{G}_n:\ \text{Gaussian in } p \text{ of variance } n\hbar^2/(2a^2).
\label{eq:kick_sum}
\end{equation}
\end{itemize}

\paragraph{Validation.} The numerical evaluation of Eq.~\eqref{eq:chord_exact} underlies the results below. We tested our implementation of Eq.~\eqref{eq:chord_exact} against three routes that bypass the characteristic solution (Appendix~\ref{app:numerics}). First, direct split-step integration evolves the density matrix \( \rho(x,x',t) \) and agrees at the \( 10^{-7} \) scale in \( W \) for both kernels in the selected benchmark. Second, we use the QuTiP master-equation solver \texttt{mesolve} with GRW represented by 161 Lindblad operators \( \sqrt{\lambda\,\Delta r}\,g_r(\hat x) \) on a grid of collapse centers. For that benchmark the negativity agrees to \( 10^{-5} \) at all sampled times. Third, we compare with ensemble averages of GRW and CSL trajectories (Sec.~\ref{chap:trajectories}). Those averages agree with the density-matrix reference at the reported accuracy, with deviations affected by Monte Carlo sampling.

\subsection{Negativity of a Cat State: Closed-Form Estimates}
\label{sec:neg_estimates}
\emph{The idea in brief.} Each collapse event gives the particle a random momentum kick. A superposition of two packets a distance \( d \) apart shows a fringe pattern in momentum with period \( 2\pi\hbar/d \). Random kicks blur it, as a shaky camera blurs stripes. The finer the stripes (the larger \( d \)), the sooner they wash out. For packets narrow compared with \( a \), a Gaussian blur of variance \( v \) multiplies the fringe amplitude by \( e^{-d^2v/2\hbar^2} \). Here \( n \) kicks have \( v=n\hbar^2/(2a^2) \), so each kick contributes a factor \( e^{-u} \) with \( u=d^2/4a^2 \). The number of kicks in a time \( t \) is Poisson distributed with mean \( \Gamma t \). Averaging over this number gives the whole difference between the two kernels. For the full kernel,
\begin{equation}
\sum_{n}\frac{(\Gamma t)^n e^{-\Gamma t}}{n!}\,e^{-nu}=\exp\!\left[-\Gamma t\,(1-e^{-u})\right]=e^{-\Gamma f(d)\,t},
\end{equation}
which saturates at the rate \( \Gamma \) once \( u\gg1 \). Under the quadratic kernel, we do not count the kicks. We merge them into a single Gaussian blur of variance \( v=\Gamma\hbar^2t/(2a^2) \), which gives \( e^{-\Gamma t\,u} \). The exponent keeps growing as \( d^2 \) and does not saturate.

For finite packet width, take the cat state~\eqref{eq:cat} with \( d \gg s \). Its negativity is concentrated in the fringes near \( x = 0 \), where the packet populations are negligible. A Gaussian convolution in \( p \) of variance \( v \) changes the fringes in three ways (Appendix~\ref{app:kick_expansion}). It multiplies the amplitude by \( \exp[-d^2v/(2\hbar^2(1 + 4s^2v/\hbar^2))] \), broadens the envelope, and stretches the period by \( 1 + 4s^2v/\hbar^2 \).

In the many-fringe approximation, the negativity of one component is \( 2/\pi \) times the integral of its envelope. After factoring out the amplitude change, the broadened envelope has the same integral. Hence the amplitude factor determines the estimated change of negativity for that component. For the Poisson mixture we sum those component estimates, neglecting cancellation between fringes with different periods. We use Eq.~\eqref{eq:kick_sum} with \( v = n\hbar^2/(2a^2) \) for the full kernel, and the Fokker--Planck dynamics with \( v = \eta\hbar^2 t \) for the quadratic kernel. For \( \hbar k t/m \to 0 \), this gives
\begin{align}
\text{full kernel:}\qquad \frac{\delta(t)}{\delta(0)} &\simeq \sum_{n=0}^{\infty} \frac{(\Gamma t)^n e^{-\Gamma t}}{n!}\, \exp\left[-\frac{n\,d^2}{4a^2 + 8ns^2}\right]
\;\xrightarrow{\;s \ll a\;}\; e^{-\Gamma f(d)\, t},
\label{eq:neg_kick}\\
\text{quadratic:}\qquad \frac{\delta(t)}{\delta(0)} &\simeq \exp\left[-\frac{\Gamma t\, d^2}{4a^2 + 8\Gamma t s^2}\right].
\label{eq:neg_fp}
\end{align}
These estimates make three predictions, which we test numerically below. The algebra is in Appendix~\ref{app:kick_expansion}. It covers the Poisson generating function for the limit \( s \ll a \), the half-lives and their ratio.
\begin{enumerate}
\item For well-separated, narrow packets and negligible streaming, the full-kernel estimate approaches an exponential with the coherence-decay rate \( \Gamma f(d) \). This rate saturates at \( \Gamma \) for \( d \gg a \). The half-life is \( t_{1/2} = \ln 2/[\Gamma f(d)] \).
\item Under the quadratic kernel the decay is \emph{not} exponential. The instantaneous logarithmic rate \( \Gamma d^2/[4a^2(1+2\Gamma ts^2/a^2)^2] \) decreases in time. The reason is that decoherence acts most strongly on the largest coherence lengths, so the surviving coherence shifts to shorter ones. The half-life is \( t_{1/2} = 4a^2\ln2/[\Gamma(d^2 - 8s^2\ln 2)] \).
\item The ratio of half-lives, quadratic over full, tends to \( 4a^2 f(d)/d^2 \) for \( s \ll a \). So the quadratic approximation overestimates the speed of negativity loss by the factor \( d^2/[4a^2 f(d)] \). This factor is \( \approx 1 + d^2/(8a^2) \) for small \( d \) and \( d^2/(4a^2) \) for \( d \gg a \).
\end{enumerate}
These estimates hold only in a restricted limit. We use the exact damping of the fixed chord \( (k,y)=(0,d) \) as the coherence reference. We then test separately whether the integrated negativity follows it.

\subsection{Numerical Results}
\label{sec:neg_results}
\begin{figure}[t]
\centering
\includegraphics[width=0.92\linewidth]{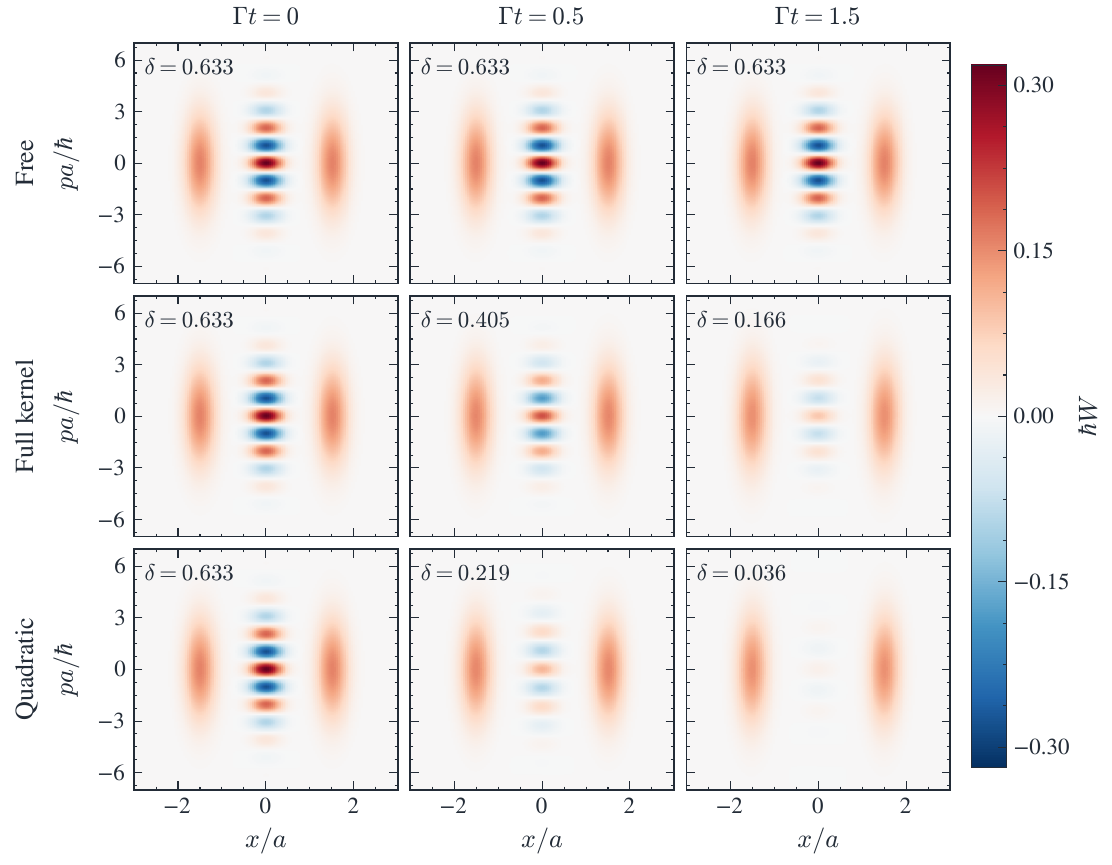}
\caption{Wigner function of a cat state (\( d = 3a \), \( s = 0.25a \), \( \kappa = 0.002 \); \( \hbar = a = \Gamma = 1 \)) under free evolution (top), the full collapse kernel (middle) and its quadratic approximation (bottom), at \( \Gamma t = 0, 0.5, 1.5 \). Each panel shows the negativity \( \delta \). Under the quadratic kernel the fringes disappear faster, and their period visibly increases.}
\label{fig:neg_snapshots}
\end{figure}

We test the estimates with a numerical evaluation of Eq.~\eqref{eq:chord_exact} for \( d/a=0.5\text{--}8 \), \( s/a=0.1 \) and \( 0.25 \), and \( \kappa=\hbar/(ma^2\Gamma)=0,0.002,0.02 \). We keep cases with \( d/s\geq 3 \). In each case the full kernel, the quadratic kernel and free evolution use the same initial cat and grid. The archived sweep has 81 sample times from \( \Gamma t=0 \) to 10. Figure~\ref{fig:neg_snapshots} shows the three evolutions on common phase-space axes and a common color scale.

We report the first half-life of the integrated negativity. We estimate it between adjacent times that bracket \( \delta(0)/2 \) and recompute selected crossings on finer temporal and phase-space grids (Appendix~\ref{app:numerics}). The largest relative drift in the free control over the archived sweep was \( 1.2\times10^{-3} \). The exact free shear preserves \( \int |W|\,dx\,dp \), so the drift diagnoses the numerical error in integrating the negativity along that control.

\begin{figure}[t]
\centering
\includegraphics[width=\linewidth]{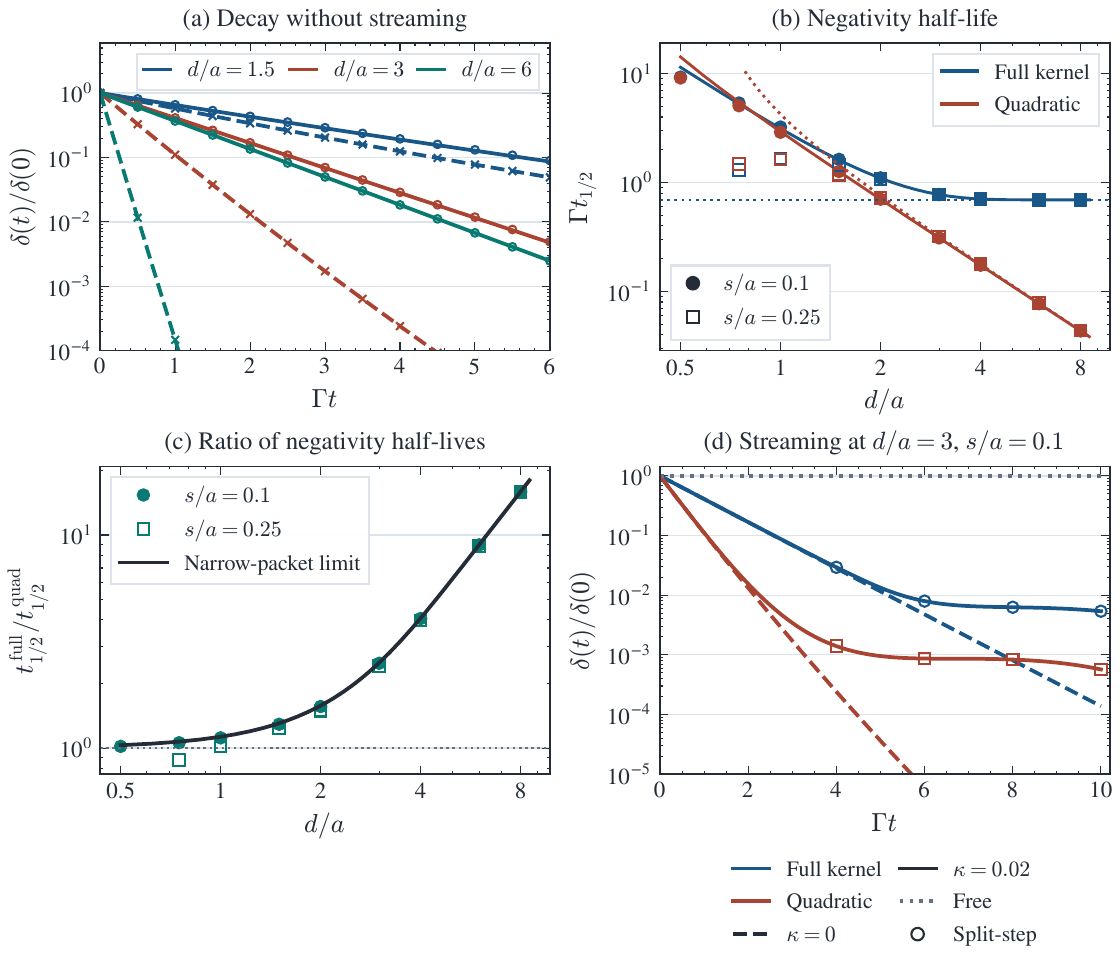}
\caption{Negativity of cat states under the averaged dynamics. (a) For \( s/a=0.1 \) and \( \kappa=0 \), solid and dashed curves are the full and quadratic calculations. Circles and crosses are Eqs.~\eqref{eq:neg_kick} and~\eqref{eq:neg_fp}, respectively. (b) First half-lives without streaming. The blue curve is the fixed-chord coherence reference. The blue dotted line is its saturation limit. Red curves are finite-width quadratic estimates for \( s/a=0.1 \) (solid) and \( 0.25 \) (dotted). (c) Ratio of the numerical half-lives to the narrow-packet prediction. (d) Streaming comparison for the same initial cat in both kernels. Open symbols are split-step calculations at \( \kappa=0.02 \), with the same physical parameters as the solid curves. The dotted curve is free evolution.}
\label{fig:negativity}
\end{figure}

\paragraph{Narrow packets without streaming.} Take \( s/a=0.1 \) and \( d/a\geq 1.5 \). The archived decay curves then follow the finite-width estimates within \( 5.4\times10^{-3} \) for the full kernel and \( 6.4\times10^{-4} \) for the quadratic kernel. These are absolute differences in \( \delta(t)/\delta(0) \). The full-kernel half-life approaches \( \ln 2/\Gamma \) as the separation increases. The quadratic half-life keeps falling, approximately as \( d^{-2} \). The numerical full-to-quadratic half-life ratios are about 2.5 at \( d=3a \) and 16 at \( d=8a \). These ratios describe the time to lose half the initial negativity. Equation~\eqref{eq:neg_fp} predicts a time-dependent logarithmic decay rate.

\paragraph{Marginal cats.} The most strongly overlapping packets in the sweep have \( d=0.75a \), \( s=0.25a \) and \( \delta(0)\simeq0.061 \). Without streaming, the full-kernel negativity half-life is about \( 1.30/\Gamma \). The fixed-chord coherence has a half-life of \( 5.28/\Gamma \). The quadratic negativity half-life is about \( 1.48/\Gamma \). So for this state, the ordering of the two negativity half-lives differs from the narrow-packet prediction. At \( d=0.5a \) and \( s=0.1a \), the full-kernel negativity half-life is about 19\% shorter than the fixed-chord coherence half-life. The half-life depends on the observable and on the initial state. Without a model for the readout, these examples say nothing about experimental sensitivity.

\paragraph{Streaming.} For the cat with \( d=3a \) and \( s=0.1a \), increasing \( \kappa \) from zero to 0.02 changes either half-life by about 0.1\%. At \( \Gamma t=6,8,10 \), the normalized negativity for the full kernel is about \( 8.0,6.3,5.4\times10^{-3} \), respectively. The quadratic values at the same times are about \( 8.6,8.3,5.7\times10^{-4} \). The separate split-step solver reproduces the residual negativity at the matched parameters (Appendix~\ref{app:numerics}). This agreement supports the numerical result for this state over the sampled interval.

For the quadratic equation with finite streaming, Di{\'o}si and Kiefer proved that the Wigner function becomes non-negative after a finite time \cite{diosi_kiefer_2002}. Their covariance criterion gives a sufficient time of \( \Gamma t = 3^{1/4}\sqrt{2/\kappa}\simeq 13 \) at \( \kappa=0.02 \), beyond the sampled interval. The later behavior and the mechanism of the full-kernel tail remain open.

\subsection{Fringe Period and Contrast in the Momentum Distribution}
\label{sec:fringes}
The momentum distribution is a candidate for direct readout, whereas measuring integrated Wigner negativity requires reconstructing more of the state. We therefore ask what the two kernels predict for momentum fringes. Equation~\eqref{eq:chord_k0} gives the momentum distribution for any mass in the free model. In the initial chord function, the central peak at \( y=0 \) comes from the packet populations, and the side peaks at \( y=\pm d \) come from their interference. For the quadratic kernel, the positive side contribution stays Gaussian. Its center is (Appendix~\ref{app:fringe})
\begin{equation}
y^*(t)=\frac{d}{1+2\Gamma ts^2/a^2}.
\label{eq:fringe_dilation}
\end{equation}
Its carrier period is \( 2\pi\hbar/y^*(t) \). For the full kernel, the side contribution need not stay Gaussian. We use \( 2\pi\hbar/y^*(t) \) as a period estimate, where \( y^* \) is its mode. Take \( d\gg a \) with the side peak still narrow near \( d \). Then the leading relative shift is \( 2\Gamma t(s^2/a^2)e^{-d^2/4a^2} \). We obtain the full momentum profiles directly by Fourier transformation.

\begin{figure}[t]
\centering
\includegraphics[width=0.9\linewidth]{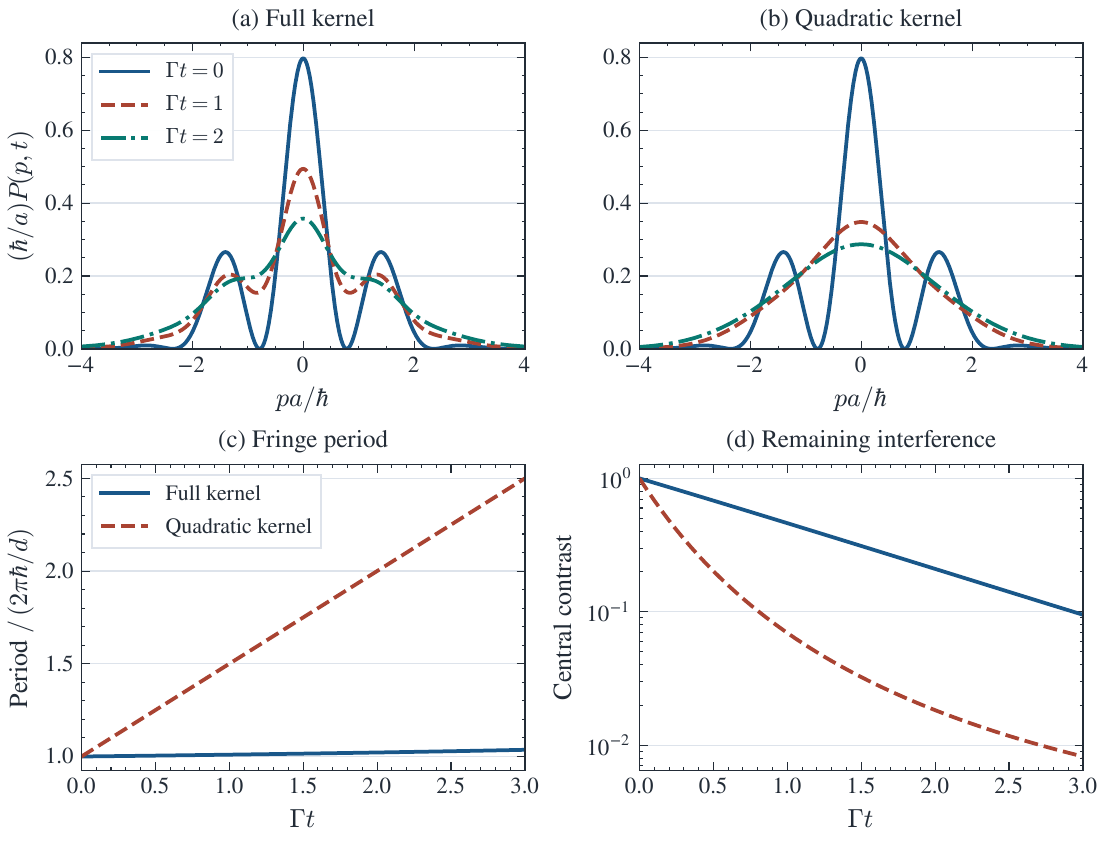}
\caption{Momentum distribution for a cat with \( d/a=4 \) and \( s/a=0.5 \) in the full (a) and quadratic (b) dynamics, with the same profile axes. (c) Period ratio from the side peak. We use Eq.~\eqref{eq:fringe_dilation} for the quadratic kernel and the numerical mode for the full kernel. (d) Interference-to-population ratio at zero momentum.}
\label{fig:momentum}
\end{figure}

Take \( d/a=4 \) and \( s/a=0.5 \), at \( \Gamma t=2 \). The quadratic carrier period doubles, and the full-kernel estimate increases by about 2.2\%. At the same time, the central interference contrast is about 0.018 (quadratic) and 0.21 (full). Here the contrast is the interference contribution to \( P(0,t) \) divided by the population contribution. This model-defined ratio measures how much the pattern weakens, as seen in Fig.~\ref{fig:momentum}. For comparison with momentum counts, the right object is the full profile, including its envelope.

\paragraph{Experimental scope.} The period comparison is a prediction of the one-dimensional free model. As an illustration, choose \( a=100\,\mathrm{nm} \), \( d=400\,\mathrm{nm} \) and \( s=50\,\mathrm{nm} \). The initial momentum period is then \( 1.7\times10^{-27}\,\mathrm{kg\,m\,s^{-1}} \). For a compact 25 kDa particle and the two historical CSL benchmarks in Table~\ref{tab:systems}, \( \Gamma t=2 \) corresponds to about \( 3\times10^7\,\mathrm{s} \) or \( 0.32\,\mathrm{s} \), respectively. Both benchmark rates exceed the XENONnT bound for white-noise CSL at this localization length \cite{xenon_2026}.

Fein et al.~\cite{fein_2019} reported a coherence time of 7.5 ms in a Talbot--Lau interferometer at comparable mass. We use that duration as a reference time in the free-cat model at the larger historical CSL rate. It gives period shifts of about 0.04\% (full kernel) and 2.3\% (quadratic). The interferometer has a different state preparation and readout. Laing and Bateman derived a readout and inference model for a proposed near-field CSL test \cite{laing_bateman_2024}. Schrinski et al.~\cite{schrinski_2023} measured the evolution of Wigner negativity in a confined acoustic mode, a precedent for a different observable and dynamical regime.

A test would require a calibrated momentum response with resolution well below the fringe period, independent calibration of \( d \) and \( s \), and enough counts to fit the profile at the predicted contrast. The free-evolution null predicts a fixed momentum profile. A laboratory baseline would also include conventional decoherence and the detector response. Useful controls are a pressure scan and an independent calibration of the inferred momentum scale. Matter-wave experiments have measured interference loss from gas collisions \cite{hornberger_2003_experiment} and thermal emission \cite{hackermuller_2004}.

For specified kernel parameters, a calibrated time series of profiles outside the predicted shapes and their uncertainty would contradict the prediction. Preparation and readout precision, a noise floor and a count budget for this state remain open questions. The related literature checked here covers the Wigner master equations and matter-wave decoherence \cite{tevrugt_2021,hornberger_sipe_2003,hornberger_2003_experiment,fein_2019}. We present the period comparison as a model calculation.

\subsection{Rigid Bodies and Physical Parameters}
\label{sec:rigid}
\begin{figure}[t]
\centering
\includegraphics[width=\linewidth]{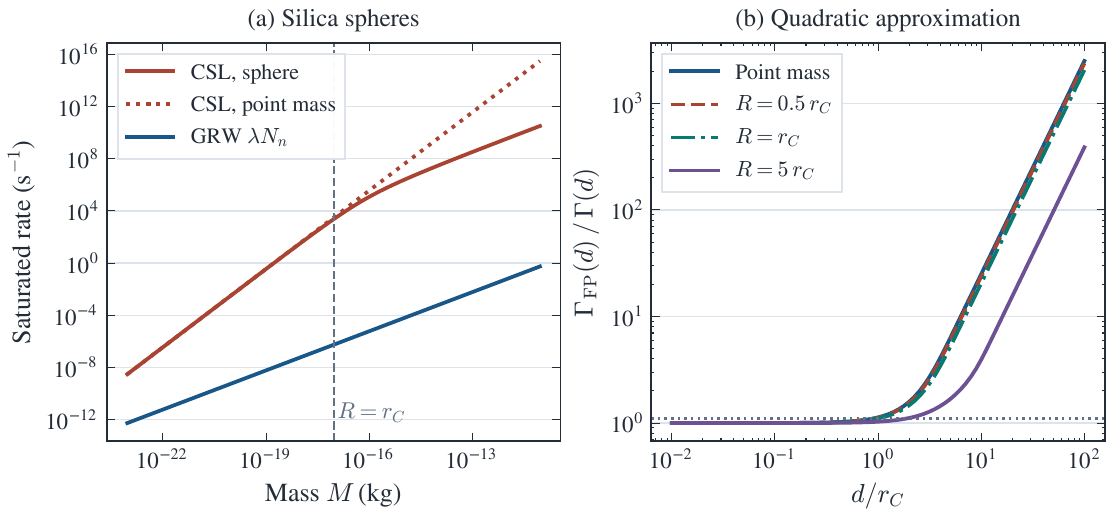}
\caption{(a) Saturated decoherence rate \( \Gamma(d\to\infty) \) of silica spheres versus mass. The curves are CSL with the exact form factor (solid red), CSL for a point-like body \( \lambda N_n^2 \) (dotted) and GRW \( \lambda N_n \) (blue), with \( \lambda = 10^{-16}\,\mathrm{s^{-1}} \) and \( r_C = \sigma = 100\,\mathrm{nm} \). The vertical line marks \( R = r_C \). (b) Ratio of the quadratic (Fokker--Planck) decoherence rate to the exact one, as a function of the superposition size \( d \). The curves are for a point mass (identical for GRW and CSL) and for spheres of radius \( 0.5r_C \), \( r_C \) and \( 5r_C \). The dotted line marks a 10\% error.}
\label{fig:rigid}
\end{figure}

So far the decoherence function was generic. Here we fix it for real bodies. For massive bodies, the mass distribution determines \( \Gamma \) and \( f \). For GRW, Eq.~\eqref{eq:grw_rigid_rate} gives \( f(d) = 1 - e^{-d^2/4\sigma^2} \) for any body, with \( \Gamma = N_n\lambda \). For CSL, we take a homogeneous sphere of radius \( R \) and mass \( M \). After the angular integration (Appendix~\ref{app:rigid}), Eq.~\eqref{eq:csl_rigid_general} reads
\begin{equation}
\begin{gathered}
\Gamma_{\text{CSL}}(d) = \lambda\,\frac{M^2}{m_0^2}\,\frac{4}{\sqrt\pi}\int_0^\infty du\; u^2 e^{-u^2}\, F\!\left(\frac{uR}{r_C}\right)^2\left[1 - \frac{\sin(ud/r_C)}{ud/r_C}\right], \\
F(z) = \frac{3(\sin z - z\cos z)}{z^3},
\end{gathered}
\label{eq:csl_sphere}
\end{equation}
which reduces to Eq.~\eqref{eq:csl_rigid_rate} for \( R \to 0 \). Its quadratic approximation replaces the bracket by \( u^2d^2/(6r_C^2) \). We evaluated Eq.~\eqref{eq:csl_sphere} numerically for silica spheres (\( \rho = 2200\,\mathrm{kg\,m^{-3}} \)) with \( r_C = 10^{-7}\,\mathrm{m} \). Figure~\ref{fig:rigid} shows the results.

Panel (a) shows a transition. For \( R \ll r_C \) the rate grows quadratically, \( \propto N_n^2 \). For \( R \gg r_C \) it grows linearly. In the linear regime the rate exceeds the GRW rate \( \lambda N_n \) by a factor of order \( n\,(4\pi r_C^2)^{3/2} \approx 6\times10^{10} \) for silica, where \( n \) is the nucleon number density. This follows from Parseval's theorem applied to Eq.~\eqref{eq:csl_rigid_general} (Appendix~\ref{app:rigid}).

Panel (b) gives the error of the quadratic approximation. For a point-like body, the error exceeds 10\% at \( d \approx 0.9\,r_C \). It reaches the factor \( d^2/(4r_C^2) = 25 \) at \( d = 10\,r_C \). For extended spheres the error is smaller at large \( d \). For \( R = 5r_C \) it first exceeds 10\% at \( d \approx 2r_C \), and it is only about 4 at \( d = 10r_C \). The reason is that the decoherence function grows roughly linearly with \( d \) for \( r_C \ll d \lesssim 2R \), because only the surface layers of the displaced sphere fail to overlap.

Table~\ref{tab:systems} lists representative numbers. Three regimes can be distinguished.
\begin{itemize}
\item \textbf{Mechanical resonators} such as the 16-\textmu g crystal of Ref.~\cite{bild_2023} have cat-state displacements many orders of magnitude below \( r_C \) (sub-femtometer zero-point motion). They are deep in the quadratic regime. There the Fokker--Planck description is exact for practical purposes, and the analysis of Ref.~\cite{schrinski_2023} applies.
\item \textbf{Molecule interferometry} \cite{fein_2019} and proposed \textbf{nanoparticle interferometry} \cite{romero_isart_2011} operate at \( d \sim 0.1\text{--}1\,\mu\mathrm{m} \), i.e.\ \( d/r_C \sim 1\text{--}10 \). These values of \( d/r_C \) motivate the range shown in Fig.~\ref{fig:rigid}. The ratios in that figure concern fixed-separation decoherence. To apply them to experimental negativity or fringe readout, we need a model for the prepared state and the interferometer.
\item \textbf{Large separations.} When \( d \) exceeds both \( r_C \) and the sphere size, the full decoherence rate approaches a finite limit.
\end{itemize}

\begin{table}[t]
\centering
\caption{Decoherence rates (\( \mathrm{s^{-1}} \)) from Eq.~\eqref{eq:csl_sphere} and~\eqref{eq:grw_rigid_rate} for \( r_C = \sigma = 100\,\mathrm{nm} \), and the overestimate \( \Gamma_{\text{FP}}/\Gamma \) of the quadratic approximation. We treat a 25 kDa molecule as point-like. The separations and CSL rates are illustrative. At \( r_C=100\,\mathrm{nm} \), both CSL rates exceed the white-noise bound of Ref.~\cite{xenon_2026}.}
\label{tab:systems}
\footnotesize
\setlength{\tabcolsep}{4pt}
\begin{tabular}{lccccc}
\hline
System & \( d \) & \( \Gamma_{\text{CSL}} \) (\( \lambda=10^{-16} \)) & \( \Gamma_{\text{CSL}} \) (\( \lambda=10^{-8} \)) & \( \Gamma_{\text{GRW}} \) (\( \lambda=10^{-16} \)) & \( \Gamma_{\text{FP}}/\Gamma \) \\
\hline
nucleon & 1 \textmu m & \( 1.0\times10^{-16} \) & \( 1.0\times10^{-8} \) & \( 1.0\times10^{-16} \) & 25 \\
25 kDa molecule & 266 nm & \( 5.2\times10^{-8} \) & \( 5.2 \) & \( 2.1\times10^{-12} \) & 2.1 \\
silica, \( R = 50 \) nm & 100 nm & \( 9.5 \) & \( 9.5\times10^{8} \) & \( 1.5\times10^{-8} \) & 1.12 \\
silica, \( R = 50 \) nm & 1 \textmu m & \( 45 \) & \( 4.5\times10^{9} \) & \( 6.9\times10^{-8} \) & 24 \\
silica, \( R = 500 \) nm & 1 \textmu m & \( 2.7\times10^{6} \) & \( 2.7\times10^{14} \) & \( 6.9\times10^{-5} \) & 3.9 \\
\hline
\end{tabular}
\end{table}

\subsection{Discussion}
\label{sec:neg_discussion}
For well-separated, narrow packets with negligible streaming, the full-kernel negativity half-life is close to the fixed-chord coherence half-life. The quadratic kernel retains the same momentum diffusion coefficient but produces a different negativity half-life and momentum distribution. Finite packet width and streaming can change the relation between the integrated negativity and the fixed-chord coherence.

The analytical estimates and numerical comparisons support the narrow-packet half-life result. Agreement of the two numerical methods supports the streaming residual at the matched parameters and sampled times. The asymptotic behavior of the residual and the experimental distinguishability of the momentum profiles remain open. The analysis assumes white noise, free motion and a single spatial dimension. Environmental decoherence, dissipation \cite{smirne_bassi_2015}, preparation noise and measurement back-action lie outside the model.

\section{Conclusion and Outlook}
\label{chap:conclusion}

We studied the GRW and CSL collapse models in phase space for a free particle in one dimension and for rigid bodies. We combined analytical results with simulations, checking selected calculations against exact solutions and independent solver implementations. The findings (Sec.~\ref{sec:conclusion_summary}) concern the ensemble evolution, the individual trajectories, and the regime in which the quadratic approximation describes interference. We then state the limitations (Sec.~\ref{sec:conclusion_limits}) and outline the next steps (Sec.~\ref{sec:conclusion_future}).

\subsection{Summary of findings}
\label{sec:conclusion_summary}

\paragraph{Three levels of comparison.} The phase-space picture separates three levels at which we can compare GRW and CSL.
\begin{enumerate}
\item \emph{Averaged dynamics.} The single-particle Wigner equations in one dimension coincide when \( \sigma = r_C \) and the rates are matched [Eqs.~\eqref{eq:grw_wigner_me} and~\eqref{eq:csl_wigner_me}]. Both are linear Boltzmann equations for Gaussian momentum kicks. The kicks damp interference at a rate that saturates for separations larger than \( \sigma = r_C \), and both models predict the same heating rate. Measurements on the unconditioned state have the same probabilities because \( \hat\rho \) is the same. In the numerical cat-state benchmark, both ensembles, GRW jumps and CSL with the full noise correlation, approximate the same exact density matrix within the accuracy of the comparison.
\item \emph{Trajectories.} The models differ in their conditional states. For Gaussian states, the exact parameter maps of Sec.~\ref{sec:post_collapse} give the following. At \( \Lambda = \lambda m\sigma^2/\hbar = 0.1 \), the GRW conditional position variance shows a sawtooth pattern. The reset estimate for the mean pre-hit variance is about 20\% below the exact Gaussian calculation because the phase curvature survives each hit. At the larger sampled values of \( \Lambda \), both the GRW and full-kernel CSL variance estimates lie close to the QMUPL value \( \frac12\sqrt{\hbar/m\eta} \). For cat states, the mean branch coherence \( \mathbb{E}[\sqrt{P_LP_R}] \) equals \( \tfrac12 e^{-\Gamma f(d)t} \) in the reduced two-branch models (proved in Appendix~\ref{app:martingale}). The second moment and the distribution of collapse times differ (Sec.~\ref{chap:trajectories}). These differences concern the conditional trajectories. Measurements on the unconditioned single-particle states have the same statistics at matched parameters.
\item \emph{Many particles.} For independent particles with the same position variance, the center-of-mass position variance decreases as \( 1/N \). This statistical scaling is present without collapse (Fig.~\ref{fig:grw_cm}). For the rigid-body center-of-mass superpositions considered here, the saturated collapse rate grows as \( N_n \) in GRW and as \( N_n^2 \) in CSL for bodies smaller than \( r_C \). For larger bodies, the growth crosses over to a linear but strongly enhanced law (Fig.~\ref{fig:rigid}).
\end{enumerate}

\paragraph{Wigner negativity beyond the quadratic approximation.} The Wigner negativity measures how much of the Wigner function is below zero. We evaluated the exact chord-space solution of the averaged dynamics [Eq.~\eqref{eq:chord_exact}] for cat states under the full Gaussian kernel and its quadratic (Fokker--Planck, QMUPL) approximation. The closed-form estimates, Eqs.~\eqref{eq:neg_kick} and~\eqref{eq:neg_fp}, agree with the numerical calculations in the narrow-packet, negligible-streaming cases where we tested them.
\begin{itemize}
\item Take well-separated, narrow packets with negligible streaming. Then the full-kernel negativity half-life approaches the fixed-chord coherence half-life. In the narrow-packet cases we tested, the full-to-quadratic half-life ratio is about 2.5 at \( d=3a \) and 16 at \( d=8a \).
\item Look at the momentum profile at \( d/a=4 \) and \( s/a=0.5 \). The quadratic carrier period doubles by \( \Gamma t=2 \), and the central contrast is about 0.018. The full-kernel period estimate shifts by about 2.2\%, and the central contrast is about 0.21. Whether an experiment could tell these apart remains open.
\item Take the marginal cat with \( d/a=0.75 \) and \( s/a=0.25 \). Its full-kernel negativity half-life is about a quarter of the fixed-chord coherence half-life. Its quadratic negativity half-life is slightly longer than the full-kernel value.
\item In one matched streaming case, the chord-space and split-step calculations both give residual negativity at sampled times beyond \( \Gamma t=6 \). Finite-time positivity is established for the quadratic equation with streaming \cite{diosi_kiefer_2002}. The later behavior and mechanism of the full-kernel tail remain open.
\item For homogeneous silica spheres, the error in the quadratic fixed-separation decoherence rate depends on the sphere radius. The rate ratio from the form factor is a model result.
\end{itemize}

\subsection{Limitations}
\label{sec:conclusion_limits}
\begin{itemize}
\item The time-dependent single-particle calculations assume free motion in one dimension. For harmonic confinement, the Hamiltonian part of the chord-space evolution is a phase-space rotation \cite{brodier_2004}. The confinement is relevant to levitated and clamped mechanical systems.
\item We considered only the white-noise, non-dissipative GRW and CSL models. Dissipative CSL modifies the energy evolution \cite{smirne_bassi_2015}, and colored CSL changes how different experiments bound the noise \cite{toros_2017}.
\item We did not include environmental decoherence. In any experiment it adds to the collapse-induced decay, and it usually dominates. It also has its own decoherence function, which often saturates \cite{joos_zeh_1985,hornberger_sipe_2003}.
\item The rigid-body estimates assume homogeneous spheres. Ferialdi and Bassi compared discrete and continuous mass distributions and found that the continuous-density approximation can break down when \( r_C \) approaches the constituent spacing \cite{ferialdi_bassi_2020}.
\item Our literature checks for Secs.~\ref{chap:trajectories} and~\ref{chap:negativity} covered the Wigner master equation and related matter-wave decoherence. Priority for the specific comparisons remains open.
\end{itemize}

\subsection{Outlook}
\label{sec:conclusion_future}
\begin{enumerate}
\item \textbf{Harmonic trap, environment and a specific experiment.} The next steps are to (i) look for the fringe-dilation effect in the matter-wave decoherence literature, (ii) adapt the chord-space solution to a harmonic trap, (iii) include a realistic environmental decoherence function to see whether the collapse signature survives, and (iv) compare with the parameters of a specific experimental proposal.
\item \textbf{Entangled states.} Take two particles in a Bell-type spatial superposition. GRW acts on each particle independently. CSL noise is correlated when the particles are closer than \( r_C \). The chord-space method extends directly to two particles. It would allow an exact study of how entanglement and negativity are lost as a function of the inter-particle distance.
\item \textbf{Trajectory statistics.} The collapse-time distributions of Sec.~\ref{chap:trajectories} differ between the models, but we cannot observe them in the averaged dynamics. Could some extension of the models make them observable, for example with feedback or with continuous monitoring of the collapse noise? This is an open conceptual question.
\item \textbf{Streaming tails.} We still lack a quantitative explanation of the long-lived negativity tails of Sec.~\ref{sec:neg_results}.
\end{enumerate}

\subsection*{Code availability}

The Python code and numerical data are archived on \href{https://doi.org/10.5281/zenodo.24921609}{Zenodo} (version 1.0)~\cite{mech_grw_csl_software_2026}. The companion repository is \href{https://github.com/mechdibyajyotie/grw-csl-phase-space}{\texttt{grw-csl-phase-space} on GitHub}.

\begin{acknowledgments}
This work extends the author's M.S. thesis~\cite{thesis}, completed at the Indian Institute of Science Education and Research Kolkata under the supervision of Prof.\ Soumitro Banerjee. The author is deeply grateful to him for his guidance during the thesis. The author dedicates this work to the memory of his friend Arnab Kallol Borah, with whom he first discussed the measurement problem.
\end{acknowledgments}

\appendix
\renewcommand{\thesubsection}{\thesection\arabic{subsection}}
\makeatletter\renewcommand{\p@subsection}{}\makeatother
\section{Derivations}
\label{app:derivations}

This appendix gives the derivations behind the main text. We start with the phase-space tools (Secs.~\ref{app:wigner_props}--\ref{app:cm}, Sec.~\ref{chap:wigner}) and then derive the equations for GRW (Secs.~\ref{app:grw_master}--\ref{app:gauss_maps}, Sec.~\ref{chap:grw}) and CSL (Secs.~\ref{app:csl_single}--\ref{app:rigid}, Sec.~\ref{chap:csl}). The last parts give the exact averaged solution, the negativity and fringe estimates (Secs.~\ref{app:chord_solution}--\ref{app:fringe}, Sec.~\ref{chap:negativity}), and the branch statistics (Sec.~\ref{app:martingale}, Sec.~\ref{chap:trajectories}). Where the main text uses a closed-form result quantitatively, we report the associated numerical checks alongside the results and in the numerical-methods appendix.

Two Gaussian integrals are used throughout.
\begin{equation}
\int_{-\infty}^{\infty} du\; e^{-\alpha u^2 + \beta u} = \sqrt{\frac{\pi}{\alpha}}\; e^{\beta^2/(4\alpha)} \quad (\operatorname{Re}\alpha > 0), \qquad
\int_{-\infty}^{\infty} du\; u^2 e^{-\alpha u^2} = \frac{1}{2\alpha}\sqrt{\frac{\pi}{\alpha}} .
\label{eq:app_gauss_int}
\end{equation}

\subsection{Properties of the Wigner Function}
\label{app:wigner_props}

\paragraph{Marginals.} The marginals are the position and momentum distributions. Integrating Eq.~\eqref{eq:wigner_def} over \( p \) gives \( \int dp\, e^{-ipy/\hbar} = 2\pi\hbar\,\delta(y) \), so \( \int dp\, W = \rho(x,x) \). For the integral over \( x \), we substitute \( x_{1,2} = x \pm y/2 \) (Jacobian 1),
\begin{equation}
\int dx\, W(x,p) = \frac{1}{2\pi\hbar}\iint dx_1\,dx_2\; \rho(x_1,x_2)\, e^{-ip(x_1 - x_2)/\hbar} = \langle p|\hat\rho|p\rangle ,
\end{equation}
where \( \langle x|p\rangle = (2\pi\hbar)^{-1/2}e^{ipx/\hbar} \).

\paragraph{Overlap formula.} We insert Eq.~\eqref{eq:wigner_def} for \( W_a \) and \( W_b \) and integrate over \( p \) first. This gives \( 2\pi\hbar\,\delta(y + y') \), so
\begin{equation}
2\pi\hbar\iint dx\,dp\, W_aW_b = \iint dx\,dy\; \rho_a\!\left(x + \tfrac{y}{2}, x - \tfrac{y}{2}\right)\rho_b\!\left(x - \tfrac{y}{2}, x + \tfrac{y}{2}\right) = \operatorname{Tr}(\hat\rho_a\hat\rho_b).
\end{equation}

\paragraph{Boundedness.} For a pure state, we apply the Cauchy--Schwarz inequality to Eq.~\eqref{eq:wigner_def}:
\begin{equation}
|W(x,p)| \le \frac{1}{2\pi\hbar}\left(\int dy\, \big|\psi(x + \tfrac{y}{2})\big|^2\right)^{1/2}\left(\int dy\, \big|\psi(x - \tfrac{y}{2})\big|^2\right)^{1/2} = \frac{1}{2\pi\hbar}\cdot 2 = \frac{1}{\pi\hbar},
\end{equation}
Here we used \( \int dy\, |\psi(x \pm y/2)|^2 = 2\int du\,|\psi(u)|^2 = 2 \). A mixed state is a convex combination of pure states, so the bound still holds. The Gaussian state~\eqref{eq:wigner_gaussian} reaches the bound at its center.

\paragraph{Invariance of the negativity under linear canonical maps.} Suppose \( W(x,p,t) = W_0(\Phi_t^{-1}(x,p)) \) for an area-preserving linear map \( \Phi_t \). Examples are the free shear \( (x,p) \mapsto (x + pt/m, p) \) of Sec.~\ref{app:free_xy} and the rotation generated by a harmonic potential. Then the change of variables leaves \( \iint |W| \) unchanged, and so it leaves \( \delta \) unchanged. This is why free evolution conserves the negativity in Sec.~\ref{chap:negativity}. It is also why any change of \( \delta \) there comes from the collapse term.

\subsection{Free Evolution in the Variables \texorpdfstring{\( (x,y) \)}{(x,y)}}
\label{app:free_xy}
We first rewrite the free evolution in the sum and difference variables, where the Wigner function becomes simple to transport. Let \( R(x,y) = \rho(x + y/2, x - y/2) \). With \( x_{1,2} = x \pm y/2 \) we have \( \partial_x = \partial_1 + \partial_2 \) and \( \partial_y = \frac12(\partial_1 - \partial_2) \), so \( \partial_1^2 - \partial_2^2 = 2\partial_x\partial_y \). The free von Neumann equation \( i\hbar\partial_t\rho = -\frac{\hbar^2}{2m}(\partial_1^2 - \partial_2^2)\rho \) then reads
\begin{equation}
\partial_t R = \frac{i\hbar}{m}\,\partial_x\partial_y R .
\end{equation}
Let \( \tilde R(k,y) = \int dx\, e^{-ikx} R(x,y) = \chi(k,y) \) (Eq.~\eqref{eq:chord_def}), the chord function. Then \( \partial_x \to ik \) and \( \partial_t\chi = -(\hbar k/m)\partial_y\chi \). Its solution is Eq.~\eqref{eq:chord_free}.

\paragraph{Transport of the Wigner function.} Equation~\eqref{eq:chord_def} inverts to \( W(x,p) = (2\pi)^{-2}\hbar^{-1}\iint dk\,dy\; \chi(k,y)\, e^{ikx - ipy/\hbar} \). We insert \( \chi(k,y,t) = \chi_0(k, y - \hbar kt/m) \) and substitute \( y' = y - \hbar kt/m \):
\begin{equation}
W(x,p,t) = \frac{1}{(2\pi)^2\hbar}\iint dk\,dy'\; \chi_0(k,y')\, e^{ik(x - pt/m) - ipy'/\hbar} = W_0\!\left(x - \frac{pt}{m},\, p\right).
\end{equation}
Equivalently, \( W \) obeys the classical Liouville equation \( \partial_tW = -(p/m)\partial_xW \). For quadratic Hamiltonians, the quantum corrections (terms with \( \partial_p^3 \) and higher in the Moyal bracket) vanish identically.

\paragraph{Spreading law.} The moments follow from the change of variables \( x' = x - pt/m \):
\begin{equation}
\langle x^2\rangle_t = \big\langle (x' + pt/m)^2\big\rangle_0 = \langle x^2\rangle_0 + \frac{2t}{m}\langle xp\rangle_0 + \frac{t^2}{m^2}\langle p^2\rangle_0 ,
\end{equation}
Here \( \langle xp\rangle \) is the symmetrized (Weyl) moment. For the Gaussian~\eqref{eq:wigner_gaussian} with \( \bar x = \bar p = 0 \), we have \( \langle x^2\rangle_0 = s_0^2/2 \), \( \langle p^2\rangle_0 = \hbar^2/(2s_0^2) \) and \( \langle xp\rangle_0 = 0 \). This gives Eq.~\eqref{eq:variance_spread_ch2}. A chirped state (\( \langle xp\rangle_0 > 0 \)) spreads faster. This effect is why the GRW reset formula fails in Sec.~\ref{sec:grw_numerical} (see Sec.~\ref{app:gauss_maps}).

\subsection{Gaussian and Cat States}
\label{app:gauss_cat}

Here we compute the Wigner functions and the chord function of the Gaussian packet and of the cat state, the two initial states used in the main text.

\paragraph{Gaussian state.} Take \( \psi(x) = (\pi s_0^2)^{-1/4}e^{-x^2/(2s_0^2)} \). The general case follows by translation in \( x \) and \( p \). Then
\begin{equation}
\psi(x + \tfrac y2)\psi^*(x - \tfrac y2) = \frac{1}{\sqrt\pi s_0}\exp\left[-\frac{x^2}{s_0^2} - \frac{y^2}{4s_0^2}\right],
\end{equation}
and Eq.~\eqref{eq:app_gauss_int} with \( \alpha = 1/(4s_0^2) \), \( \beta = -ip/\hbar \) gives \( \int dy\, e^{-y^2/(4s_0^2) - ipy/\hbar} = 2\sqrt\pi s_0\, e^{-s_0^2p^2/\hbar^2} \). Dividing by \( 2\pi\hbar \) gives Eq.~\eqref{eq:wigner_gaussian}. The momentum \( \bar p \) enters through the factor \( e^{i\bar p y/\hbar} \), which shifts \( p \to p - \bar p \).

\paragraph{Cat state.} Write \( \phi_\pm(x) = \phi(x \mp d/2) \), with \( \phi \) from Eq.~\eqref{eq:cat}. In the notation above, \( \phi \) is a Gaussian with \( s_0^2 = 2s^2 \). So \( \langle\phi_+|\phi_-\rangle = e^{-d^2/(8s^2)} \), which gives the normalization \( \mathcal N^{-2} = 2(1 + e^{-d^2/(8s^2)}) \). The density matrix \( \rho = \mathcal N^2\sum_{i,j=\pm}\phi_i(x)\phi_j(x') \) has four terms.
\begin{itemize}
\item The diagonal terms \( \phi_\pm\phi_\pm \) give the Gaussian Wigner functions \( G_\pm/(\pi\hbar) \) of Eq.~\eqref{eq:cat_wigner}. This follows from the calculation above with \( s_0^2 = 2s^2 \) and center \( \pm d/2 \).
\item For the cross term, we complete the square in the exponent:
\begin{equation}
\frac{(x + \frac y2 - \frac d2)^2 + (x - \frac y2 + \frac d2)^2}{4s^2} = \frac{x^2}{2s^2} + \frac{(y - d)^2}{8s^2},
\label{eq:app_cross_exponent}
\end{equation}
so \( \phi_+(x + \frac y2)\phi_-(x - \frac y2) = (2\pi s^2)^{-1/2} e^{-x^2/(2s^2)}e^{-(y-d)^2/(8s^2)} \). By Eq.~\eqref{eq:app_gauss_int}, its \( y \)-Fourier transform is \( (\pi\hbar)^{-1} e^{-x^2/(2s^2)}e^{-2s^2p^2/\hbar^2}e^{-ipd/\hbar} \). The other cross term is its complex conjugate. Together they give the fringe term \( 2e^{-x^2/(2s^2) - 2s^2p^2/\hbar^2}\cos(pd/\hbar) \) of Eq.~\eqref{eq:cat_wigner}.
\end{itemize}

\paragraph{Chord function of the cat.} We transform the same four terms in \( x \) instead of \( y \):
\begin{equation}
\chi(k,y) = \mathcal N^2 e^{-s^2k^2/2}\left[ 2\cos\frac{kd}{2}\; e^{-y^2/(8s^2)} + e^{-(y-d)^2/(8s^2)} + e^{-(y+d)^2/(8s^2)} \right].
\label{eq:app_cat_chord}
\end{equation}
The diagonal terms sit at \( y = 0 \) and carry the populations. The coherence sits at \( y = \pm d \), with width \( 2s \) in \( y \). One checks that \( \chi(0,0) = 1 \). Equation~\eqref{eq:app_cat_chord} is the initial condition \( \chi_0 \) used in Sec.~\ref{chap:negativity}. Its \( k = 0 \) section is the characteristic function of the momentum distribution, used in Sec.~\ref{app:fringe}.

\paragraph{Negativity of a well-separated cat.} For a well-separated cat, the fringe envelope \( e^{-x^2/(2s^2) - 2s^2p^2/\hbar^2} \) has integral \( \sqrt{2\pi}s\cdot\sqrt{\pi/2}\,\hbar/s = \pi\hbar \), and so does each \( G_\pm \). For \( d \gg s \), the overlap of the packets with the fringe region is negligible. The populations then contribute \( 2\mathcal N^2 \to 1 \) to \( \iint|W| \). The fringes contribute \( (2\mathcal N^2/\pi\hbar)\iint e^{-x^2/(2s^2) - 2s^2p^2/\hbar^2}|\cos(pd/\hbar)| \). To evaluate this last integral, we use the Fourier series
\begin{equation}
|\cos\theta| = \frac{2}{\pi} + \frac{4}{\pi}\sum_{n=1}^\infty \frac{(-1)^{n+1}}{4n^2 - 1}\cos 2n\theta .
\label{eq:app_abs_cos}
\end{equation}
The constant term gives \( (2/\pi)\cdot\pi\hbar \). The \( n \)-th harmonic gives the Gaussian integral \( \int dp\, e^{-2s^2p^2/\hbar^2}\cos(2npd/\hbar) \propto e^{-n^2d^2/(2s^2)} \). This is exponentially small for \( d \gg s \). Hence \( \iint|W| \to 1 + 2/\pi \) and \( \delta \to 2/\pi \). The corrections are of order \( e^{-d^2/(8s^2)} \) (from the normalization and the overlap of packets and fringes) and \( e^{-d^2/(2s^2)} \) (from the harmonics). The same argument applies to any fringe pattern \( E(x,p)\cos(p\,y^*/\hbar) \) whose envelope \( E \) varies slowly on the scale of the fringe period. Its contribution to \( \delta \) is \( (2/\pi)\iint |E| \). We use this result in Sec.~\ref{app:kick_expansion}.

\subsection{Center-of-Mass Marginal}
\label{app:cm}
We now show that the center-of-mass marginal of a product state is again a Gaussian, and find its widths. For the product state~\eqref{eq:N_wigner_product} of identical Gaussians, \( W_N \) is the joint density of \( 2N \) independent Gaussian variables. Each \( x_i \) has mean \( \bar x \) and variance \( s_0^2/2 \). Each \( p_i \) has mean \( \bar p \) and variance \( \hbar^2/(2s_0^2) \). The mean \( X \) of \( N \) independent Gaussian variables is Gaussian with variance \( s_0^2/(2N) \). Likewise \( P \) has variance \( \hbar^2/(2Ns_0^2) \). (Formally, the characteristic function of \( X \) is \( [e^{-s_0^2k^2/(4N^2)}]^N e^{-ik\bar x} = e^{-s_0^2k^2/(4N) - ik\bar x} \).) \( X \) and \( P \) are independent, so
\begin{equation}
W_{\text{CM}}(X,P) = \frac{1}{2\pi\sqrt{\operatorname{Var}X\,\operatorname{Var}P}}\exp\left[-\frac{(X - \bar x)^2}{2\operatorname{Var}X} - \frac{(P - \bar p)^2}{2\operatorname{Var}P}\right],
\end{equation}
which is Eq.~\eqref{eq:wigner_cm_limit}, with prefactor \( 1/(2\pi\cdot\hbar/2N) = N/(\pi\hbar) \). The product \( \operatorname{Var}X\operatorname{Var}P = \hbar^2/(4N^2) \) is the minimum allowed by \( [\hat X,\hat P] = \frac{1}{N^2}\sum_{i}[\hat x_i,\hat p_i] = i\hbar/N \). The argument does not depend on the dynamics. It only needs the particles to be uncorrelated.

\subsection{GRW Master Equation}
\label{app:grw_master}
Here we derive the GRW master equation by averaging the random hits, and then work out the overlap integral that sets the decoherence rate.

\paragraph{Averaging over hits.} Let \( \hat U_{dt} \) be the free propagator. In a time \( dt \), there is no hit with probability \( 1 - \lambda\,dt \), and then \( |\psi\rangle\langle\psi| \mapsto \hat U_{dt}|\psi\rangle\langle\psi|\hat U_{dt}^\dagger \). With probability \( \lambda\,dt \) there is a hit. Its center has density \( \mathcal N(r) = \langle\psi|g_r(\hat x)^2|\psi\rangle \), and the state becomes \( g_r|\psi\rangle\langle\psi|g_r/\mathcal N(r) \). The average over \( r \) is
\begin{equation}
\int dr\, \mathcal N(r)\,\frac{g_r(\hat x)|\psi\rangle\langle\psi|g_r(\hat x)}{\mathcal N(r)} = \int dr\, g_r(\hat x)|\psi\rangle\langle\psi|g_r(\hat x),
\end{equation}
This is \emph{linear} in \( |\psi\rangle\langle\psi| \): the Born-rule weighting of the centers exactly cancels the nonlinear normalization. Averaging also over \( \psi \) and taking \( dt \to 0 \) gives Eq.~\eqref{eq:grw_master}.

\paragraph{The overlap integral.} We use Eq.~\eqref{eq:grw_gr} and the identity \( (x - r)^2 + (x' - r)^2 = 2(r - \bar x)^2 + \frac12(x - x')^2 \), with \( \bar x = (x + x')/2 \):
\begin{equation}
\int dr\, g_r(x)g_r(x') = \frac{1}{\sqrt\pi\sigma}\, e^{-(x - x')^2/(4\sigma^2)}\int dr\, e^{-(r - \bar x)^2/\sigma^2} = e^{-(x - x')^2/(4\sigma^2)} .
\label{eq:app_grw_overlap}
\end{equation}
In the position representation, the master equation therefore becomes Eq.~\eqref{eq:grw_decoherence}. Setting \( x = x' \) gives \( \int dr\, g_r(\hat x)^2 = \hat 1 \), so the jump rate is \( \lambda \) for every state. (We also verified Eq.~\eqref{eq:app_grw_overlap} numerically in the QuTiP cross-check of Appendix~\ref{app:numerics}.)

\subsection{Wigner Transform of the Collapse Term}
\label{app:wigner_collapse}
Here we write the collapse term of the master equation in terms of the Wigner function. It turns out to be a convolution in momentum, a random momentum kick. The collapse term of Eq.~\eqref{eq:grw_decoherence} multiplies \( R(x,y) \) by \( -\lambda[1 - e^{-y^2/(4\sigma^2)}] \). In Eq.~\eqref{eq:wigner_def},
\begin{equation}
\frac{1}{2\pi\hbar}\int dy\, e^{-y^2/(4\sigma^2)} R(x,y) e^{-ipy/\hbar} = \int dp'\, G_\sigma(p - p')\, W(x,p'),
\end{equation}
by the convolution theorem. Here \( G_\sigma(p) = \frac{1}{2\pi\hbar}\int dy\, e^{-y^2/(4\sigma^2)}e^{-ipy/\hbar} = \frac{\sigma}{\hbar\sqrt\pi}e^{-\sigma^2p^2/\hbar^2} \). This gives Eq.~\eqref{eq:grw_wigner_me}. The same calculation with \( \sigma \to r_C \) and \( \lambda \to \Gamma \) gives Eq.~\eqref{eq:csl_wigner_me}.

\paragraph{Moments and heating.} \( G_\sigma \) is a normalized Gaussian with mean zero and variance \( \hbar^2/(2\sigma^2) \). We integrate Eq.~\eqref{eq:grw_wigner_me} against \( p^2 \). The streaming term gives \( -\iint (p^3/m)\partial_xW = 0 \). The collapse term gives \( \lambda[\langle p^2\rangle + \hbar^2/(2\sigma^2) - \langle p^2\rangle] \). Hence
\begin{equation}
\frac{d\langle p^2\rangle}{dt} = \frac{\lambda\hbar^2}{2\sigma^2}, \qquad \frac{d\langle p\rangle}{dt} = 0, \qquad \frac{d\langle x^2\rangle}{dt} = \frac{2}{m}\langle xp\rangle, \qquad \frac{d\langle xp\rangle}{dt} = \frac{\langle p^2\rangle}{m},
\end{equation}
So the averaged state heats at a constant rate, \( dE/dt = \lambda\hbar^2/(4m\sigma^2) \). It also spreads faster than a free particle: \( \langle x^2\rangle \) gains a term \( \lambda\hbar^2t^3/(6m^2\sigma^2) \). The system of moments closes exactly, because the collapse term does not couple \( x \) to \( p \).

\paragraph{Damping of fringes by one kick.} We convolve \( \cos(pd/\hbar) \) with a centered Gaussian of variance \( v \). This gives \( \operatorname{Re}\,\mathbb{E}[e^{i(p - p')d/\hbar}] = e^{-d^2v/(2\hbar^2)}\cos(pd/\hbar) \). For one kick, \( v = \hbar^2/(2\sigma^2) \), so the fringe amplitude is multiplied by \( e^{-d^2/(4\sigma^2)} \). This is the statement in Sec.~\ref{sec:grw_wigner}. In chord space it is simply the multiplication of the coherence at \( y = d \) by \( e^{-d^2/(4\sigma^2)} \).

\paragraph{Fokker--Planck limit.} Inside the convolution, we expand \( W(x,p - q) = W - qW' + \frac12q^2W'' - \dots \) (primes denote \( \partial_p \)):
\begin{equation}
(G_a * W) - W = \frac{\hbar^2}{4a^2}\,\partial_p^2 W + \frac{\hbar^4}{32a^4}\,\partial_p^4W + \dots ,
\end{equation}
Here we used the moments \( \langle q^2\rangle = \hbar^2/(2a^2) \) and \( \langle q^4\rangle = 3\hbar^4/(4a^4) \) of \( G_a \). Keeping the first term gives Eq.~\eqref{eq:csl_fp} with \( \eta = \Gamma/(2a^2) \). In chord space, the expansion is that of \( 1 - e^{-y^2/(4a^2)} \) in powers of \( y^2/(4a^2) \). The truncation is accurate for coherence lengths \( |y| \ll 2a \). It fails for the separations \( d \gtrsim a \) studied in Sec.~\ref{chap:negativity}. It still gives the heating rate exactly, because \( d\langle p^2\rangle/dt \) depends only on the second moment of the kick distribution.

\subsection{Gaussian States under GRW}
\label{app:gauss_maps}
A Gaussian wave function stays Gaussian between hits, and a GRW hit keeps it Gaussian. So we can follow the state by tracking a few parameters. This section works out how they change.

\paragraph{Moments.} Take \( \psi \propto e^{-Ax^2 + Bx} \). Then \( |\psi|^2 \propto \exp[-2\operatorname{Re}A\,x^2 + 2\operatorname{Re}B\,x] \). This is a Gaussian with variance \( 1/(4\operatorname{Re}A) \) and mean \( \operatorname{Re}B/(2\operatorname{Re}A) \), which is Eq.~\eqref{eq:gauss_moments}. In momentum space, \( \tilde\psi(k) \propto \exp[-(k + iB)^2/(4A)] \) by Eq.~\eqref{eq:app_gauss_int}, and \( |\tilde\psi|^2 \propto \exp[-\frac12\operatorname{Re}(1/A)\,k^2 + \dots] \). So
\begin{equation}
\sigma_p^2 = \frac{\hbar^2}{\operatorname{Re}(1/A)} = \frac{\hbar^2|A|^2}{\operatorname{Re}A} = \hbar^2\left(\operatorname{Re}A + \frac{(\operatorname{Im}A)^2}{\operatorname{Re}A}\right).
\label{eq:app_gauss_sigp}
\end{equation}
The product is \( \sigma_x^2\sigma_p^2 = \frac{\hbar^2}{4}(1 + (\operatorname{Im}A/\operatorname{Re}A)^2) \). In words, the chirp \( \operatorname{Im}A \) is the excess of the uncertainty product over its minimum. It is the position--momentum correlation \( \langle xp\rangle = -\hbar\operatorname{Im}A/(2\operatorname{Re}A) \) of the tilted Wigner ellipse.

\paragraph{Free evolution.} The momentum-space wave function of \( \psi \propto e^{-Ax^2 + Bx} \) is \( \tilde\psi(k) \propto \exp[-(k + iB)^2/(4A)] \). Multiplying by \( e^{-i\hbar k^2 t/(2m)} \) replaces \( 1/(4A) \) by \( 1/(4A) + i\hbar t/(2m) = (1 + 2i\hbar At/m)/(4A) \). This is Eq.~\eqref{eq:gauss_free} for \( A \). Transforming back, the linear coefficient becomes \( B/(1 + 2i\hbar At/m) \). (Normalization fixes the factors that do not depend on \( x \).) For real \( A_0 = 1/(2s_0^2) \),
\begin{equation}
\operatorname{Re}A(t) = \frac{A_0}{1 + 4\hbar^2A_0^2t^2/m^2}, \qquad \operatorname{Im}A(t) = -\frac{2\hbar A_0^2t/m}{1 + 4\hbar^2A_0^2t^2/m^2},
\end{equation}
so \( \sigma_x^2(t) = 1/(4\operatorname{Re}A(t)) \) reproduces Eq.~\eqref{eq:variance_spread_ch2}, and the chirp grows from zero.

\paragraph{Collapse.} We have \( g_r(x)\psi(x) \propto \exp[-(A + \frac{1}{2\sigma^2})x^2 + (B + \frac{r}{\sigma^2})x] \), which is Eq.~\eqref{eq:gauss_collapse}. The density \( |\psi|^2 \) is Gaussian with mean \( \operatorname{Re}B/(2\operatorname{Re}A) \) and variance \( 1/(4\operatorname{Re}A) \). The hit-center density \( P(r) = (|g_0|^2 * |\psi|^2)(r) \) is the density of a sum of independent Gaussian variables with variances \( \sigma^2/2 \) and \( \sigma_x^2 \). This is Eq.~\eqref{eq:gauss_r}. The post-collapse variance is \( 1/[4(\operatorname{Re}A + 1/(2\sigma^2))] \). Writing \( 4\operatorname{Re}A = 1/\sigma_x^2 \) gives Eq.~\eqref{eq:gauss_post_var}. Only the real part of \( A \) changes, so \( \operatorname{Im}A \) survives. By Eq.~\eqref{eq:app_gauss_sigp}, the post-collapse momentum variance then exceeds the minimum \( \hbar^2(\operatorname{Re}A + 1/2\sigma^2) \) by \( \hbar^2(\operatorname{Im}A)^2/(\operatorname{Re}A + 1/2\sigma^2) \). This is the quantitative form of consequence 2 in Sec.~\ref{sec:post_collapse}.

\paragraph{The reset formula.} In the reset approximation, each hit prepares a real Gaussian with \( \sigma_x^2 = \sigma^2/2 \), that is \( s_0 = \sigma \). It then spreads freely for an exponentially distributed time \( \Delta t \) with density \( \lambda e^{-\lambda\Delta t} \). By Eq.~\eqref{eq:variance_spread_ch2}, the variance just before the next hit is \( \sigma^2/2 + \hbar^2\Delta t^2/(2m^2\sigma^2) \). With \( \mathbb{E}[\Delta t^n] = n!/\lambda^n \),
\begin{equation}
\mathbb{E}[\sigma_x^2(t^-)]_{\text{reset}} = \frac{\sigma^2}{2} + \frac{\hbar^2}{2m^2\sigma^2}\cdot\frac{2}{\lambda^2} = \frac{\sigma^2}{2}\left(1 + \frac{2}{\Lambda^2}\right),
\end{equation}
This is Eq.~\eqref{eq:expected_variance} and, in units of \( \sigma^2/2 \), the dashed line of Fig.~\ref{fig:regimes}. Now take the \emph{time} average. An interval of length \( \Delta t \) contributes \( \int_0^{\Delta t}t^2\,dt = \Delta t^3/3 \), and intervals are sampled in proportion to their length (renewal theory). So \( \overline{t^2} = \mathbb{E}[\Delta t^3]/(3\mathbb{E}[\Delta t]) = (6/\lambda^3)/(3/\lambda) = 2/\lambda^2 \), the same value. The exact maps differ from this approximation in two ways, both visible above. First, the post-collapse variance is the parallel sum~\eqref{eq:gauss_post_var} rather than \( \sigma^2/2 \). Second, the surviving chirp makes the later spreading faster. The second effect causes the 20\% excess at \( \Lambda = 0.1 \) in Table~\ref{tab:grw_stats}.

\subsection{CSL for a Single Particle}
\label{app:csl_single}
Here we derive the one-particle forms of the CSL master equation and of the stochastic equation, and the long-wavelength limit that gives the QMUPL model.

\paragraph{Position representation.} For one particle, \( \hat M(\mathbf x) = m\,\delta^{(3)}(\mathbf x - \hat{\mathbf q}) \) is diagonal in position, and
\begin{equation}
\langle\mathbf q|\big[\hat M(\mathbf x),[\hat M(\mathbf y),\hat\rho]\big]|\mathbf q'\rangle = m^2\big[\delta(\mathbf x - \mathbf q) - \delta(\mathbf x - \mathbf q')\big]\big[\delta(\mathbf y - \mathbf q) - \delta(\mathbf y - \mathbf q')\big]\rho(\mathbf q,\mathbf q').
\end{equation}
We integrate against \( \mathcal D(\mathbf x - \mathbf y) \). This gives \( m^2[2\mathcal D(0) - 2\mathcal D(\mathbf q - \mathbf q')]\rho(\mathbf q, \mathbf q') \). With the prefactor \( -\frac12 \) of Eq.~\eqref{eq:csl_lindblad} and \( \mathcal D(0) = \lambda/m_0^2 \), this is Eq.~\eqref{eq:csl_decoherence}.

\paragraph{The one-dimensional stochastic equation.} Equation~\eqref{eq:csl_1d_sse} is built so that its average is Eq.~\eqref{eq:csl_1d_master}. To check this, we apply the It\^o product rule to \( \psi(q)\psi^*(q') \), as in the proof of Proposition~\ref{thm:csl_state}. With \( \langle\xi\rangle = \int dz\, n(z)\xi(z) \), the It\^o correction is
\begin{equation}
\mathbb{E}\big[(\xi(q) - \langle\xi\rangle)(\xi(q') - \langle\xi\rangle)\big] = \big[\mathcal D_1(q - q') - (\mathcal D_1 * n)(q) - (\mathcal D_1 * n)(q') + \langle\mathcal D_1 * n\rangle\big]dt ,
\end{equation}
and the drift terms of \( d\psi(q) \) and \( d\psi^*(q') \) contribute \( [-\mathcal D_1(0) + (\mathcal D_1 * n)(q) + (\mathcal D_1 * n)(q') - \langle\mathcal D_1 * n\rangle]dt \). All state-dependent terms cancel. What is left is \( \mathbb{E}[d(\psi\psi^*)]|_{\text{coll}} = -[\mathcal D_1(0) - \mathcal D_1(q - q')]\psi\psi^*\,dt = -\Gamma f(q - q')\,\psi\psi^*\,dt \). The equation also preserves the norm. The reason is that \( \int dq\, n(q)[\xi(q) - \langle\xi\rangle] = 0 \), and the drift averages to \( -\frac12[\mathcal D_1(0) - \langle\mathcal D_1 * n\rangle] \). The It\^o term of \( d\int|\psi|^2 \) exactly compensates this drift.

\paragraph{Long-wavelength limit.} Suppose the state is confined to a region much smaller than \( r_C \) around \( \bar q \). Then we can expand the noise field, \( \xi(q) \approx \xi(\bar q) + \xi'(\bar q)(q - \bar q) \). The constant term cancels in \( \xi(q) - \langle\xi\rangle \), which leaves \( \xi'(\bar q)(q - \langle q\rangle) \). The gradient of the field has variance
\begin{equation}
\mathbb{E}[\xi'(\bar q)^2] = -\mathcal D_1''(0)\,dt = \frac{\Gamma}{2r_C^2}\,dt = \eta\,dt ,
\end{equation}
So \( \xi'(\bar q) = \sqrt\eta\, dW_t \) with a scalar Wiener increment. The noise term becomes \( \sqrt\eta(\hat x - \langle\hat x\rangle)dW_t \), as in Eq.~\eqref{eq:csl_1d_final}. The same expansion of \( f \) in the master equation is \( \Gamma f(u) \approx \Gamma u^2/(4r_C^2) = \eta u^2/2 \). Together with \( \langle q|[\hat x,[\hat x,\hat\rho]]|q'\rangle = (q - q')^2\rho(q,q') \), it gives Eq.~\eqref{eq:csl_lw_master}.

\subsection{QMUPL Gaussian Dynamics: the Riccati Equation}
\label{app:riccati}
In the long-wavelength limit, a Gaussian state stays Gaussian, and its width obeys a closed equation without noise. We derive that equation here and solve it. Write \( \psi = \exp[-a x^2 + b x + c] \) with complex, stochastic \( a, b, c \), and let \( \hat H = \hat p^2/2m \). For a complex It\^o process, \( d\ln\psi = d\psi/\psi - \frac12(d\psi/\psi)^2 \). From Eq.~\eqref{eq:csl_1d_final},
\begin{equation}
\frac{d\psi}{\psi} = -\frac{i}{\hbar}\frac{\hat H\psi}{\psi}dt + \sqrt\eta(x - \langle x\rangle)dW_t - \frac{\eta}{2}(x - \langle x\rangle)^2dt, \qquad \left(\frac{d\psi}{\psi}\right)^2 = \eta(x - \langle x\rangle)^2dt ,
\end{equation}
and \( \hat H\psi/\psi = -\frac{\hbar^2}{2m}[(b - 2ax)^2 - 2a] \). We collect powers of \( x \) in \( d\ln\psi = -x^2da + x\,db + dc \):
\begin{align}
x^2:&\qquad da = \left(\eta - \frac{2i\hbar}{m}a^2\right)dt, \label{eq:app_riccati}\\
x^1:&\qquad db = \left(-\frac{2i\hbar}{m}ab + 2\eta\langle x\rangle\right)dt + \sqrt\eta\, dW_t ,
\end{align}
The equation for \( dc \) only fixes the norm and phase. The \( x^2 \) equation is Eq.~\eqref{eq:csl_width_ode}. It contains no noise, because the noise term of \( d\psi/\psi \) is linear in \( x \). The It\^o correction \( -\eta(x - \langle x\rangle)^2 \) contributes the deterministic term \( \eta \). The noise enters only \( b \), that is, the position and momentum of the center.

\paragraph{Exact solution.} Equation~\eqref{eq:app_riccati} is a Riccati equation with constant coefficients. Take \( \beta = \sqrt{2i\hbar\eta/m} \) and \( \alpha = \eta/\beta = \sqrt{\eta m/(2i\hbar)} \) (principal branches). One verifies by differentiation that
\begin{equation}
a(t) = \alpha\tanh\!\left(\beta t + \operatorname{artanh}\frac{a(0)}{\alpha}\right):
\label{eq:app_riccati_sol}
\end{equation}
Indeed, \( \dot a = \alpha\beta(1 - \tanh^2) = \eta - (\beta/\alpha)a^2 \) and \( \beta/\alpha = 2i\hbar/m \). (We checked Eq.~\eqref{eq:app_riccati_sol} against a direct numerical integration of Eq.~\eqref{eq:app_riccati}. They agree to \( 10^{-11} \).) For \( t \to \infty \), \( \tanh \to 1 \) because \( \operatorname{Re}\beta > 0 \). So \( a \to a_\infty = \alpha = \sqrt{\eta m/(2\hbar)}\,e^{-i\pi/4} \), independently of \( a(0) \). Then \( \operatorname{Re}a_\infty = \frac12\sqrt{\eta m/\hbar} \) and \( \sigma_x^2(\infty) = 1/(4\operatorname{Re}a_\infty) = \frac12\sqrt{\hbar/(m\eta)} \). This is Eq.~\eqref{eq:csl_asymptotic_width}.

\paragraph{Relaxation time.} We linearize about \( a_\infty \) and get \( \delta\dot a = -(4i\hbar a_\infty/m)\,\delta a \), with \( \operatorname{Re}(4i\hbar a_\infty/m) = 2\sqrt{\hbar\eta/m} \). The width therefore relaxes on the timescale \( \tau_{\text{loc}} = \frac12\sqrt{m/(\hbar\eta)} \), with an oscillating component of the same frequency. For a broad initial packet, \( a(0) \to 0 \), and Eq.~\eqref{eq:app_riccati_sol} gives \( a(t) = \alpha\tanh\beta t \approx \eta t \) for \( t \ll \tau_{\text{loc}} \). So \( \sigma_x^2 \approx 1/(4\eta t) \): the variance first falls as \( 1/t \), as stated in Sec.~\ref{sec:csl_gaussian}. In the units of Fig.~\ref{fig:regimes} (\( \eta = \lambda/(2\sigma^2) \), \( \Lambda = \lambda m\sigma^2/\hbar \)), we get \( \sigma_x^2(\infty)/(\sigma^2/2) = \sqrt{\hbar/(m\eta)}/\sigma^2 = \sqrt{2/\Lambda} \).

\subsection{Rigid Bodies in CSL}
\label{app:rigid}
For an extended body, CSL decoherence depends on the shape of the body, not only on its mass. We derive the general rate here, then the sphere and its limits.

\paragraph{General decoherence function.} Take a rigid body with center of mass \( \mathbf X \) and internal mass density \( \mu \). The mass density operator acts on \( |\mathbf X\rangle \) as the c-number function \( \mu(\mathbf x - \mathbf X) \). The double commutator in Eq.~\eqref{eq:csl_lindblad}, between \( \langle\mathbf X| \) and \( |\mathbf X'\rangle \), gives
\begin{equation}
-\frac12\iint d^3x\,d^3y\;\mathcal D(\mathbf x - \mathbf y)\,\Delta(\mathbf x)\Delta(\mathbf y)\,\rho(\mathbf X,\mathbf X'), \qquad \Delta(\mathbf x) = \mu(\mathbf x - \mathbf X) - \mu(\mathbf x - \mathbf X').
\end{equation}
We use the Fourier representation \( e^{-|\mathbf x|^2/(4r_C^2)} = (r_C^3/\pi^{3/2})\int d^3k\, e^{-k^2r_C^2}e^{i\mathbf k\cdot\mathbf x} \) (Eq.~\eqref{eq:app_gauss_int} in each component). It turns the double integral into \( \int d^3k\,e^{-k^2r_C^2}|\tilde\Delta(\mathbf k)|^2 \). Here \( |\tilde\Delta(\mathbf k)|^2 = |\tilde\mu(\mathbf k)|^2|e^{-i\mathbf k\cdot\mathbf X} - e^{-i\mathbf k\cdot\mathbf X'}|^2 = 2|\tilde\mu(\mathbf k)|^2(1 - \cos\mathbf k\cdot\mathbf d) \), with \( \mathbf d = \mathbf X - \mathbf X' \). This gives Eq.~\eqref{eq:csl_rigid_general}.

\paragraph{Homogeneous sphere.} For a sphere of radius \( R \), \( \tilde\mu(\mathbf k) = M F(kR) \) with \( F(z) = 3(\sin z - z\cos z)/z^3 \). The angular integral is \( \int d\Omega_k\,(1 - \cos\mathbf k\cdot\mathbf d) = 4\pi[1 - \sin(kd)/(kd)] \). With \( u = kr_C \),
\begin{equation}
\Gamma_{\text{CSL}}(d) = \frac{\lambda M^2}{m_0^2}\cdot\frac{r_C^3}{\pi^{3/2}}\cdot\frac{4\pi}{r_C^3}\int_0^\infty du\,u^2e^{-u^2}F\!\left(\frac{uR}{r_C}\right)^2\left[1 - \frac{\sin(ud/r_C)}{ud/r_C}\right],
\end{equation}
This is Eq.~\eqref{eq:csl_sphere}.

\paragraph{Limits.} (i) \emph{Point-like body}, \( R \to 0 \), \( F \to 1 \). We use \( \frac{4}{\sqrt\pi}\int_0^\infty u^2e^{-u^2}du = 1 \) and \( \int_0^\infty u\,e^{-u^2}\sin(uD)\,du = \frac{\sqrt\pi D}{4}e^{-D^2/4} \):
\begin{equation}
\frac{4}{\sqrt\pi}\int_0^\infty du\,u^2e^{-u^2}\left[1 - \frac{\sin uD}{uD}\right] = 1 - e^{-D^2/4},
\end{equation}
So Eq.~\eqref{eq:csl_sphere} reduces to Eq.~\eqref{eq:csl_rigid_rate} with \( D = d/r_C \). (ii) \emph{Quadratic approximation.} We have \( 1 - \sin z/z = z^2/6 + O(z^4) \). For a point mass, \( \frac{4}{\sqrt\pi}\int u^4e^{-u^2}du\cdot\frac{d^2}{6r_C^2} = \frac32\cdot\frac{d^2}{6r_C^2} = \frac{d^2}{4r_C^2} \), as it must. The ratio \( \Gamma_{\text{FP}}/\Gamma \) of Fig.~\ref{fig:rigid}(b) is the quadratic integral divided by the exact one. (iii) \emph{Large body}, saturated rate. For \( d \to \infty \), the cosine averages out. If \( R \gg r_C \), the form factor confines \( k \lesssim 1/R \ll 1/r_C \), where \( e^{-k^2r_C^2} \approx 1 \). Parseval's theorem, \( \int d^3k\,|\tilde\mu|^2 = (2\pi)^3\int d^3x\,\mu^2 = (2\pi)^3\rho_m^2V \), then gives
\begin{equation}
\Gamma_{\text{CSL}}(\infty) \approx \frac{\lambda}{m_0^2}\frac{r_C^3}{\pi^{3/2}}(2\pi)^3\rho_m^2V = \lambda N_n\, n\,(4\pi r_C^2)^{3/2},
\end{equation}
Here \( n = \rho_m/m_0 \) is the nucleon density and \( N_n = nV \). This is the enhancement factor \( n(4\pi r_C^2)^{3/2} \approx 6\times10^{10} \) over GRW quoted in Sec.~\ref{sec:rigid}. The correction is of relative order \( r_C/R \). It comes from the \( k^{-4} \) tail of \( |F|^2 \), which the sharp surface produces. Numerically, the exact integral is \( 8\% \) below the estimate at \( R = 20r_C \) and \( 3\% \) below at \( R = 50r_C \).

\subsection{Exact Solution of the Averaged Dynamics}
\label{app:chord_solution}
This section solves the averaged GRW/CSL equation exactly for a free particle. The key step is to work in chord space, where the equation can be integrated along straight lines. Combining Secs.~\ref{app:free_xy} and~\ref{app:wigner_collapse}, the averaged GRW/CSL equation for a free particle, with a general decoherence function \( \Gamma f(y) \), becomes in chord space
\begin{equation}
\partial_t\chi + \frac{\hbar k}{m}\,\partial_y\chi = -\Gamma f(y)\,\chi .
\end{equation}
This is a first-order linear equation. Along the characteristic \( y(s) = y_0 + \hbar k s/m \) (at fixed \( k \)), we have \( d\chi/ds = -\Gamma f(y(s))\chi \). We integrate from \( s = 0 \) to \( t \), and write \( y = y(t) \) and \( u = t - s \):
\begin{equation}
\chi(k,y,t) = \chi(k, y - \hbar k t/m, 0)\, \exp\left[-\Gamma \int_0^t du\; f\!\left(y - \frac{\hbar k u}{m}\right)\right],
\end{equation}
This is Eq.~\eqref{eq:chord_exact}. Take \( f(u) = 1 - e^{-u^2/(4a^2)} \) and \( k \ne 0 \). Then
\begin{equation}
\int_0^t du\, e^{-(y - vu)^2/(4a^2)} = \frac{a\sqrt\pi}{v}\left[\operatorname{erf}\frac{y}{2a} - \operatorname{erf}\frac{y - vt}{2a}\right], \qquad v = \frac{\hbar k}{m},
\end{equation}
At small \( v \), the two error functions can be nearly equal, so evaluating their difference can lose precision. For the streaming full-kernel calculations we instead use 64-point Gauss--Legendre quadrature on the smooth integrand. The numerical-methods appendix reports accuracy checks for the resulting Wigner functions and negativities. For \( f(u) = u^2/(4a^2) \), the integral is elementary:
\begin{equation}
\int_0^t du\,(y - vu)^2 = y^2 t - y v t^2 + \frac{v^2t^3}{3}.
\label{eq:app_quad_integral}
\end{equation}
For \( k = 0 \), \( \chi(0,y,t) \) is the momentum-space characteristic function, and \( -\hbar^2\partial_y^2\chi|_{y=0} = \langle p^2\rangle \). Since \( \partial_y^2 f(0) = 1/(2a^2) \), we recover the heating rate \( d\langle p^2\rangle/dt = \Gamma\hbar^2/(2a^2) \) of Sec.~\ref{app:wigner_collapse}.

\paragraph{Gaussian states under the quadratic kernel.} The exponent in Eq.~\eqref{eq:app_quad_integral} is quadratic in \( (k,y) \). So a Gaussian \( \chi_0 \) stays Gaussian, and the covariance matrix of \( W \) evolves as
\begin{equation}
\langle p^2\rangle_t = \langle p^2\rangle_0 + \eta\hbar^2 t, \quad \langle xp\rangle_t = \langle xp\rangle_0 + \frac{t}{m}\langle p^2\rangle_0 + \frac{\eta\hbar^2t^2}{2m}, \quad \langle x^2\rangle_t = \langle x^2\rangle_t^{\text{free}} + \frac{\eta\hbar^2t^3}{3m^2},
\end{equation}
Here \( \langle x^2\rangle^{\text{free}} \) is the free result of Sec.~\ref{app:free_xy}. These are the moment equations of Sec.~\ref{app:wigner_collapse} integrated in time. They also hold for the full kernel, under which a Gaussian state does not stay Gaussian. The two kernels give identical first and second moments and differ only in the higher cumulants. So variances of \( x \) and \( p \) cannot tell them apart, but interference fringes can (Sec.~\ref{app:fringe}).

\subsection{Poisson Kick Expansion and Negativity Estimates}
\label{app:kick_expansion}
The exact no-streaming solution gives a mixture over the number of kicks. We first derive that mixture and then use the broadened fringes of its components to estimate the negativity. For \( \hbar k t/m \to 0 \) (no streaming), \( \chi(k,y,t) = \chi_0(k,y)\,e^{-\Gamma t}\exp[\Gamma t\, e^{-y^2/(4a^2)}] \). Expanding the second exponential gives
\begin{equation}
W(t) = \sum_{n=0}^\infty \frac{(\Gamma t)^n e^{-\Gamma t}}{n!}\; \mathcal{G}_n * W_0,
\label{eq:app_kick_sum}
\end{equation}
because \( e^{-ny^2/(4a^2)} \) is the chord-space form of a Gaussian convolution in \( p \) of variance \( n\hbar^2/(2a^2) \). The state is a Poisson mixture of the initial state convolved with \( n \) kicks.

\paragraph{Convolution of the fringe term.} Let \( \nu = 4s^2v/\hbar^2 \) for a Gaussian of variance \( v \). We write the fringe term of Eq.~\eqref{eq:cat_wigner} as \( \operatorname{Re}\,e^{-x^2/(2s^2)}e^{-2s^2p^2/\hbar^2 + ipd/\hbar} \) and convolve it with the Gaussian using Eq.~\eqref{eq:app_gauss_int} (complete the square in \( p' \)). The result is
\begin{equation}
\frac{e^{-x^2/(2s^2)}}{\sqrt{1 + \nu}}\, \exp\left[-\frac{2s^2p^2/\hbar^2}{1 + \nu}\right] \cos\frac{pd}{\hbar(1 + \nu)}\; \exp\left[-\frac{d^2 v/(2\hbar^2)}{1 + \nu}\right].
\label{eq:app_fringe_conv}
\end{equation}
The convolution has three effects. The envelope broadens by \( \sqrt{1 + \nu} \), and its integral is conserved. The fringe period grows by \( 1 + \nu \). The amplitude is multiplied by the last factor. By the result of Sec.~\ref{app:gauss_cat}, the negativity of a pattern with many fringes under its envelope is \( 2/\pi \) times the integral of the envelope, which is conserved. Hence the negativity is proportional to the last factor of Eq.~\eqref{eq:app_fringe_conv}. For \( n \) kicks, \( v = n\hbar^2/(2a^2) \) (\( \nu = 2ns^2/a^2 \)), and the amplitude factor is \( \exp[-nd^2/(4a^2 + 8ns^2)] \). Summing with the Poisson weights gives Eq.~\eqref{eq:neg_kick}. For Fokker--Planck diffusion, \( v = \eta\hbar^2t = \Gamma t\hbar^2/(2a^2) \), and the factor is \( \exp[-\Gamma td^2/(4a^2 + 8\Gamma ts^2)] \). This is Eq.~\eqref{eq:neg_fp}. The triangle inequality applied to Eq.~\eqref{eq:app_kick_sum} also gives the rigorous bound \( \delta(t) \le \sum_n P_n(t)\,\delta[\mathcal{G}_n * W_0] \), where \( P_n \) are the Poisson weights.

\paragraph{Narrow packets.} For \( s \ll a \), the \( n \)-kick amplitude becomes \( q^n \) with \( q = e^{-d^2/(4a^2)} \). The Poisson generating function is \( \sum_n \frac{(\Gamma t)^n}{n!}e^{-\Gamma t}q^n = e^{-\Gamma t(1 - q)} \). It gives
\begin{equation}
\frac{\delta(t)}{\delta(0)} = e^{-\Gamma t f(d)}, \qquad f(d) = 1 - e^{-d^2/(4a^2)} ,
\end{equation}
This is the limit stated in Eq.~\eqref{eq:neg_kick}. The first correction in \( s \) follows from \( nd^2/(4a^2 + 8ns^2) \approx nd^2/(4a^2) - 2n^2d^2s^2/(4a^4) \). A finite packet width makes each kick slightly less destructive, and the effect grows with the number of kicks.

\paragraph{Half-lives and their ratio.} We set the right-hand sides equal to \( 1/2 \):
\begin{itemize}
\item full kernel (\( s \ll a \)): \( \Gamma f(d)t_{1/2} = \ln 2 \), so \( t_{1/2} = \ln2/[\Gamma f(d)] \);
\item quadratic kernel: \( \Gamma t d^2 = \ln 2\,(4a^2 + 8\Gamma ts^2) \), so
\begin{equation}
t_{1/2}^{\text{FP}} = \frac{4a^2\ln 2}{\Gamma(d^2 - 8s^2\ln2)} ,
\end{equation}
which exists only for \( d^2 > 8s^2\ln2 \). For \( d < 2.36\,s \), the estimate never reaches one half, because the fringe amplitude saturates at \( e^{-d^2/(8s^2)} \) as \( t \to \infty \). (In this regime the estimate is not valid anyway, since it assumes \( d \gg s \).)
\item the ratio is \( t_{1/2}^{\text{FP}}/t_{1/2} = 4a^2f(d)/(d^2 - 8s^2\ln 2) \to 4a^2f(d)/d^2 \) for \( s \to 0 \). With \( z = d^2/(4a^2) \), \( z/(1 - e^{-z}) = 1 + z/2 + z^2/12 + \dots \). This gives \( 1 + d^2/(8a^2) \) for small \( d \) and \( d^2/(4a^2) \) for \( d \gg a \). This is prediction 3 of Sec.~\ref{sec:neg_estimates}. Numerically, \( d^2/[4a^2f(d)] = 1.29, 2.49, 9.00, 16.0 \) for \( d/a = 1.5, 3, 6, 8 \).
\end{itemize}

\paragraph{Non-exponential decay under the quadratic kernel.} Under the quadratic kernel, the negativity does not decay at a constant rate. The instantaneous decay rate of Eq.~\eqref{eq:neg_fp} is
\begin{equation}
-\frac{d}{dt}\ln\frac{\delta}{\delta_0} = \frac{\Gamma d^2}{4a^2}\cdot\frac{1}{(1 + 2\Gamma ts^2/a^2)^2},
\end{equation}
This starts at \( \Gamma d^2/(4a^2) \) and decreases. In chord space the reason is visible directly. The coherence peak \( e^{-(y-d)^2/(8s^2)} \) is multiplied by \( e^{-\Gamma ty^2/(4a^2)} \). This removes the large-\( y \) side of the peak faster than the small-\( y \) side. The surviving coherence shifts to shorter lengths, where the quadratic decoherence function is smaller (Sec.~\ref{app:fringe}). Under the full kernel, \( f \) is flat near \( y = d \gg a \), and no such shift occurs.

\subsection{Fringe Dilation}
\label{app:fringe}
Here we ask where the interference fringes of the momentum distribution end up, and how their spacing changes. By Eq.~\eqref{eq:chord_k0} and Eq.~\eqref{eq:app_cat_chord}, the interference term of the momentum characteristic function is, exactly and for any mass,
\begin{equation}
\chi_{\text{int}}(y,t) = \mathcal N^2 e^{-(y - d)^2/(8s^2) - \Gamma tf(y)} .
\end{equation}
Suppose the side contribution is approximately Gaussian and stays well separated from the central contribution. Then its mode \( y^*(t) \) estimates the carrier wavenumber \( y^*/\hbar \) in momentum space. For the quadratic kernel, the side contribution is exactly Gaussian. The ratio of its integral to the integral of the corresponding central Gaussian gives the central contrast defined in Sec.~\ref{sec:fringes}. The peak position solves
\begin{equation}
\frac{y^* - d}{4s^2} + \Gamma t f'(y^*) = 0 .
\label{eq:app_fringe_peak}
\end{equation}

\paragraph{Quadratic kernel.} With \( f'(y) = y/(2a^2) \), Eq.~\eqref{eq:app_fringe_peak} is linear: \( y^*(1 + 2\Gamma ts^2/a^2) = d \). This is Eq.~\eqref{eq:fringe_dilation}. The exponent at the peak, \( \min_y[(y - d)^2/(8s^2) + \Gamma ty^2/(4a^2)] = \Gamma td^2/(4a^2 + 8\Gamma ts^2) \), reproduces the central contrast in Eq.~\eqref{eq:neg_fp}. The same factor \( 1 + 2\Gamma ts^2/a^2 = 1 + \nu \) is the period stretch of Eq.~\eqref{eq:app_fringe_conv}. So the quadratic kernel produces a dilation that grows linearly in time without bound.

\paragraph{Full kernel.} We expand Eq.~\eqref{eq:app_fringe_peak} about \( y = d \) to first order in \( y^* - d \):
\begin{equation}
\begin{gathered}
\frac{y^* - d}{d} \approx -\frac{\Gamma t f'(d)}{d\,[1/(4s^2) + \Gamma tf''(d)]}, \\
f'(d) = \frac{d}{2a^2}e^{-d^2/4a^2}, \qquad f''(d) = \frac{1}{2a^2}\left(1 - \frac{d^2}{2a^2}\right)e^{-d^2/4a^2}.
\end{gathered}
\end{equation}
For \( \Gamma tf''(d) \ll 1/(4s^2) \), the relative period change is \( 2\Gamma t(s^2/a^2)e^{-d^2/(4a^2)} \). This is the quadratic result multiplied by \( e^{-d^2/(4a^2)} \), which is exponentially small for \( d \gg a \). Take the parameters of Fig.~\ref{fig:momentum} (\( d = 4a \), \( s = 0.5a \)). The expansion gives period changes of \( 2.1\% \) and \( 3.5\% \) at \( \Gamma t = 2 \) and \( 3 \). The exact maximum of \( \chi_{\text{int}} \) gives \( 2.2\% \) and \( 3.6\% \). The quadratic kernel gives \( 100\% \) and \( 150\% \).

\subsection{Branch Weights in GRW and CSL}
\label{app:martingale}
Here we show how the weights of two branches of a superposition evolve under CSL and GRW. We compute averages of the weights that have closed-form results, and bounds for those that do not.

\paragraph{CSL.} Take two packets much narrower than \( r_C \), centered at \( x_{L,R} \), and neglect free evolution. The state is \( \psi = c_L\phi_L + c_R\phi_R \), and Eq.~\eqref{eq:csl_1d_sse} acts on each packet as multiplication by a constant. The noise is \( \xi_L = \xi(x_L) \) on the left packet and \( \xi_R \) on the right. We have \( \mathbb{E}[\xi_L^2] = \mathbb{E}[\xi_R^2] = \Gamma\,dt \) and \( \mathbb{E}[\xi_L\xi_R] = \Gamma e^{-d^2/(4r_C^2)}dt \). Hence \( \mathbb{E}[(\xi_L - \xi_R)^2] = 2\Gamma f(d)\,dt \). Since \( \langle\xi\rangle = P_L\xi_L + P_R\xi_R \), we get \( \xi_L - \langle\xi\rangle = P_R(\xi_L - \xi_R) \), and \( dc_L = c_L[P_R(\xi_L - \xi_R) + \text{drift}] \). By It\^o's rule, the weight \( P_L = |c_L|^2 \) obeys
\begin{equation}
dP_L = 2P_LP_R(\xi_L - \xi_R) = \kappa\, P_L(1 - P_L)\, dB_t, \qquad \kappa^2 = 4\cdot 2\Gamma f(d) = 8\Gamma f(d),
\end{equation}
with a standard Wiener process \( B_t \). The drift vanishes because the norm is conserved and \( \mathbb{E}[P_L] \) is constant (this is the Born rule). For \( g = \sqrt{P(1-P)} \), we have \( g'' = -\frac14 [P(1-P)]^{-3/2} \). So It\^o's formula gives \( \mathbb{E}[dg] = \frac12 g''\kappa^2P^2(1-P)^2dt = -\frac{\kappa^2}{8}g\,dt \), that is
\begin{equation}
\mathbb{E}\left[\sqrt{P_L P_R}\right](t) = \sqrt{P_L P_R}\,\Big|_{t=0}\; e^{-\Gamma f(d) t}.
\end{equation}
Now take \( q = P(1-P) \) instead. Then \( q'' = -2 \) and \( \mathbb{E}[dq] = -\kappa^2\,\mathbb{E}[q^2]\,dt \). This does not close, so \( \mathbb{E}[q] \) is not a simple exponential. Since \( q \le 1/4 \), we have \( \mathbb{E}[q^2] \le \mathbb{E}[q]/4 \). Hence \( \mathbb{E}[4P_LP_R] \ge e^{-2\Gamma f(d)t} \) in CSL.

\paragraph{GRW.} A hit at \( r \) multiplies \( P_{L,R} \) by \( e_{L,R} = e^{-(x_{L,R} - r)^2/\sigma^2} \) before normalization. The center \( r \) has density \( \sum_j P_j e_j/(\sqrt\pi\sigma) \). Then
\begin{equation}
\begin{aligned}
\mathbb{E}\left[\sqrt{P_L'P_R'}\right] &= \int\frac{dr}{\sqrt\pi\sigma}(P_Le_L + P_Re_R)\frac{\sqrt{P_LP_Re_Le_R}}{P_Le_L + P_Re_R} \\
&= \sqrt{P_LP_R}\int \frac{dr}{\sqrt\pi\sigma}\, e^{-[(r - x_L)^2 + (r - x_R)^2]/(2\sigma^2)} = \sqrt{P_LP_R}\; e^{-d^2/(4\sigma^2)},
\end{aligned}
\end{equation}
Here the last integral is Eq.~\eqref{eq:app_grw_overlap}. We average over the Poisson number of hits with the generating function of Sec.~\ref{app:kick_expansion}. This gives \( \mathbb{E}[\sqrt{P_LP_R}](t) = \sqrt{P_LP_R}|_0\, e^{-\lambda f(d)t} \), the same law as CSL. The second moment is different:
\begin{equation}
\mathbb{E}[P_L'P_R'] = P_LP_R\int \frac{dr}{\sqrt\pi\sigma}\,\frac{e_Le_R}{P_Le_L + P_Re_R},
\end{equation}
This is not a multiple of \( P_LP_R \). Trajectories without any hit have probability \( e^{-\lambda t} \) and keep \( 4P_LP_R = 1 \). So \( \mathbb{E}[4P_LP_R](t) \ge e^{-\lambda t} \). For \( d \gg \sigma \), the integrand is of order \( e^{-d^2/(2\sigma^2)} \) everywhere. A single hit then sets \( P_LP_R \) essentially to zero, and the bound becomes an equality. We derived the corresponding CSL bound above: \( \mathbb{E}[4P_LP_R] \ge e^{-2\Gamma f(d)t} \). For \( d = 3a \) and \( \Gamma t = 3 \), the two bounds are \( 0.050 \) (GRW) and \( 0.0047 \) (CSL). The simulated values of Sec.~\ref{sec:traj_branches}, \( 0.073 \) and \( 0.033 \), respect both. The GRW value exceeds \( e^{-\lambda t} \) because at \( d = 3\sigma \) a hit collapses only partially.

\paragraph{Collapse times in CSL.} In GRW with \( d \gg \sigma \), the collapse time is the time of the first hit. It is exponential with mean \( 1/\lambda \) and coefficient of variation (CV) 1. In CSL, the collapse time is a first-passage time of the diffusion \( dP = \kappa P(1-P)dB_t \). The logit \( L = \ln[P/(1-P)] \) has \( L' = 1/[P(1-P)] \) and \( L'' = (2P - 1)/[P(1-P)]^2 \). So by It\^o's formula
\begin{equation}
dL = \kappa\,dB_t + \frac{\kappa^2}{2}(2P - 1)\,dt = \kappa\,dB_t + \frac{\kappa^2}{2}\tanh\frac{L}{2}\,dt .
\end{equation}
Away from \( L = 0 \), this is a Brownian motion with constant drift \( \pm\kappa^2/2 \), directed away from the origin. The threshold \( \min(P_L,P_R) = \epsilon \) of Sec.~\ref{sec:traj_times} corresponds to \( |L| = \ell = \ln[(1-\epsilon)/\epsilon] \). The first-passage time of a Brownian motion with drift \( \mu = \kappa^2/2 \) and diffusion constant \( \kappa^2 \) to the level \( \ell \) has the inverse Gaussian distribution, with mean \( \ell/\mu \) and variance \( \ell\kappa^2/\mu^3 \). Hence
\begin{equation}
\mathbb{E}[\tau_c] \approx \frac{2\ell}{\kappa^2} = \frac{\ell}{4\Gamma f(d)}, \qquad \mathrm{CV} \approx \sqrt{\frac{2}{\ell}} .
\end{equation}
For \( \epsilon = 10^{-3} \), \( \ell = 6.91 \). The mean is \( 1.73/[\Gamma f(d)] \), that is \( 1.73/\Gamma \) for \( d = 6a \) and \( 1.93/\Gamma \) for \( d = 3a \), and \( \mathrm{CV} \approx 0.54 \), independent of \( d \). The restricted means of Table~\ref{tab:times} are close to these values at \( d=3a \) and \( 6a \), where fewer than 1\% of CSL trajectories are censored. The approximation neglects the weaker drift near \( L=0 \). For small \( d \), substantial censoring prevents a direct comparison with the unrestricted mean over the observed time window. The result makes two features explicit. The CSL collapse time grows logarithmically as the threshold is lowered, and its relative spread decreases as \( 1/\sqrt{\ell} \). In GRW, a single Poisson event fixes both.

\section{Numerical Methods and Validation}
\label{app:numerics}

We wrote the simulations in Python using NumPy and SciPy for the grids, Fourier transforms and numerical calculations. We used QuTiP 5.3 \cite{qutip5} for selected cross-checks with a separate solver implementation. We set \( \hbar = 1 \) throughout this appendix.

Our main calculation evaluates the exact chord-space solution~\eqref{eq:chord_exact} numerically and Fourier-transforms it to obtain the Wigner function. The checks below address different sources of error. Grid refinement tests the sensitivity of the reconstructed Wigner function and its negativity to numerical resolution. Direct density-matrix evolution bypasses the chord-space solution, and QuTiP tests separate representations of the collapse operator. Averaging stochastic trajectories tests agreement with the density-matrix calculation at finite ensemble size. For the half-life and streaming benchmarks tested, changes under refinement or between solvers are smaller than the reported half-life differences and the sampled residual negativity, respectively.

\subsection{Grids and Fourier Transforms}
We sample functions on symmetric grids \( x_j = (j - N/2)\Delta x \), \( j = 0,\dots,N-1 \), with conjugate grids \( k_j = (j - N/2)\Delta k \), \( \Delta k = 2\pi/(N\Delta x) \). We approximate continuous Fourier integrals by \( \Delta x \) times a centered FFT for the position grid. Starting from a density matrix, we sample \( \rho(x_n + j\Delta x, x_n - j\Delta x) \) (coherence length \( y = 2j\Delta x \)) and transform in \( y \). Starting from a chord function, we use a two-dimensional FFT.

The interference fringes have period \( 2\pi/d \) in momentum. To sample them more finely, we zero-pad the density matrix \( R(x,y) \) in the separation coordinate \( y \). This puts more momentum points within the same range. Accuracy also depends on the tails beyond the grid, which we test by grid refinement.

The negativity of a large cat illustrates why sampling matters. With 64 points per fringe period (padding factor 8), we obtain \( 0.6361 \), close to the well-separated limit \( 2/\pi = 0.6366 \). Without padding (8 points per period) we get \( 0.6036 \). This 5\% error comes from sampling \( |\cos| \) too coarsely. The sweep therefore uses the padded momentum grid.

\subsection{Exact Averaged Dynamics (Sec.~\ref{chap:negativity})}
We evaluate Eq.~\eqref{eq:chord_exact} on the \( (k,y) \) grid. For the full kernel with streaming, we use 64-point Gauss--Legendre quadrature for the smooth, bounded time integrand. The quadratic kernel and the full kernel without streaming use analytical damping exponents. We choose the grids case by case to resolve the initial packets, keep the transported chords inside the domain and include the momentum tails:
\( \Delta x \le s/5 \) (so that \( k_{\max} \ge 8/s \));
\( y \)-range \( \ge \max(4d,\, d + 16s + |k|_{\max}t/m + 4) \);
momentum range \( \ge 7\sqrt{1/(4s^2) + n_k/2} \) with \( n_k = \Gamma t + 4\sqrt{\Gamma t} + 3 \) kicks;
padding factor 8.
The largest grids have \( 2048 \times 1024 \) points before padding.

\paragraph{Convergence of the archived sweep.} We reran an 18-case subset with \( d/a=1,4,8 \), \( s/a=0.1 \), \( \kappa=0,0.02 \) and all three kernels. We divided the target spacings by 1.5 before rounding the grid sizes up to powers of two. We also raised the padding factor from 8 to 16. The largest absolute difference in \( \delta \) was \( 3.8\times10^{-4} \). This is about \( 6\times10^{-4} \) of the corresponding initial negativity. The maximum describes this subset only. Across the sweep, the diagnostic \( \int W\,dx\,dp=1 \) holds within \( 6\times10^{-15} \).

\paragraph{Half-life checks.} We report the crossing time by interpolation. If both ends of the bracket are positive, we interpolate in log negativity. If the lower value is zero, we interpolate linearly within that bracket. The analysis records the bracket. It reports an unresolved crossing if the threshold lies outside the observation window. We checked five selected combinations of \( d/a \) and \( s/a \) for both kernels. For each, we recomputed the interval on 41 evenly spaced times using the refined phase-space grid. The largest relative change in those half-lives was about 1\% (quadratic, \( d/a=8 \), \( s/a=0.25 \)). For \( s/a=0.1 \), the checked values changed by at most 0.18\%. This includes the narrow \( d/a=8 \) case, where the quadratic half-life lies in the first interval of the archived sweep. These comparisons measure the combined effect of refining both time and space.

\subsection{Direct Density-Matrix Solver}
This solver evolves the master equation on the density-matrix grid, giving an independent check of the Wigner function obtained from Eq.~\eqref{eq:chord_exact}. Free motion is diagonal in momentum, and collapse is diagonal in position. A Strang step places a collapse substep between two kinetic half-steps. The kinetic propagator \( e^{-i\hat H\Delta t/2} \) acts spectrally on both indices. The collapse substep multiplies the density matrix by \( e^{-\Gamma f(x_1-x_2)\Delta t} \). At fixed grid, the global splitting error is of order \( (\Delta t)^2 \). Grid truncation, Fourier resolution and the quadrature for \( \int |W|\,dx\,dp \) also affect the result.

We first test a benchmark cat (\( d/a=3 \), \( s/a=0.3 \), \( m=2 \), \( a=\Gamma=1 \)). At \( t=1 \), the two Wigner functions differ on the matched evaluation grid by \( 5\times10^{-8} \) (full), \( 1.3\times10^{-7} \) (quadratic) and \( 2\times10^{-14} \) (free). The peak Wigner value is about 0.14. The following check uses the state and parameters of the streaming result in the main text.

\paragraph{Matched streaming check.} We evaluated the streaming case of Fig.~\ref{fig:negativity}(d) with \( d/a=3 \), \( s/a=0.1 \) and \( \kappa=0.02 \) at \( \Gamma t=0,4,6,8,10 \). The split-step calculation first used 512 points on \( [-12a,12a) \) with \( \Gamma\Delta t=0.04 \). It then used 1024 points on \( [-16a,16a) \) with \( \Gamma\Delta t=0.02 \). Both Wigner transforms use padding factor 8. We also recomputed the chord solution on the refined grid with padding factor 16. Each comparison uses that calculation's own initial negativity. Across these calculations and both kernels, the largest difference in \( \delta(t)/\delta(0) \) is about \( 5\times10^{-6} \) at \( \Gamma t=4 \). It is below \( 1.2\times10^{-6} \) at \( \Gamma t=6,8,10 \).

\subsection{Validity of the Comparisons}
\begin{itemize}
\item \emph{Controlled limit.} The quadratic kernel is a working approximation at small \( |y|/a \) along the contributing chords. The bound in Sec.~\ref{chap:negativity} controls the damping exponent pointwise. Negligible streaming and weak overlap are separate approximations. We use them for the narrow-packet half-life estimate.
\item \emph{Realizability.} The initial even Gaussian cat, the one-dimensional free motion and the white, nondissipative collapse noise are model assumptions. Zero streaming is a limit of the dimensionless evolution at fixed \(\Gamma t\). For a physical particle, \(m\), \(a\) and \(\Gamma\) together fix \(\kappa\). Preparing and reading out the example at the required physical scales are open questions (Sec.~\ref{sec:fringes}).
\item \emph{Observables.} In the free model, matching the kernel curvature preserves the first and second moments. The simulations show that it can still change the integrated Wigner negativity and the momentum profile. The trajectory first-passage time is defined on the conditional dynamics.
\item \emph{Robustness.} The grid and solver checks test numerical sensitivity at the parameters listed above. Robustness against environmental decoherence, finite temperature, preparation errors and measurement back-action remains open.
\item \emph{Consistency.} Trace preservation follows from \( f(0)=0 \). The free control checks shear invariance of the negativity. We check the momentum profiles for normalization and nonnegativity within the FFT tolerance. The collapse term increases the kinetic energy in both nondissipative models. These checks concern the nonrelativistic evolution used here.
\item \emph{Precedent.} The model literature establishes GRW and the Wigner master equations \cite{grw_1986,tevrugt_2021}. Near-field molecular interference and Wigner measurements in acoustic modes give experimental precedent for related systems and observables \cite{fein_2019,schrinski_2023}. The matched free-particle benchmark here is numerical.
\end{itemize}

\subsection{QuTiP Cross-Checks}
QuTiP provides a separate implementation of the solvers. The checks below test three quantities: the GRW master-equation negativity, the ensemble negativity from GRW jumps, and the conditional position variance in the QMUPL limit.
\begin{itemize}
\item \texttt{mesolve}: the GRW master equation~\eqref{eq:grw_master} with 161 Lindblad operators \( \sqrt{\lambda\,\Delta r}\,g_r(\hat x) \) on a grid of collapse centers. We use a spectral (DFT) kinetic operator, \( N = 192 \) grid points on \( [-11, 11) \), and a cat with \( d = 3 \), \( s = 0.35 \), \( m = 2 \), \( \sigma = \lambda = 1 \). The negativity agrees with the exact solution to \( 10^{-5} \) at all nine times in \( 0 \le t \le 2 \). This checks that the discrete collapse-center sum represents the kernel obtained from \( \int dr\,g_r(x)g_r(x') = e^{-(x-x')^2/4\sigma^2} \) for this benchmark. An earlier run on a smaller box, \( [-7,7) \), deviated at late times because the spreading state reached the boundary.
\item \texttt{mcsolve}: the same jump operators define the GRW quantum-jump unraveling. Since \( \sum_r L_r^\dagger L_r = \lambda\hat 1 \), jumps occur at the state-independent rate \( \lambda \), exactly as in GRW. The average of 400 trajectories reproduces the negativity within the Monte Carlo error (\( \lesssim 0.01 \)).
\item \texttt{ssesolve}: the QMUPL equation~\eqref{eq:csl_1d_final} as a homodyne-type SSE with measurement operator \( \sqrt\eta\,\hat x \); see Sec.~\ref{sec:csl_gaussian}. It uses the Platen scheme, \( \Delta t = 2\times10^{-4} \), 160 grid points on \( [-14,14) \) and 16 trajectories. The maximum deviation of the conditional variance from the Riccati solution is \( 3\times10^{-4} \).
\end{itemize}

\subsection{Stochastic Trajectories}
The averaged dynamics describes an ensemble. The trajectory codes test whether single noisy runs, with jumps (GRW) or diffusion (CSL), average to the same density matrix. We list the methods from the exact case to the approximate ones.
\paragraph{GRW, Gaussian states.} This is the exact algorithm of Sec.~\ref{sec:grw_numerical}, with no discretization. We checked the free-evolution map~\eqref{eq:gauss_free} against FFT propagation. The two agree to \( 2\times10^{-16} \).

\paragraph{GRW, general states.} We draw exponential waiting times and propagate freely between hits using the exact kinetic propagator on the Fourier grid. At a hit, FFT convolution of \( |\psi|^2 \) with \( |g_0|^2 \) gives \( P(r) \) of Eq.~\eqref{eq:grw_Pr}. We sample \( r \) by inverting the cumulative distribution. We then multiply the state by \( g_r \) and renormalize it.

\paragraph{CSL with the full kernel.} To integrate Eq.~\eqref{eq:csl_1d_sse}, we place an Euler--Maruyama collapse step between two kinetic half-steps computed by FFT, then renormalize the state \cite{kloeden_platen_1992}. The error order quoted above for deterministic Strang splitting applies to the density-matrix solver. Here the collapse step is an approximation to the It\^o trajectory.

We generate the correlated noise field as \( \xi = \sqrt{\Delta t}\,(h * \zeta) \). Here \( \zeta \) is discrete white noise and \( h(u) = c\,e^{-u^2/(2r_C^2)} \), with \( c^2 r_C\sqrt\pi = \Gamma \). This gives \( \mathbb{E}[\xi(x)\xi(x')] = \Gamma e^{-(x-x')^2/(4r_C^2)}\Delta t \).

The collapse noise causes momentum diffusion. So the packet's center performs a random walk and would eventually wrap around the periodic grid. In long runs we therefore translate the state periodically by an integer number of grid points. We also boost it by an integer multiple of \( \Delta k \). This keeps \( \langle x\rangle \approx 0 \) and \( \langle p\rangle \approx 0 \). Both operations are exact symmetries of the free collapse dynamics (translation and Galilean covariance). They do not change the conditional width. A first version of the regime study lacked this step and gave spurious, much too large widths. The comparison with the QMUPL limit exposed this error, and we corrected it.

\paragraph{Ensemble averages versus the density-matrix reference.} We compare with the split-step density-matrix reference for the benchmark cat at \( t=1 \). For 800 GRW trajectories, the maximum difference in \(W\) is \( 3.0\times10^{-3} \). For 800 CSL trajectories, the differences are \( 2.3\times10^{-3} \) at \( \Delta t=0.004 \) and \( 9.0\times10^{-3} \) at \( \Delta t=0.001 \). The reference Wigner function peaks at about 0.14 at this time. The integrated negativity is within 2\% of the reference in both 800-trajectory CSL runs. Each time step uses a different random sample. So these differences combine trajectory sampling and discretization. To estimate the time-step error alone, we would need replicated ensembles or coupled noise across time steps.

\bibliographystyle{apsrev4-2}
\makeatletter
\if@filesw
  \immediate\write\@auxout{\string\citation{supp-bib-format}}
\fi
\makeatother
\bibliography{ref}

\end{document}